\documentclass[12pt,a4paper]{article}

\usepackage[utf8]{inputenc}
\usepackage[T1]{fontenc}
\usepackage{amsmath,amssymb,amsthm,mathtools}
\usepackage{booktabs,array,multirow,tabularx,longtable,float,placeins}
\usepackage{graphicx}
\usepackage[margin=1in]{geometry}
\usepackage{setspace}
\usepackage[font={normalfont,small,singlespacing},labelfont=bf,
  justification=raggedright,singlelinecheck=false,skip=6pt]{caption}
\usepackage[authoryear,round]{natbib}
\usepackage[colorlinks=true,linkcolor=blue,citecolor=blue,urlcolor=blue]{hyperref}
\usepackage{xcolor}

\newtheorem{theorem}{Theorem}[section]
\newtheorem{proposition}[theorem]{Proposition}

\newtheorem{corollary}[theorem]{Corollary}
\theoremstyle{definition}

\theoremstyle{remark}
\newtheorem{remark}[theorem]{Remark}

\title{Mobility indices for Markov processes with continuous state space}
\author{Davide Fiaschi\thanks{Dipartimento di Economia e Management, University of Pisa, Via Ridolfi 10, 56124 Pisa, Italy. E-mail: \href{mailto:davide.fiaschi@unipi.it}{davide.fiaschi@unipi.it}.} \and Paul A. Johnson\thanks{Corresponding author. Department of Economics, Vassar College, 124 Raymond Ave, Poughkeepsie, NY 12604, USA. E-mail: \href{mailto:pajohnson@vassar.edu}{pajohnson@vassar.edu}.}}
\date{December 2026}

\begin{document}

\maketitle

\begin{singlespace}   %
\begin{abstract}
We propose mobility indices for data observed in discrete time and generated by a Markov transition operator on a continuous state space, such as the cross-country distribution of GDP per worker. The indices are related through their spectral representations.  While estimation of the transition operator is required to compute one of the indices, the others can be calculated directly from observed transition pairs. Large sample estimation results are stated, and small sample properties are studied using a Monte Carlo approach. The indices are used to study the mobility of the evolution of the cross-country distribution of GDP per worker in the 1970-2019 period. We find evidence of relatively high mobility in the 2000-2010 period and very low mobility both before and after, consistent with our previous estimates of the stationary distributions in the three subperiods.
\end{abstract}



\bigskip
{\small\noindent\textbf{Acknowledgements:} We thank Giorgio Fabbri and Cristiano Ricci for their comments on an earlier version. Johnson thanks the Dipartimento di Economia e Management at the University of Pisa for their hospitality during several visits. Both Claude and ChatGPT were used as research assistants during the preparation of this manuscript. The authors declare no conflict of interest. The data and code that support the findings of this study are openly available in Zenodo at https://doi.org/10.5281/zenodo.25565528. The data are derived from the Penn World Table 10.0, available at https://doi.org/10.15141/S5Q94M.\par}

\smallskip
{\small\noindent\textbf{Funding:} Davide Fiaschi has been supported by the Italian Ministry of University and Research (MIUR), in the framework of PRIN project 2017FKHBA8 001, by the project MAPPE (GRINS, PNRR), and by the University of Pisa, in the framework of the PRA Project PRA\_2022\_86. Paul A. Johnson received no external funding for this research.\par}
\end{singlespace}

\clearpage
\tableofcontents
\clearpage

\section{Introduction}\label{sec:intro}

Studies of distribution dynamics---such as the evolution of the cross-country distribution of GDP per worker following \citet{quah1993empirical}---commonly model the law of motion as a time-homogeneous Markov process on a continuous state space in order to avoid the distortion introduced by discretizing the state space into arbitrary income classes. While several well-known mobility indices exist for finite-state Markov chains, including the trace index of \citet{Shorrocks1978}, the displacement index of \citet[p.~24]{Bartholomew1973}, and the second-largest eigenvalue modulus emphasized by \citet{SommersConlisk1979}, equivalent measures have not been systematically developed and studied for continuous-state transition operators. This gap makes it difficult to compare mobility across time periods, across subgroups of countries, or across alternative models of the transition dynamics.

This paper develops, analyzes, and applies a unified framework for measuring mobility in discrete-time Markov processes with a continuous state space.
Our starting point is the spectral representation of the \citet{Shorrocks1978} index for an n-state Markov chain. Letting $1=\lambda_1,\lambda_2,\ldots,\lambda_n$ denote the ordered eigenvalues of the transition matrix of the Markov chain, the Shorrocks index can be written as the equally weighted average of the $n-1$ non-trivial modal mobilities $1-\lambda_k$ for $k=2, \ldots, n$. We show that the literal extension of this index to a continuous state space degenerates: as $n \to \infty$, the Shorrocks index converges to one for any compact transition operator, regardless of how persistent the process actually is.
The degeneracy is caused by the weights, not by the modal mobilities: any continuous-state index that keeps the spectral logic of Shorrocks must average the modal mobilities $1-\lambda_k$ with weights that sum to one over infinitely many modes. We therefore organize continuous-state mobility around the choice of these weights, which leads to two complementary types of indices that answer distinct economic questions.

Placing all weight on the slowest non-constant mode of the transition operator gives the \emph{dominant-mode index} $S_2 = 1 - \lambda_2$. Extending the argument of \citet{SommersConlisk1979} to continuous state spaces, we show that $|\lambda_2|$ governs the asymptotic rate of convergence to the stationary distribution and the persistence of the most slowly decaying feature of the state, such as membership in a convergence club when the process has multiple basins of attraction.
Weighting each mode instead by the share of the stationary variance of an economic observable that it carries---the level, the rank, or the side of an income cut-off---gives the \emph{empirical-weighted indices} $S_{\mathrm{lev}}$, $S_{\mathrm{rank}}$, and $\widetilde{B}_1$. They are non-degenerate continuous-state counterparts of the Shorrocks index and, for a reversible process with $\lambda_2 \ge 0$, can never fall below $S_2$ in the stationary state. The same indices have a second, more intuitive reading as \emph{normalized displacement indices}: they measure how far units move in a single transition relative to an independence benchmark, with squared level differences, squared rank differences, and absolute level differences as distances. Under stationarity, $S_{\mathrm{lev}}$ and $S_{\mathrm{rank}}$ reduce to one minus the first-order Pearson and Spearman autocorrelations, while $\widetilde{B}_1$ is a weighted average of two-class Shorrocks indices across all income cut-offs, a decomposition that shows where in the distribution mobility takes place. Because the displacement formulation does not require stationarity, replacing the invariant distribution $\pi$ with the observed marginal distribution at time  $t$ $m_t$ yields observed-marginal versions $S_{\mathrm{lev}}^{(m)}$, $S_{\mathrm{rank}}^{(m)}$, and $\widetilde{B}_1^{(m)}$ for non-stationary transitions.
This conceptual duality has a practical counterpart in estimation. Because the observed-marginal displacement indices are direct functionals of the transition pairs $(X_t, X_{t+1})$, they can be estimated by \emph{density-free} sample estimators that require no kernel, no bandwidth, and no state-space grid. By a standard application of the central limit theorem and the delta method (Appendix~\ref{app:asymptotics}), these estimators are consistent and asymptotically normal under stationarity and, in a panel of independent unit histories, also outside stationarity.
By contrast, $S_2$, the transition spectrum, and any $\pi$-weighted long-run measure are intrinsic properties of the transition operator $T$ and therefore require \emph{density-based} estimation via kernel smoothing and grid discretization.

We evaluate both estimation strategies in a Monte Carlo study using simulated panels with dimensions comparable to the Penn World Table, covering both linear Gaussian AR(1) processes and nonlinear threshold autoregressive (TAR) processes with two basins of attraction. Two clear lessons emerge. First, for the displacement indices, the density-free estimators outperform every grid-based estimator in every design---including a parametric TAR plug-in estimator based on the true functional form---delivering lower RMSE, narrower confidence intervals with accurate coverage, and the correct ranking of all processes. Second, for the spectrum and $S_2$, where density-based estimation is unavoidable, the leading non-unit eigenvalue $\lambda_2$ (and hence $S_2$) is estimated much more precisely than higher-order eigenvalues, with the adaptive Gaussian kernel generally outperforming the standard kernel in the AR(1) designs and remaining competitive in the persistent TAR designs. Further simulations (Appendix~\ref{app:threshold}) show how to read the threshold decomposition of $\widetilde{B}_1$: two-class mobility rises in the tails of any mean-reverting process, whereas a deep trough marks a barrier between convergence clubs.

Finally, we apply this unified framework to five-year transitions in the balanced panel of 102 countries from the Penn World Table studied in \citet{FiaschiJohnsonHomogeneity}, focusing on the three subperiods in which the transition mechanism can be treated as time-homogeneous: 1970--1995, 2000--2010, and 2009--2019. Reporting each index with the estimator supported by our Monte Carlo results, density-based adaptive kernel estimation for $S_2$ and density-free estimation for $S_{\mathrm{lev}}^{(m)}$, $S_{\mathrm{rank}}^{(m)}$, and $\widetilde{B}_1^{(m)}$, we compare the mobility implied by each period's fitted transition law with the movements observed in the data. The dominant-mode index $S_2$ peaks in 2000--2010 (with paired country-bootstrap evidence at the 10\% level) and is very low both before and after, implying much shorter asymptotic half-lives in 2000--2010 than in the other two periods. This pattern accords with the finding in \citet{FiaschiJohnsonHomogeneity} of a unimodal stationary distribution in 2000--2010 versus multimodal stationary distributions in 1970--1995 and 2009--2019. The three displacement indices evaluated under the fitted invariant distribution $\hat{\pi}$ also attain their highest point estimates in 2000--2010, while the estimated displacement indices based on the observed marginals show no peak: level and absolute displacement decline across the three subperiods and rank displacement changes little. The threshold decomposition of $\widetilde{B}_1^{(m)}$ (Appendix~\ref{app:threshold}) locates this decline among the richer economies: the contribution of cut-offs above the world mean falls significantly (at the 1\% level) after 2000--2010, whereas that of cut-offs below it does not change. Repeating the analysis after dividing countries into low-, middle-, and high-income terciles based on their 1970 relative GDP per worker, the 2000--2010 peak in $S_2$ is most clearly detected among high-income countries (at the 5\% level), whereas differences across periods are less clear for low- and middle-income countries. This finding is relevant to the short-term $\beta$-convergence results for the 2000s reported by \citet{patel2021new} and \citet{kremer2022converging}, and aligns with the arguments of \citet{JohnsonEtAl2024} and \citet{Imam2026} that those dynamics are driven largely by countries at the top of the cross-country income distribution.

Section~\ref{sec:indices} develops the mobility indices as alternative weightings of the modal mobilities and illustrates them with Gaussian AR(1) and threshold autoregressive processes. Section~\ref{sec:estimation} presents the estimation methods and evaluates them in simulations, and Section~\ref{sec:application} applies the indices to cross-country GDP per worker. Section~\ref{sec:conclusions} concludes. The appendices give additional results on the Sommers--Conlisk decomposition (Appendix~\ref{app:sc}), asymptotic benchmarks for the estimators (Appendix~\ref{app:asymptotics}), the analysis of mobility by income cut-off, with both simulated and cross-country data (Appendix~\ref{app:threshold}), and the ten-year transition results (Appendix~\ref{app:tenyear}). Finally, Appendix~\ref{app:axioms} extends the mobility axioms of \citet{Shorrocks1978} and \citet{GewekeMarshallZarkin1986}, monotonicity in particular, to continuous state spaces and establishes which of them each index satisfies.

\section{Mobility indices and examples}\label{sec:indices}

Consider a discrete-time Markov process $\{X_t\}_{t=-\infty}^{\infty}$ taking values in a continuous state space $\mathcal{X} \subseteq \mathbb{R}$. Assuming that the requisite densities exist, let
\begin{equation}\label{eq:kernel}
    P(x, dz) = g(z \mid x)\,dz
\end{equation}
be the one-step transition kernel. Let $m_t(x)$ denote the marginal density of $X_t$ at time $t$, so that the next-period marginal is $m_{t+1}(z) = \int_{\mathcal{X}} g(z \mid x) m_t(x)\,dx$, and let $j_t(x,y) = m_t(x) g(y \mid x)$ denote the joint density of $(X_t, X_{t+1})$. When the process is in its stationary state, $m_t = m_{t+1} = \pi$, where $\pi$ is the invariant density solving $\pi(z) = \int_{\mathcal{X}} g(z \mid x)\pi(x)\,dx$, with invariant cumulative distribution function $F_\pi$, mean $\mu_\pi$, and variance $\sigma_\pi^2$.

Associated with the transition kernel is the one-step transition operator $T$, defined on measurable functions $f : \mathcal{X} \to \mathbb{R}$ by
\begin{equation}\label{eq:operator}
    (Tf)(x) = \int_{\mathcal{X}} f(z)\,P(x, dz) = \int_{\mathcal{X}} f(z) g(z \mid x)\,dz = \mathbb{E}[f(X_{t+1}) \mid X_t = x].
\end{equation}
When the process is ergodic with invariant density $\pi$, $T$ acts as a contraction on the Hilbert space $L^2(\pi)$ equipped with inner product $\langle f_1, f_2 \rangle_\pi = \int_{\mathcal{X}} f_1(x) f_2(x) \pi(x)\,dx$ and norm $\|f\|_\pi = \langle f, f \rangle_\pi^{1/2}$. A subscript $\pi$ on a moment ($\mathbb{E}_\pi$, $\operatorname{Var}_\pi$, $\operatorname{Cov}_\pi$, $\operatorname{Corr}_\pi$) means that it is computed in the stationary state, where $X_t$ and $X_{t+1}$ both have density $\pi$ and the pair $(X_t, X_{t+1})$ has joint density $j(x,y) = \pi(x) g(y \mid x)$. In this notation $\mathbb{E}_\pi f = \langle f, 1 \rangle_\pi$ and $\operatorname{Var}_\pi(f) = \|f - \mathbb{E}_\pi f\|_\pi^2$. The constant function $\gamma_1 \equiv 1$ is always an eigenfunction of $T$ with eigenvalue $\lambda_1 = 1$.

\subsection{Degeneracy of the Shorrocks index in continuous state space}\label{sec:shorrocks_degeneracy}

For a finite-state Markov chain with $n \times n$ transition matrix $P$, the \citet{Shorrocks1978} mobility index is
\begin{equation}\label{eq:shorrocks_finite}
    S(P) = \frac{n - \operatorname{tr}(P)}{n - 1}.
\end{equation}
It takes values near zero when most probability mass lies on the main diagonal of $P$ (high persistence) and values near one when off-diagonal transitions dominate. Because $\operatorname{tr}(P) = \sum_{k=1}^{n} \lambda_k$ where $1 = \lambda_1, \lambda_2, \dots, \lambda_n$ are the eigenvalues of $P$, \eqref{eq:shorrocks_finite} has the spectral representation
\begin{equation}\label{eq:shorrocks_spectral}
    S(P) = \frac{1}{n - 1} \sum_{k=2}^{n} (1 - \lambda_k).
\end{equation}
Thus, the Shorrocks index is the equally weighted average of the non-trivial modal mobilities $1 - \lambda_k$, where $\lambda_k$ measures the persistence of the $k$th mode.

In a continuous state space, suppose for motivation that $T$ is ergodic with a simple unit eigenvalue, reversible (self-adjoint on $L^2(\pi)$), and compact on $L^2(\pi)$. Its eigenvalues are then real and countable, and can be ordered as
\begin{equation}\label{eq:eigenvalues}
    \lambda_1=1, \quad |\lambda_2| \ge |\lambda_3| \ge \cdots, \quad \lambda_k \to 0 \text{ as } k \to \infty,
\end{equation}
and $L^2(\pi)$ admits a complete orthonormal basis $\{\gamma_k\}_{k \ge 1}$ of eigenfunctions of $T$, with $T\gamma_k = \lambda_k \gamma_k$ and $\gamma_1 \equiv 1$.\footnote{These are the Riesz--Schauder and Hilbert--Schmidt theorems for compact and for compact self-adjoint operators \citep[Theorems~VI.15 and~VI.16]{ReedSimon1980}. \citet[Section~2]{CarrascoFlorensRenault2007} present them for the conditional expectation operators used in econometrics, together with sufficient conditions for compactness.} Taking the literal limit $n \to \infty$ in \eqref{eq:shorrocks_spectral} causes the index to degenerate: since $1 - \lambda_k \to 1$ as $k \to \infty$, the Ces\`aro average satisfies
\begin{equation}\label{eq:shorrocks_limit}
    \lim_{n \to \infty} \frac{1}{n - 1} \sum_{k=2}^{n} (1 - \lambda_k) = 1
\end{equation}
for every compact transition operator, irrespective of its persistence.\footnote{The arithmetic means of a convergent sequence converge to the limit of the sequence \citep[Ch.~3, Exercise~14]{Rudin1976}; here the sequence is $1-\lambda_k$, whose limit is one because $\lambda_k \to 0$.}

A numerical example shows that this degeneracy is practically severe even for moderate discretizations. Discretize the stationary Gaussian AR(1) process of Subsection~\ref{sec:examples} into $n$ equiprobable classes bounded by the quantiles of its stationary distribution, as is common in empirical work. Table~\ref{tab:shorrocks_discretization} reports the exact Shorrocks index $S(P)$ of the resulting $n$-state transition matrix. For $\rho = 0.98$, a persistence comparable to that of relative GDP per worker over five years discussed in Section \ref{sec:application}, $S(P)$ rises from $0.128$ with $n = 2$ classes to $0.455$ with $n = 10$ and $0.903$ with $n = 100$. The same underlying process therefore looks almost immobile or almost perfectly mobile depending solely on an arbitrary discretization choice.

\subsection{Weighting the modal mobilities}\label{sec:spectral_weights}

The degeneracy in \eqref{eq:shorrocks_limit} is a consequence of the weights, not of the modal mobilities. A continuous-state index that would retain the spectral logic of \eqref{eq:shorrocks_spectral} could therefore take the form
\begin{equation}\label{eq:weighted_modal}
    \mathcal{I}(w) = \sum_{k=2}^{\infty} w_k (1 - \lambda_k),
\end{equation}
where the weights satisfy
\begin{equation}
\begin{aligned}
    w_k &\ge 0 \qquad \text{for every } k \ge 2, \\
    \sum_{k=2}^{\infty} w_k &= 1.
\end{aligned}
\end{equation}
We call $\mathcal{I}(w)$ the \textit{weighted modal mobility} associated with $w$. Each index proposed in this paper is $\mathcal{I}(w)$ for a specific choice of weights, namely $S_2 = \mathcal{I}(w^{\mathrm{dom}})$, $S_{\mathrm{lev}} = \mathcal{I}(w^{\mathrm{lev}})$, $S_{\mathrm{rank}} = \mathcal{I}(w^{\mathrm{rank}})$, and $\widetilde{B}_1 = \mathcal{I}(w^{B})$, with the weights given below. The two restrictions on $w$ are also those of the Shorrocks index itself, whose weights $1/(n-1)$ in \eqref{eq:shorrocks_spectral} are non-negative and sum to one. Since $\mathcal{I}(w)$ is a weighted average of the modal mobilities, it lies between the smallest and the largest modal mobility receiving positive weight, and $\mathcal{I}(w) = 0$ only if every such mode is perfectly persistent ($\lambda_k = 1$).  Excluded the equal weights since their finite-$n$ approximations converge to the degenerate limit \eqref{eq:shorrocks_limit}, the choice of $w$ is thus the substantive decision in measuring continuous-state mobility. The indices of this paper correspond to two main weighting schemes discussed below.

The first main scheme, discussed in Subsection~\ref{sec:s2}, places all weight on the slowest non-trivial mode, i.e. $w^{\mathrm{dom}}_2 = 1$ and $w^{\mathrm{dom}}_k = 0$ for $k \ge 3$, giving the dominant-mode index $S_2 = \mathcal{I}(w^{\mathrm{dom}}) = 1 - \lambda_2$.  $S_2$ is motivated by \citet{SommersConlisk1979}, and it measures the asymptotic rate at which the process forgets its initial state. The second main scheme, discussed in Subsection~\ref{sec:displacement_family}, uses the share of the stationary-state variance of an observable/estimated $f \in L^2(\pi)$ that is carried by mode $k$ as the weight on that mode's mobility $1 - \lambda_k$, $k=2,\ldots,\infty$. Writing $\tilde f = f - \mathbb{E}_\pi f$, these \emph{empirical weights} are
\begin{equation}
    w_k(f) = \frac{\langle \tilde f, \gamma_k \rangle_\pi^2}{\operatorname{Var}_\pi(f)},
\end{equation}
and the resulting index is:
\begin{equation}
	\label{eq:empirical_weights}
    \mathcal{I}(w(f)) = \sum_{k=2}^{\infty} w_k(f)(1 - \lambda_k) = 1 - \operatorname{Corr}_\pi\big(f(X_t), f(X_{t+1})\big).
\end{equation}
The weights are non-negative and sum to one by Parseval's identity, $\operatorname{Var}_\pi(f) = \|\tilde f\|_\pi^2 = \sum_{k=2}^{\infty} \langle \tilde f, \gamma_k \rangle_\pi^2$ (because $\tilde f$ is orthogonal to $\gamma_1 \equiv 1$), and the last equality in \eqref{eq:empirical_weights} follows from $\operatorname{Cov}_\pi(f(X_t), f(X_{t+1})) = \langle \tilde f, T\tilde f \rangle_\pi = \sum_{k=2}^{\infty} \lambda_k \langle \tilde f, \gamma_k \rangle_\pi^2$.\footnote{For Parseval's identity, see \citet[Section~2.1]{CarrascoFlorensRenault2007}. The covariance formula follows by substituting the expansion $\tilde f = \sum_{k=2}^{\infty} \langle \tilde f, \gamma_k \rangle_\pi \gamma_k$ and using $T\gamma_k = \lambda_k \gamma_k$ and the orthonormality of the $\gamma_k$. It is the expansion of a bivariate distribution in canonical variables of \citet{Lancaster1958}, applied to the pair $(X_t, X_{t+1})$; \citet{DarollesFlorensGourieroux2004} develop this canonical analysis for reversible Markov processes.} We call them empirical weights because they are fixed by an observed economic variable rather than by the operator alone, and the resulting indices can be estimated directly from the observed transitions. The level $f(x) = x$, the rank $f(x) = F_\pi(x)$, and the threshold indicators $f(x) = \mathbf{1}\{x \le c\}$ averaged over all cut-offs $c$ yield, respectively, the level-weighted index $S_{\mathrm{lev}}$, the rank-weighted index $S_{\mathrm{rank}}$, and the continuous-state Bartholomew index $\widetilde{B}_1$. These indices have a second, equivalent interpretation as \textit{normalized displacement indices}: they measure how far units move in one transition relative to independence, which is how we introduce them below and how they are estimated in Section~\ref{sec:estimation}. We further show that, in the stationary state, these indices can be written, respectively, as one minus the \textit{Pearson correlation coefficient} between successive values taken by the process, one minus the \textit{Spearman rank correlation} coefficient between those values, and one minus a weighted average of the correlation coefficients between successive values of the threshold indicators. This result provides a way to directly estimate the three displacement indices without having to first estimate the transition kernel as we do when estimating $\lambda_2$ in order to calculate $S_2$.

The weighting representation also orders the indices. Let $\lambda_+ = \sup_{k \ge 2} \lambda_k$ be the largest non-unit eigenvalue in algebraic order. Because $1 - \lambda_k \ge 1 - \lambda_+$ for every $k \ge 2$, every index of the form \eqref{eq:weighted_modal} satisfies $\mathcal{I}(w) \ge 1 - \lambda_+$; when $\lambda_2 \ge 0$, $\lambda_+ = \lambda_2$ and the dominant-mode index is the smallest of all weighted modal mobilities. Under stationarity, the empirical-weighted indices can therefore never fall below $S_2$. This lower bound uses both reversibility and $\pi$-weighting:\footnote{Reversibility is testable \citep{DarollesFlorensGourieroux2004}, but since neither the definition nor the estimation of our indices depends on it, we do not test reversibility in the empirical application.}
 for a non-reversible operator, such as the TAR of Subsection~\ref{sec:examples}, \eqref{eq:empirical_weights} continues to hold exactly with the eigenvalues and eigenfunctions of the
additive reversibilization $T_s = (T + T^*)/2$. Here $T^*$ is the adjoint of $T$ in $L^2(\pi)$, defined by $\langle f, Tg \rangle_\pi = \langle T^* f, g \rangle_\pi$ for all $f, g \in L^2(\pi)$; under stationarity it is the transition operator of the time-reversed process, $T^*f(x) = \mathbb{E}_\pi[f(X_t) \mid X_{t+1} = x]$, with transition density $g^*(y \mid x) = \pi(y)\,g(x \mid y)/\pi(x)$, and $T^* = T$ exactly when the process is reversible.\footnote{ The representation carries over because $\langle f, Tf \rangle_\pi = \langle f, T_s f \rangle_\pi$ for every real $f \in L^2(\pi)$, and since any real eigenvalue of $T$ satisfies $\lambda_2 \le \lambda_+(T_s)$, both $S_2$ and the empirical-weighted indices lie above $1 - \lambda_+(T_s)$, though $S_2$ is no longer guaranteed to be the smallest. Outside stationarity, the observed-marginal indices introduced below need not exceed $S_2$ (Section~\ref{sec:application}).}

\subsection{Dominant-mode weights: the index \texorpdfstring{$S_2$}{S2}}\label{sec:s2}

Placing all weight on the slowest mode answers the question \emph{how slowly does the process forget its initial distribution?} Following \citet{SommersConlisk1979} in the finite-state setting---and its applications to convergence speed by \citet{Rosenthal1995}, \citet{quah2001searching}, and \citet{kremer2001searching}---we focus on the leading non-unit eigenvalue $\lambda_2$ of $T$.
When $T$ is reversible and compact on $L^2(\pi)$, the $t$-step transition operator admits the spectral decomposition\footnote{The formula follows from the eigenfunction expansion of a compact self-adjoint operator \citep[Theorem~VI.16]{ReedSimon1980}, because $T^t\gamma_k = \lambda_k^t\gamma_k$. For finite-state reversible chains, see \citet[Section~12.1]{LevinPeres2017}.}
\begin{equation}\label{eq:sommers_conlisk_op}
    T^t = \Pi + \sum_{k=2}^{\infty} \lambda_k^t G_k, \qquad (G_k f)(x) = \langle f, \gamma_k \rangle_\pi \gamma_k(x),
\end{equation}
where $\gamma_k$ is the eigenfunction of $T$ associated with $\lambda_k$ (Subsection~\ref{sec:shorrocks_degeneracy}), $\Pi f = \langle f, 1 \rangle_\pi 1$ is the perfect-mobility projector, and $G_k$ projects onto the $k$th mode, that is, onto $\gamma_k$ (Appendix~\ref{app:sc} analyzes the validity of \eqref{eq:sommers_conlisk_op} more generally, including non-reversible processes with a separated dominant mode). Letting $r = |\lambda_2|$ be the spectral radius of the centred operator $T_0 = T - \Pi$, every observable $f \in L^2(\pi)$ satisfies
\begin{equation}\label{eq:decay_bound}
    \|T^t(f - \mathbb{E}_\pi f)\|_\pi \le r^t \|f - \mathbb{E}_\pi f\|_\pi,
\end{equation}
with equality attained by the slowest eigenfunction $\gamma_2$. The left-hand side is the standard deviation across initial states of the $t$-period-ahead conditional expectation of $f$, that is, how much the initial state still matters after $t$ periods. The bound says that this dependence dies out at least as fast as $r^t$ for every observable, because each mode $k$ is multiplied by $\lambda_k^t$ and no non-constant mode decays more slowly than the second.\footnote{By \eqref{eq:sommers_conlisk_op}, $\|T^t(f - \mathbb{E}_\pi f)\|_\pi^2 = \sum_{k=2}^{\infty} \lambda_k^{2t} \langle f, \gamma_k \rangle_\pi^2 \le r^{2t} \|f - \mathbb{E}_\pi f\|_\pi^2$. \citet[Section~2]{RobertsRosenthal1997} give the equivalence between this geometric decay in $L^2(\pi)$ and a spectral radius $r<1$ for general reversible Markov chains.}
 Equivalently, $r^t$ is the maximal absolute $t$-period autocorrelation across all observables $f \in L^2(\pi)$: whereas the empirical weights of \eqref{eq:empirical_weights} fix one observable and average over modes, $S_2$ looks at the most persistent observable of all.

When $\lambda_2$ is real and non-negative, we define the \emph{dominant-mode mobility index} as
\begin{equation}\label{eq:s2_def}
    S_2 = 1 - \lambda_2
\end{equation}
(and more generally $S_2 = 1 - |\lambda_2| = 1 - r$ when $\lambda_2$ may be negative or complex). In the notation of \eqref{eq:weighted_modal}, $S_2$ places weight one on the slowest non-constant mode and weight zero on all faster modes. Its associated asymptotic half-life,
\begin{equation}\label{eq:halflife}
    t_{1/2} = \frac{-\log 2}{\log |\lambda_2|},
\end{equation}
measures the number of periods required for deviations along the slowest mode to decay by half \citep{Shorrocks1978,kremer2001searching}. Unlike the empirical-weighted indices of Subsection~\ref{sec:displacement_family}, $S_2$ is invariant to any measurable bijection of the state space, depends solely on the transition operator $T$ and not on the current marginal $m_t$ (nor does it use the invariant density $\pi$ as a separate weight, since $\pi$ is itself determined by $T$), and cannot be computed from sample moments of $(X_t, X_{t+1})$ alone.

\subsection{Empirical weights: normalized displacement indices}\label{sec:displacement_family}

The empirical-weighted indices of \eqref{eq:empirical_weights} admit a direct definition independent of reversibility and compactness of the transition operator $T$. They measure how far units move during a single transition relative to what would be observed if destinations were independent of origins. Let $d : \mathcal{X} \times \mathcal{X} \to [0, \infty)$ be a symmetric distance (or discrepancy) function with $d(x,x) = 0$. For a transition pair $(X_t, X_{t+1})$, define the \textit{normalized displacement index }associated with $d$ as
\begin{equation}\label{eq:master_displacement}
    M_d = \frac{\mathbb{E}\big[d(X_t, X_{t+1})\big]}{\mathbb{E}\big[d(X_t, X'_{t+1})\big]},
\end{equation}
where $X'_{t+1}$ is drawn from the marginal distribution of $X_{t+1}$ independently of $X_t$.

The numerator averages $d$ over the joint distribution of successive states. The denominator averages the same $d$ over the product of the origin and destination marginals. With origin density $m_t$ and destination density $m_{t+1}$, the two expectations are
\[
\begin{aligned}
    \mathbb{E}[d(X_t, X_{t+1})] &= \iint_{\mathcal{X} \times \mathcal{X}} d(x,y) m_t(x) g(y \mid x)\,dy\,dx, \\
    \mathbb{E}[d(X_t, X'_{t+1})] &= \iint_{\mathcal{X} \times \mathcal{X}} d(x,y) m_t(x) m_{t+1}(y)\,dy\,dx.
\end{aligned}
\]
The choice of marginals gives two versions of the index.
\begin{itemize}
    \item \emph{Stationary ($\pi$-weighted) indices.} Set $m_t = m_{t+1} = \pi$ in the two expectations. The numerator then uses the stationary joint density $\pi(x)g(y \mid x)$, and the denominator uses $\pi(x)\pi(y)$. We denote these indices by $S_{\mathrm{lev}}$, $S_{\mathrm{rank}}$, and $\widetilde{B}_q$. Under the spectral conditions in Subsection~\ref{sec:spectral_weights}, they admit the modal-weight representation \eqref{eq:empirical_weights}.
    \item \emph{Observed-marginal ($m$-weighted) indices.} Use the observed origin and destination densities $m_t$ and $m_{t+1}$ in the two expectations. We denote the resulting indices by $S_{\mathrm{lev}}^{(m)}$, $S_{\mathrm{rank}}^{(m)}$, and $\widetilde{B}_q^{(m)}$. These are the observed-marginal indices we estimate and test in Section~\ref{sec:application}.
\end{itemize}
Whenever $m_t = \pi$, the two versions coincide identically. Outside stationarity, they answer different questions: the observed-marginal indices describe the one-step mobility actually experienced by units distributed according to $m_t$, whereas the $\pi$-weighted indices describe the one-step mobility the process would exhibit in its long-run invariant state. In every case, $M_d = 0$ under complete immobility ($X_{t+1} = X_t$ almost surely) and $M_d = 1$ under independence ($X_{t+1} \perp X_t$).

Within the unified form \eqref{eq:master_displacement}, three choices of the metric $d$ yield the displacement indices used throughout the paper.

\subsubsection{Level-weighted index (\texorpdfstring{$S_{\mathrm{lev}}$}{S-lev} and \texorpdfstring{$S_{\mathrm{lev}}^{(m)}$}{S-lev(m)})}\label{sec:slev}

Setting $d(x,y) = (y - x)^2$ in \eqref{eq:master_displacement} under the stationary law $\pi$ gives the \textit{level-weighted index}
\begin{equation}\label{eq:slev_def}
    S_{\mathrm{lev}} = \frac{\iint_{\mathcal{X} \times \mathcal{X}} \pi(x) g(y \mid x) (y - x)^2\,dy\,dx}{\iint_{\mathcal{X} \times \mathcal{X}} \pi(x) \pi(y) (y - x)^2\,dy\,dx}
    = \frac{1}{2\sigma_\pi^2} \iint_{\mathcal{X} \times \mathcal{X}} \pi(x) g(y \mid x) (y - x)^2\,dy\,dx,
\end{equation}
provided $\sigma_\pi^2 = \operatorname{Var}_\pi(X) < \infty$. Expanding $(y - x)^2 = [(y - \mu_\pi) - (x - \mu_\pi)]^2$ and integrating against $\pi(x)g(y \mid x)$ gives $2\sigma_\pi^2 - 2\operatorname{Cov}_\pi(X_t, X_{t+1})$, so that
\begin{equation}\label{eq:slev_corr}
    S_{\mathrm{lev}} = 1 - \frac{\operatorname{Cov}_\pi(X_t, X_{t+1})}{\sigma_\pi^2} = 1 - \operatorname{Corr}_\pi(X_t, X_{t+1}).
\end{equation}
Perfect immobility ($\operatorname{Cov}_\pi(X_t, X_{t+1}) = \sigma_\pi^2$) gives $S_{\mathrm{lev}} = 0$, independence ($\operatorname{Cov}_\pi(X_t, X_{t+1}) = 0$) gives $S_{\mathrm{lev}} = 1$, and perfect negative dependence ($\operatorname{Cov}_\pi(X_t, X_{t+1}) = -\sigma_\pi^2$) gives $S_{\mathrm{lev}} = 2$.\footnote{Because $T$ is a contraction on $L^2(\pi)$, $|\operatorname{Corr}_\pi(f(X_t), f(X_{t+1}))| \le 1$ for every observable $f$, so $S_{\mathrm{lev}}$, $S_{\mathrm{rank}}$, and $\widetilde{B}_1$ lie in $[0,2]$ in general. They lie in $[0,1]$ whenever every observable is non-negatively autocorrelated, or whenever the process is positive quadrant dependent, that is, $\Pr(X_t \le a, X_{t+1} \le b) \ge \Pr(X_t \le a)\Pr(X_{t+1} \le b)$ for all $a, b$ \citep{Lehmann1966}: by Hoeffding's identity, the covariances of the level, of the rank, and of the threshold indicators are then all non-negative.}

Outside stationarity, substituting the observed joint law $m_t(x)g(y \mid x)$ and product marginal $m_t(x)m_{t+1}(y)$ into \eqref{eq:master_displacement} with $d(x,y) = (y-x)^2$ gives
\begin{equation}\label{eq:slev_m}
    S_{\mathrm{lev}}^{(m)} = \frac{\mathbb{E}[(X_{t+1} - X_t)^2]}{\operatorname{Var}(X_t) + \operatorname{Var}(X_{t+1}) + (\mathbb{E}[X_{t+1}] - \mathbb{E}[X_t])^2}
    = 1 - \rho_{\mathrm{CC}}(X_t, X_{t+1}),
\end{equation}
where
\begin{equation}\label{eq:concordance_corr}
    \rho_{\mathrm{CC}}(X_t, X_{t+1}) = \frac{2\operatorname{Cov}(X_t, X_{t+1})}{\operatorname{Var}(X_t) + \operatorname{Var}(X_{t+1}) + (\mathbb{E}[X_{t+1}] - \mathbb{E}[X_t])^2}
\end{equation}
is \citet{Lin1989}'s concordance correlation coefficient. Whenever $\operatorname{Cov}(X_t, X_{t+1}) > 0$, $\rho_{\mathrm{CC}}$ is strictly smaller than the Pearson correlation $\operatorname{Corr}(X_t, X_{t+1})$ if either the mean or the variance shifts between $t$ and $t+1$, so $S_{\mathrm{lev}}^{(m)}$ captures both reshuffling and marginal shifts; when $m_t = m_{t+1} = \pi$, \eqref{eq:slev_m} collapses to \eqref{eq:slev_corr}.

When the transition operator $T$ is reversible and compact on $L^2(\pi)$, applying \eqref{eq:empirical_weights} with $f(x) = x$ gives
\begin{equation}\label{eq:slev_spectral}
    S_{\mathrm{lev}} = \sum_{k=2}^{\infty} w_k^{\mathrm{lev}} (1 - \lambda_k),
\end{equation}
where
\begin{equation}
\begin{aligned}
    w_k^{\mathrm{lev}} &= \frac{\langle x - \mu_\pi, \gamma_k \rangle_\pi^2}{\sigma_\pi^2} \ge 0, \\
    \sum_{k=2}^{\infty} w_k^{\mathrm{lev}} &= 1.
\end{aligned}
\end{equation}
In this representation, $S_{\mathrm{lev}}$ weights each modal mobility $1 - \lambda_k$ by the share of the stationary variance of $X$ that the mode explains.

\subsubsection{Rank-weighted index (\texorpdfstring{$S_{\mathrm{rank}}$}{S-rank} and \texorpdfstring{$S_{\mathrm{rank}}^{(m)}$}{S-rank(m)})}\label{sec:srank}

Setting $d(x,y) = [F_\pi(y) - F_\pi(x)]^2$ in \eqref{eq:master_displacement} under the stationary law $\pi$ gives the \textit{rank-weighted index}
\begin{equation}\label{eq:srank_def}
    S_{\mathrm{rank}} = 6 \iint_{\mathcal{X} \times \mathcal{X}} \pi(x) g(y \mid x) [F_\pi(y) - F_\pi(x)]^2\,dy\,dx.
\end{equation}
As $F_\pi(X_t)$ is uniformly distributed on $[0,1]$ with variance $1/12$, the independence denominator equals $2 \cdot (1/12) = 1/6$. Equivalently,
\begin{equation}\label{eq:srank_spearman}
    S_{\mathrm{rank}} = 1 - \operatorname{Corr}_\pi\big(F_\pi(X_t), F_\pi(X_{t+1})\big) = 1 - \rho_{S,\pi}(X_t, X_{t+1}),
\end{equation}
where $\rho_{S,\pi}$ is Spearman's rank correlation under the stationary law. Unlike $S_{\mathrm{lev}}$, $S_{\mathrm{rank}}$ is invariant to any strictly increasing transformation of the state variable (such as levels versus logarithms) and requires no moment conditions on $X$, because $F_\pi$ is bounded and hence $F_\pi \in L^2(\pi)$ always holds.

When the transition operator $T$ is reversible and compact on $L^2(\pi)$, applying \eqref{eq:empirical_weights} with $f = F_\pi$ gives
\begin{equation}\label{eq:srank_spectral}
    S_{\mathrm{rank}} = \sum_{k=2}^{\infty} w_k^{\mathrm{rank}} (1 - \lambda_k),
\end{equation}
where
\begin{equation}
\begin{aligned}
    w_k^{\mathrm{rank}} &= 12\, \langle F_\pi - 1/2, \gamma_k \rangle_\pi^2 \ge 0, \\
    \sum_{k=2}^{\infty} w_k^{\mathrm{rank}} &= 1.
\end{aligned}
\end{equation}
Both $S_{\mathrm{lev}}$ and $S_{\mathrm{rank}}$ average the same modal mobilities $1 - \lambda_k$, differing only in the observable projected onto the eigenbasis: the centred level $x - \mu_\pi$ versus the centred rank $F_\pi(x) - 1/2$. Because $F_\pi$ compresses the tails, the two indices load differently on the spectrum.\footnote{In the Gaussian AR(1) with parameter $\rho$, for example, $x - \mu_\pi$ loads entirely on the first non-trivial Hermite polynomial so $S_{\mathrm{lev}} = 1 - \rho$, whereas $\Phi(z) - 1/2$ is an odd function that loads on all odd-degree Hermite polynomials (with zero projection on even-degree ones), giving $S_{\mathrm{rank}} = 1 - (6/\pi)\arcsin(\rho/2)$.}

Outside stationarity, the observed-marginal rank index $S_{\mathrm{rank}}^{(m)}$ applies \eqref{eq:master_displacement} with $d(x,y) = [F_m(y) - F_m(x)]^2$ for a reference distribution function $F_m$ that is common to origins and destinations, so that \eqref{eq:master_displacement} keeps its form. When $m_t = m_{t+1} = \pi$, any such reference equals $F_\pi$ and $S_{\mathrm{rank}}^{(m)} = S_{\mathrm{rank}}$. Outside stationarity, however, no common reference can separate rank reshuffling from changes in the marginal distribution: if the whole distribution shifts or contracts while ranks are preserved, $F_m(X_{t+1}) - F_m(X_t) \neq 0$ and $S_{\mathrm{rank}}^{(m)} > 0$. Like $S_{\mathrm{lev}}^{(m)}$, $S_{\mathrm{rank}}^{(m)}$ therefore records both reshuffling and marginal shifts. The reference distributions used by our estimators are specified in Section~\ref{sec:estimation}.

\subsubsection{Absolute displacement index (\texorpdfstring{$\widetilde{B}_q$}{B-tilde-q}, \texorpdfstring{$\widetilde{B}_1$}{B-tilde-1}, and \texorpdfstring{$\widetilde{B}_1^{(m)}$}{B-tilde-1(m)})}\label{sec:bartholomew}

For a finite Markov chain with $n$ states, \citet[p.~24]{Bartholomew1973} proposed the displacement index $D = \sum^n_i \pi_i \sum^n_j p_{ij} |i - j|$, measuring the expected number of state boundaries crossed in one transition. Generalizing the $\ell_1$ distance to $|y - x|^q$ for $0 < q \le 2$ and applying the normalization \eqref{eq:master_displacement} yields the scale-free family
\begin{equation}\label{eq:bp_def}
    \widetilde{B}_q = \frac{\iint_{\mathcal{X} \times \mathcal{X}} \pi(x) g(y \mid x) |y - x|^q\,dy\,dx}{\iint_{\mathcal{X} \times \mathcal{X}} \pi(x) \pi(y) |y - x|^q\,dy\,dx}, \qquad \text{ with } 0 < q \le 2,
\end{equation}
provided $\mathbb{E}_\pi[|X|^q] < \infty$.\footnote{See Eq.~(2.1) in \citet{AebiNeusserSteiner2004} for a finite-state precedent.} Setting $q = 2$ recovers the level-weighted index identically: $\widetilde{B}_2 = S_{\mathrm{lev}}$. Setting $q = 1$ yields the normalized continuous-state Bartholomew index $\widetilde{B}_1$, which requires only $\mathbb{E}_\pi[|X|] < \infty$ to exist (and $\mathbb{E}_\pi[X^2] < \infty$ for the asymptotic normality of its density-free estimator; see Appendix~\ref{app:asymptotics}) and is less sensitive to extreme values than $S_{\mathrm{lev}}$.

\begin{samepage}
Let $J_c(x)=\mathbf{1}\{x\le c\}$ indicate whether $x$ is at or below the cut-off $c$. The squared difference of the two indicators equals one exactly for cut-offs between $x$ and $y$. Thus
\begin{equation}\label{eq:threshold_identity}
    |y-x| = \int_{\mathbb{R}} [J_c(x)-J_c(y)]^2\,dc.
\end{equation}
\end{samepage}

Let $v_c = F_\pi(c)[1-F_\pi(c)]$ be the stationary variance of $J_c(X_t)$. For $v_c>0$, let $\rho_c=\operatorname{Corr}_\pi(J_c(X_t),J_c(X_{t+1}))$. In the numerator of $\widetilde{B}_1$, the two states in \eqref{eq:threshold_identity} are successive observations $(X_t,X_{t+1})$ in the stationary process, so the indicators have covariance $v_c\rho_c$. In the denominator, the states $X$ and $X'$ are independent draws from $\pi$, so their indicators have zero covariance. In both cases the indicators have the same mean and variance $v_c$. Taking expectations of \eqref{eq:threshold_identity} therefore gives
\[
\begin{aligned}
	\mathbb{E}_\pi |X_{t+1}-X_t| &= 2\int_{\{c:\,v_c>0\}} v_c(1-\rho_c)\,dc,\\
	\mathbb{E}|X-X'| &= 2\int_{\mathbb{R}} v_c\,dc.
\end{aligned}
\]
Cut-offs with $v_c=0$ contribute zero. Taking the ratio gives
\begin{equation}\label{eq:b1_threshold}
	\widetilde{B}_1 = \int_{\{c:\,v_c>0\}} w(c) M(c)\,dc = 1-r_1, \qquad M(c) \equiv 1-\rho_c,
\end{equation}
where
\begin{equation}
	r_1 \equiv \int_{\{c:\,v_c>0\}} w(c)\,\rho_c\,dc, \qquad
	w(c) \equiv \frac{v_c}{\int_{\mathbb{R}} v_s\,ds}.
\end{equation}
The weighted indicator autocorrelation $r_1$ thus plays the same role for $\widetilde{B}_1$ as the Pearson autocorrelation for $S_{\mathrm{lev}}$ and the Spearman autocorrelation for $S_{\mathrm{rank}}$.

For a cut-off with $v_c>0$, let $P_c$ be the matrix of stationary one-step transition probabilities between the classes $X\le c$ and $X>c$, with crossing probabilities $\eta_{12}(c)$ and $\eta_{21}(c)$. Under stationarity the two crossing flows are equal, $F_\pi(c)\,\eta_{12}(c)=[1-F_\pi(c)]\,\eta_{21}(c)$. Dividing the total crossing probability by its value under independence and using the trace index of \citet[p.~1017]{Shorrocks1978} with $n=2$ in \eqref{eq:shorrocks_finite} gives
\[
    M(c) = \frac{F_\pi(c)\,\eta_{12}(c)+[1-F_\pi(c)]\,\eta_{21}(c)}{2F_\pi(c)[1-F_\pi(c)]}
         = \eta_{12}(c)+\eta_{21}(c) = 2-\operatorname{tr}(P_c)=S(P_c).
\]

When the transition operator $T$ is reversible and compact on $L^2(\pi)$, let $w(J_c)=(w_k(J_c))_{k\ge 2}$ be the modal weights of $J_c$ from Subsection~\ref{sec:spectral_weights}. For each cut-off with $v_c>0$, applying \eqref{eq:empirical_weights} to $f=J_c$ gives
\[
    \mathcal{I}(w(J_c)) = 1-\operatorname{Corr}_\pi\big(J_c(X_t),J_c(X_{t+1})\big) = 1-\rho_c.
\]
Here $w_k(J_c)=\langle J_c-F_\pi(c),\gamma_k\rangle_\pi^2/v_c$ is the share of the stationary variance of $J_c$ carried by mode $k$. Averaging the identity across cut-offs gives
\begin{equation}\label{eq:b1_spectral}
    \widetilde{B}_1 = \sum_{k=2}^{\infty} w_k^{B} (1 - \lambda_k),
\end{equation}
where
\begin{equation}
\begin{aligned}
    w_k^{B} &\equiv \int_{\{c:\,v_c>0\}} w(c)\,w_k(J_c)\,dc \ge 0, \\
    \sum_{k=2}^{\infty} w_k^{B} &= 1.
\end{aligned}
\end{equation}
These are averages of the non-negative modal weights $w_k(J_c)$, which sum to one at each cut-off, under the density $w(c)$. Outside stationarity, the observed-marginal index $\widetilde{B}_1^{(m)}$ satisfies the exact analogue
\begin{equation}\label{eq:b1_threshold_m}
    \widetilde{B}_1^{(m)} = \int_{\mathbb{R}} w_t(c) M_t(c)\,dc,
\end{equation}
where $M_t(c)$ is the ratio of observed to independence crossing frequencies at cut-off $c$ and $w_t(c)$ is proportional to the independence crossing frequency $F_t(c)[1 - F_{t+1}(c)] + F_{t+1}(c)[1 - F_t(c)]$, with $F_t$ the distribution function of $m_t$. Only cut-offs with a positive independence crossing frequency enter the integral. This decomposition shows where in the cross-country income distribution mobility takes place.\footnote{Appendix~\ref{app:threshold} studies the curve $M(c)$ in detail, first in Monte Carlo experiments on the AR(1) and TAR processes of Subsection~\ref{sec:examples}, and then in the Penn World Table data of Section~\ref{sec:application}.}
Table~\ref{tab:indices_summary} summarizes the indices, their modal weights, and their definitions under stationarity and observed-marginal weighting.

\subsection{Two example processes}\label{sec:examples}

In this section, we use a Gaussian AR(1) and a threshold autoregression (TAR) to illustrate how the indices relate one-step movement to long-run persistence. Both processes serve as data-generating processes in the Monte Carlo analysis in Subsection~\ref{sec:mc}.

\paragraph{Gaussian AR(1) process.}
The first example is a stationary Gaussian AR(1) process:
\begin{equation}\label{eq:ar1}
    X_t = \rho X_{t-1} + \epsilon_t, \qquad \epsilon_t \sim \mathcal{N}(0, \sigma_\epsilon^2) \text{ i.i.d.}, \qquad |\rho| < 1.
\end{equation}
The stationary distribution is $\pi = \mathcal{N}(0, \sigma_\pi^2)$ with $\sigma_\pi^2 = \sigma_\epsilon^2 / (1 - \rho^2)$, and the one-step transition density is
\begin{equation*}
    g(y \mid x) = \frac{1}{\sqrt{2\pi\sigma_\epsilon^2}} \exp\!\left( -\frac{(y - \rho x)^2}{2\sigma_\epsilon^2} \right).
\end{equation*}
Because $(X_t, X_{t+1})$ are jointly Gaussian with equal marginal means and variances and correlation $\rho$, the joint density $\pi(x) g(y \mid x)$ is symmetric in $(x, y)$. The process therefore satisfies detailed balance and is reversible, so $T$ is self-adjoint on $L^2(\pi)$ with real eigenvalues. Since $T$ is also compact, its eigenfunctions, the normalized Hermite polynomials, form a complete orthonormal basis of $L^2(\pi)$ with eigenvalues $\lambda_k = \rho^{k-1}$ for $k = 1, 2, \dots$.

All four indices have exact closed forms for the Gaussian AR(1)%
: $S_2 = 1 - \rho$ (for $\rho \ge 0$), $S_{\mathrm{lev}} = 1 - \rho$, $S_{\mathrm{rank}} = 1 - \frac{6}{\pi}\arcsin(\rho/2)$, and $\widetilde{B}_1 = \sqrt{1 - \rho}$. Notice that $S_{\mathrm{lev}} = S_2$ because the centred level $x$ is itself the dominant eigenfunction $\gamma_2$, whereas $S_{\mathrm{rank}}$ and $\widetilde{B}_1$ load on higher-order modes as well and therefore exceed $S_2$ for $\rho \in (0,1)$.

\paragraph{Threshold autoregressive (TAR) process.}
The second example is a two-regime threshold autoregression (TAR):
\begin{equation}\label{eq:tar}
    X_t =
    \begin{cases}
        (1 - \rho_1)\mu_1 + \rho_1 X_{t-1} + \epsilon_{1t}, & X_{t-1} < \theta, \\
        (1 - \rho_2)\mu_2 + \rho_2 X_{t-1} + \epsilon_{2t}, & X_{t-1} \ge \theta,
    \end{cases}
\end{equation}
where $|\rho_1|, |\rho_2| < 1$, $\mu_1 < \theta < \mu_2$, and $\epsilon_{it} \sim \mathcal{N}(0, \sigma_i^2)$ i.i.d.\ for $i = 1, 2$. Because $\mu_1 < \theta < \mu_2$, the two regimes' attracting points lie on opposite sides of the threshold $\theta$, creating two basins of attraction. Such dynamics arise naturally in models of economic growth with threshold externalities that generate convergence clubs \citep{AzariadisDrazen1990,DurlaufJohnson1995}, where club membership is determined by which side of $\theta$ a country occupies.

\citet{ChanEtAl1985} show that, apart from boundary cases, the TAR process is ergodic with a unique stationary distribution if and only if $\rho_1 < 1$, $\rho_2 < 1$, and $\rho_1 \rho_2 < 1$, conditions satisfied by our specification. Writing $\phi(\cdot; \mu, \sigma^2)$ for the normal density with mean $\mu$ and variance $\sigma^2$, the invariant density $\pi$ solves
\begin{equation}\label{eq:tar_invariant}
    \pi(y) = \int_{-\infty}^{\theta} \phi\!\big(y;\, (1-\rho_1)\mu_1 + \rho_1 x,\, \sigma_1^2\big) \pi(x)\,dx
           + \int_{\theta}^{\infty} \phi\!\big(y;\, (1-\rho_2)\mu_2 + \rho_2 x,\, \sigma_2^2\big) \pi(x)\,dx.
\end{equation}
Unlike the Gaussian AR(1), the TAR process is generally not reversible, and \eqref{eq:tar_invariant} has no elementary closed-form solution. When the basins are sufficiently separated that threshold crossings are rare, the process behaves like two local AR(1) processes linked by infrequent jumps across $\theta$. In this case, $\pi$ is approximately a two-component Gaussian mixture with regime weights $w_1 = p_{21}/(p_{12}+p_{21})$ and $w_2 = 1 - w_1$, where $p_{12} = \Pr(X_{t+1} \ge \theta \mid X_t < \theta)$ and $p_{21} = \Pr(X_{t+1} < \theta \mid X_t \ge \theta)$ are the one-step crossing probabilities, and the spectrum of $T$ is approximately $\{1,\, 1 - p_{12} - p_{21},\, \rho_1,\, \rho_2,\, \rho_1^2,\, \rho_2^2,\, \dots\}$: a slow switching mode, which records the side of $\theta$ that a unit occupies, and the local AR(1) modes within each basin. When $1 - p_{12} - p_{21} > \max\{\rho_1, \rho_2\}$, the switching mode is the dominant non-trivial mode. The approximation describes the structure of the spectrum rather than its exact values: in our Monte Carlo designs $p_{12} + p_{21}$ overstates $1 - \lambda_2$ by a factor of about $2$ (baseline TAR) and $1.6$ (persistent TAR).

\begin{figure}[H]
	\centering
	\includegraphics[width=\linewidth]{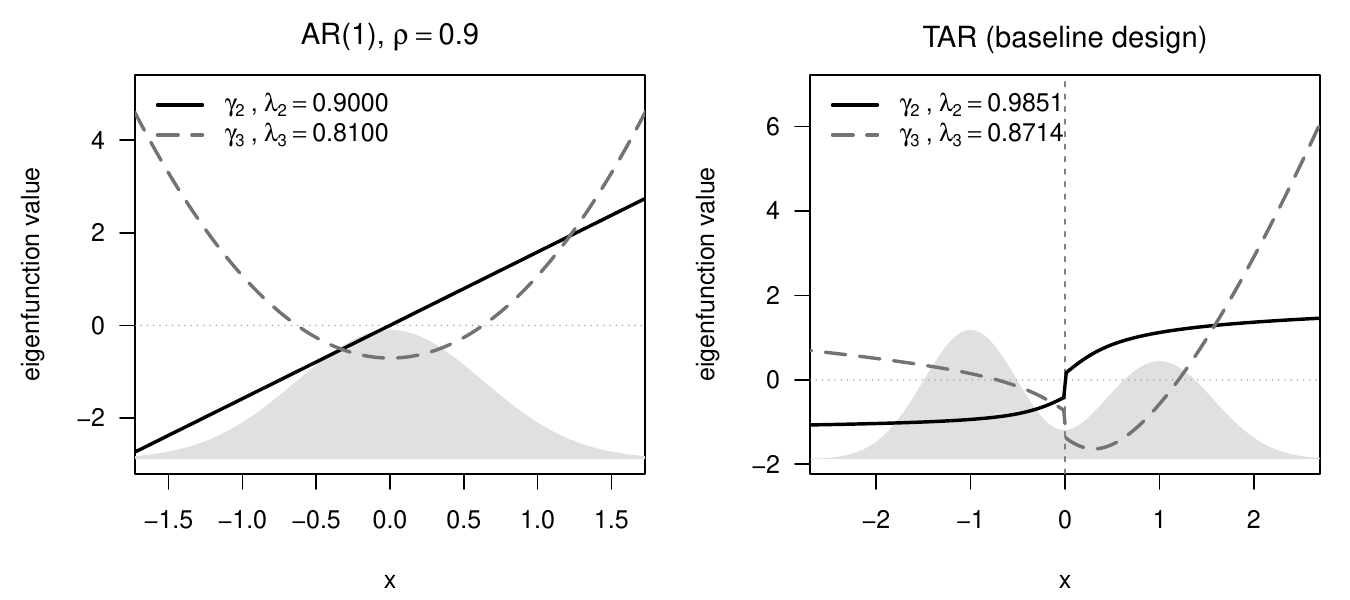}
	\caption{The two slowest non-constant modes of the transition operator: eigenfunctions $\gamma_2$ (solid) and $\gamma_3$ (dashed) of the AR(1) with $\rho=0.9$ and of the baseline TAR design, computed from a 300-cell discretization of the true transition law and normalized to have mean zero and unit variance under $\pi$. The shaded area is the invariant density (rescaled); the dashed vertical line in the right panel is the threshold $\theta=0$.}\label{fig:eigenfunctions}
\end{figure}

Figure~\ref{fig:eigenfunctions} illustrates what a mode represents in the two examples by plotting the first two non-constant eigenfunctions, $\gamma_2$ and $\gamma_3$, for the AR(1) with $\rho = 0.9$ and for the baseline TAR design of Subsection~\ref{sec:mc}, computed from a 300-cell discretization of the true transition law and normalized to have mean zero and unit variance under $\pi$. For the AR(1), $\gamma_2$ is linear and $\gamma_3$ is quadratic (the first two Hermite polynomials), so the slowest mode is simply the level deviation from the mean, decaying at rate $\rho$. For the TAR, $\gamma_2$ is close to a step function jumping at $\theta$ (about 96\% of its variance under $\pi$ is the difference between the two basin means), so the slowest mode is \emph{club membership} and $\lambda_2 = 0.9851$ measures how slowly the process forgets in which club a unit began. By contrast, $\gamma_3$ ($\lambda_3 = 0.8714$) varies within the basins: 96\% of its variance lies in the upper basin, where it is nearly linear in $x$ (correlation $0.96$ with $x$ within that basin), capturing \emph{within-club} persistence.
This separation of time scales highlights why the two weighting schemes are complementary: $S_2$ isolates the slow between-club switching mode $\gamma_2$, whereas the displacement indices $S_{\mathrm{lev}}$, $S_{\mathrm{rank}}$, and $\widetilde{B}_1$ combine between-club switching and within-club movement according to their respective metric weights.

\section{Estimation and finite-sample performance}\label{sec:estimation}

Suppose we observe $N$ origin--destination transition pairs $(x_s, y_s)$, $s = 1, \dots, N$, generated by the Markov process \eqref{eq:kernel}, either along a single ergodic trajectory or across a panel of $C$ independent units (such as countries). The conceptual duality between dominant-mode and empirical weights in Section~\ref{sec:indices} leads directly to two complementary estimation strategies, which we present in the order of the indices in Section~\ref{sec:indices}: \emph{density-based} estimation for the transition operator, its spectrum, $S_2$, and the $\pi$-weighted long-run measures (Subsection~\ref{sec:est_db}), and \emph{density-free} estimation for the observed-marginal displacement indices (Subsection~\ref{sec:est_df}). Subsections~\ref{sec:mc}--\ref{sec:mc_indices} evaluate both strategies in Monte Carlo experiments, and Subsection~\ref{sec:est_summary} summarizes the resulting estimation choices.

\subsection{Density-based estimation of the transition operator, spectrum, and \texorpdfstring{$\pi$}{pi}-weighted indices}\label{sec:est_db}

Let $\hat{j}(x,y)$ estimate the joint density $j(x,y)$ of an origin--destination pair, and let $\hat{m}(x) = \int_{\mathcal{X}} \hat{j}(x,y)\,dy$ be its implied origin marginal density. For $\hat{m}(x)>0$, we estimate the conditional transition density $g(y \mid x)$ by
\begin{equation}\label{eq:cond_density_hat}
    \hat{g}(y \mid x) = \frac{\hat{j}(x, y)}{\hat{m}(x)}.
\end{equation}

We consider two nonparametric estimators of $j(x, y)$: a standard Gaussian kernel estimator and an adaptive Gaussian kernel estimator \citep[p.~101]{silverman86}. Writing $z = (x, y)^\top$ and $z_s = (x_s, y_s)^\top$, the adaptive estimator is
\begin{equation}\label{eq:adaptive_kernel}
    \hat{j}(x, y) = \frac{1}{N h^2} \sum_{s=1}^{N} \frac{1}{\ell_s^2 |S|^{1/2}}\, K\!\left( \frac{(z - z_s)^\top S^{-1} (z - z_s)}{h^2 \ell_s^2} \right),
\end{equation}
where $K(v) = (2\pi)^{-1}\exp(-v/2)$ is the bivariate standard normal kernel written as a function of the squared Mahalanobis distance, $S$ is the sample covariance matrix of $(x_s, y_s)$. The global bandwidth $h$ is the geometric mean of the two standardized univariate Sheather--Jones plug-in bandwidths \citep{SheatherJones1991}. It is of order $N^{-1/5}$, i.e. $h \asymp N^{-1/5}$. The local bandwidth factors are $\ell_s = [\tilde{j}(x_s, y_s) / G]^{-\alpha}$, where $\tilde{j}$ is a pilot standard kernel estimate ($\ell_s \equiv 1$), $G$ is the geometric mean of $\{\tilde{j}(x_s, y_s)\}_{s=1}^{N}$, and the sensitivity parameter is set to $\alpha = 0.5$ \citep[p.~103]{silverman86}. The standard kernel estimator corresponds to $\alpha = 0$ ($\ell_s = 1$ for all $s$).

\paragraph{Grid discretization, spectrum, and \texorpdfstring{$S_2$}{S2}.}
To compute the spectrum and operator functionals numerically, we discretize $\hat{g}(y \mid x)$ on an $M \times M$ regular grid covering a bounded interval $[a, b]$ with cell boundaries $a = b_0 < b_1 < \dots < b_M = b$ and cell midpoints $x_1, \dots, x_M$.\footnote{Choosing $[a, b]$ wide enough to avoid tail truncation is essential for accurate eigenvalue estimation: discretizing the exact Gaussian AR(1) kernel with $\rho = 0.8$ at $\pm 3.5$ standard deviations produces a $-29\%$ error in $\lambda_6$, whereas at $\pm 5$ standard deviations the error drops to $-1.8\%$. Refining $M$ on a truncated range does not eliminate truncation bias.} Integrating $\hat{g}(y \mid x_i)$ over destination cell $j$ (and normalizing each row to sum to one) produces the $M \times M$ row-stochastic transition matrix $\widehat{P} = (\widehat{P}_{ij})$. Its eigenvalues $\hat{\lambda}_1=1, \hat{\lambda}_2, \dots, \hat{\lambda}_M$ estimate the leading spectrum of $T$, and the dominant-mode mobility index is estimated by
\begin{equation}\label{eq:s2_hat}
    \widehat{S}_2 = 1 - \hat{\lambda}_2 \qquad (\text{or } 1 - |\hat{\lambda}_2| \text{ when } \hat{\lambda}_2 \text{ is negative or complex}).
\end{equation}
The fitted invariant distribution $\hat{\pi} = (\hat{\pi}_1, \dots, \hat{\pi}_M)$ is obtained as the normalized left eigenvector of $\widehat{P}$ corresponding to $\hat{\lambda}_1 = 1$, solving $\hat{\pi}^\top \widehat{P} = \hat{\pi}^\top$.

\paragraph{Density-based displacement estimators (\texorpdfstring{$\pi$}{pi}-weighted and $m$-weighted).}
Given $\widehat{P}$ and a grid probability vector $\hat{\pi}$ with mid-ranks $R_i = \sum_{j: x_j < x_i} \hat{\pi}_j + \hat{\pi}_i / 2$, the density-based estimators of the $\pi$-weighted displacement indices are
\begin{align}
    \widehat{S}_{\mathrm{lev}} &= \frac{\sum_{i,j} \hat{\pi}_i \widehat{P}_{ij} (x_j - x_i)^2}{\sum_{i,j} \hat{\pi}_i \hat{\pi}_j (x_j - x_i)^2}, \label{eq:slev_db} \\
    \widehat{S}_{\mathrm{rank}} &= \frac{\sum_{i,j} \hat{\pi}_i \widehat{P}_{ij} (R_j - R_i)^2}{\sum_{i,j} \hat{\pi}_i \hat{\pi}_j (R_j - R_i)^2}, \label{eq:srank_db} \\
    \widehat{\widetilde{B}}_q &= \frac{\sum_{i,j} \hat{\pi}_i \widehat{P}_{ij} |x_j - x_i|^q}{\sum_{i,j} \hat{\pi}_i \hat{\pi}_j |x_j - x_i|^q}. \label{eq:bp_db}
\end{align}
Using the discrete denominator in \eqref{eq:srank_db} instead of $1/6$ ensures that $\widehat{S}_{\mathrm{rank}} = 1$ holds identically under independence on any finite grid.

To obtain the density-based counterparts of the observed-marginal indices $S_{\mathrm{lev}}^{(m)}$, $S_{\mathrm{rank}}^{(m)}$, and $\widetilde{B}_q^{(m)}$, we replace $\hat{\pi}_i \widehat{P}_{ij}$ in the numerators of \eqref{eq:slev_db}--\eqref{eq:bp_db} by the fitted joint cell mass $\hat{m}_{t,i} \widehat{P}_{ij}$, replace $\hat{\pi}_i \hat{\pi}_j$ in the denominators by the product of the fitted origin and destination marginals $\hat{m}_{t,i} \hat{m}_{t+1,j}$ (where $\hat{m}_{t+1,j} = \sum_i \hat{m}_{t,i} \widehat{P}_{ij}$), and compute the mid-ranks $R_i$ from the fitted origin marginal $\hat{m}_t$. The density-based rank estimator therefore uses the reference $F_m = F_{m_t}$, whereas the density-free estimator of Subsection~\ref{sec:est_df} uses the pooled reference $(F_{m_t} + F_{m_{t+1}})/2$; the two coincide under stationarity, and their empirical difference is small (Section~\ref{sec:application}).

As discussed in Appendix~\ref{app:asymptotics}, density-based estimation carries two statistical penalties, which the density-free estimators of Subsection~\ref{sec:est_df} avoid: (i) kernel smoothing introduces an $O(h^2)$ bias that does not vanish relative to the $N^{-1/2}$ sampling error under standard plug-in bandwidths (such as $h \asymp N^{-1/5}$), and (ii) whenever $\lambda_2$ is close to one, the fitted invariant distribution $\hat{\pi}$ is ill-conditioned, with sensitivity of order at least $(1 - \lambda_2)^{-1}$ \citep{Schweitzer1968,ChoMeyer2001}, transmitting large finite-sample variance into the $\hat{\pi}$-weighted indices \eqref{eq:slev_db}--\eqref{eq:bp_db}.

\paragraph{Parametric TAR plug-in benchmark.}
In the Monte Carlo experiments of Subsection~\ref{sec:mc}, we also include a correctly specified parametric benchmark for the TAR designs. Given concentrated maximum likelihood estimates $(\hat{\theta}, \hat{\rho}_1, \hat{\rho}_2, \hat{\mu}_1, \hat{\mu}_2, \hat{\sigma}_1, \hat{\sigma}_2)$ obtained by searching over candidate thresholds, we assign each origin cell midpoint $x_i$ to regime $\kappa(i) = 1$ if $x_i < \hat{\theta}$ and $\kappa(i) = 2$ otherwise, set $c_{ij} = [b_j - (1 - \hat{\rho}_{\kappa(i)})\hat{\mu}_{\kappa(i)} - \hat{\rho}_{\kappa(i)} x_i] / \hat{\sigma}_{\kappa(i)}$, and form the discretized transition matrix $\widehat{P}_{ij}^{\mathrm{TAR}} = \Phi(c_{ij}) - \Phi(c_{i,j-1})$ (row-normalized to absorb tail mass outside $[a, b]$). Spectra, $\hat{\pi}$, and mobility indices are then computed from $\widehat{P}^{\mathrm{TAR}}$ exactly as above.

\subsection{Density-free estimation of the displacement indices}\label{sec:est_df}

The displacement indices do not require the transition operator. Because the normalized displacement indices in \eqref{eq:master_displacement} are ratios of expectations of symmetric distance functions $d(X_t, X_{t+1})$, their observed-marginal versions can be estimated directly from the sample pairs $(x_s, y_s)$ with no kernel, no bandwidth, and no state-space grid.

For the continuous-state Bartholomew index ($q = 1$), replacing the numerator of \eqref{eq:master_displacement} by the sample mean absolute change and the denominator by the mean absolute difference over all $N^2$ origin--destination pairs gives the density-free estimator\footnote{Although the denominator is a double sum, sorting the destinations reduces its computation to $O(N \log N)$ operations.}
\begin{equation}\label{eq:b1_df}
    \widehat{\widetilde{B}}_1^{\mathrm{DF}} = \frac{N^{-1} \sum_{s=1}^{N} |y_s - x_s|}{N^{-2} \sum_{s=1}^{N} \sum_{s'=1}^{N} |x_s - y_{s'}|}.
\end{equation}
Replacing the population distribution functions in the observed-marginal threshold representation \eqref{eq:b1_threshold_m} by the empirical distribution functions $\widehat{F}_X$ and $\widehat{F}_Y$ of origins and destinations reproduces \eqref{eq:b1_df} identically: the integral of observed crossing frequencies over all cut-offs equals the numerator of \eqref{eq:b1_df}, and the integral of independence crossing frequencies equals its denominator.

Applying the same construction to squared level differences ($d(x,y) = (y-x)^2$) gives the density-free level index
\begin{equation}\label{eq:slev_df}
    \widehat{S}_{\mathrm{lev}}^{\mathrm{DF}} = \frac{N^{-1} \sum_{s=1}^{N} (y_s - x_s)^2}{N^{-2} \sum_{s=1}^{N} \sum_{s'=1}^{N} (x_s - y_{s'})^2}
    = 1 - \frac{2 \hat{c}_1}{\hat{c}_{0,x} + \hat{c}_{0,y} + (\bar{y} - \bar{x})^2},
\end{equation}
where $\bar{x}, \bar{y}$ are the sample means, $\hat{c}_{0,x}, \hat{c}_{0,y}$ are the sample variances (with divisor $N$), and $\hat{c}_1$ is the sample covariance of $(x_s, y_s)$. Thus $\widehat{S}_{\mathrm{lev}}^{\mathrm{DF}}$ is exactly one minus the sample concordance correlation coefficient \eqref{eq:concordance_corr}.

For the rank-weighted index, the density-free estimator evaluates origins and destinations on the pooled empirical distribution function of all $2N$ observations, $\widehat{F}(z) = \tfrac{1}{2}\big[\widehat{F}_X(z) + \widehat{F}_Y(z)\big]$, where $\widehat{F}_X$ and $\widehat{F}_Y$ are the empirical distribution functions of origins and destinations; that is, it estimates $S_{\mathrm{rank}}^{(m)}$ with the reference $F_m = (F_{m_t} + F_{m_{t+1}})/2$:
\begin{equation}\label{eq:srank_df}
    \widehat{S}_{\mathrm{rank}}^{\mathrm{DF}} = \frac{N^{-1} \sum_{s=1}^{N} \big[\widehat{F}(y_s) - \widehat{F}(x_s)\big]^2}{N^{-2} \sum_{s=1}^{N} \sum_{s'=1}^{N} \big[\widehat{F}(y_{s'}) - \widehat{F}(x_s)\big]^2}.
\end{equation}
As discussed in Subsection~\ref{sec:srank}, outside stationarity this index records both rank reshuffling and changes in the marginal distribution.

\paragraph{Statistical properties and scope.}
Each of \eqref{eq:b1_df}--\eqref{eq:srank_df} is a smooth function of sample means, V-statistics,\footnote{A V-statistic (or von Mises statistic) is the average of a function of two or more observations over all their combinations, $N^{-2}\sum_{s=1}^{N}\sum_{s'=1}^{N} h(z_s, z_{s'})$ in the case of two. The denominator of \eqref{eq:b1_df}, with $z_s = (x_s, y_s)$ and $h(z_s, z_{s'}) = |x_s - y_{s'}|$, is an example. Although its terms are not independent, a V-statistic is asymptotically equivalent to a sample mean under standard conditions, so a central limit theorem applies \citep[Chs.~5--6]{Serfling1980}.} or empirical distribution functions. Under standard moment conditions ($\mathbb{E}[X^4] < \infty$ for $\widehat{S}_{\mathrm{lev}}^{\mathrm{DF}}$, $\mathbb{E}[X^2] < \infty$ for $\widehat{\widetilde{B}}_1^{\mathrm{DF}}$, and no moment conditions for $\widehat{S}_{\mathrm{rank}}^{\mathrm{DF}}$), it is a standard result of the central limit theorem and the delta method that all three estimators are consistent and asymptotically normal under stationarity (Appendix~\ref{app:asymptotics}). In a panel of independent unit histories of fixed length, the same argument applied to the country-level sums gives consistency and asymptotic normality for the observed-marginal indices also outside stationarity, and the country-level block bootstrap applies to them directly. When the data are drawn from the stationary distribution $\pi$ (as in the Monte Carlo of Subsection~\ref{sec:mc}), origins and destinations share the law $\pi$, so \eqref{eq:b1_df}--\eqref{eq:srank_df} estimate the stationary indices $\widetilde{B}_1$, $S_{\mathrm{lev}}$, and $S_{\mathrm{rank}}$ (and $\widehat{S}_{\mathrm{lev}}^{\mathrm{DF}}$ and $\widehat{S}_{\mathrm{rank}}^{\mathrm{DF}}$ differ from one minus the sample Pearson and Spearman correlations only by terms that vanish as $N \to \infty$). When the process is not stationary (as in Section~\ref{sec:application}), they estimate the observed-marginal indices $\widetilde{B}_1^{(m)}$, $S_{\mathrm{lev}}^{(m)}$, and $S_{\mathrm{rank}}^{(m)}$.

A limitation of the density-free approach is that it bypasses the transition operator $T$. Estimating $S_2$, the higher eigenvalues of $T$, and the $\pi$-weighted displacement indices when $m_t \ne \pi$ requires the density-based approach of Subsection~\ref{sec:est_db}.

\subsection{Monte Carlo design}\label{sec:mc}

We use Monte Carlo experiments to evaluate the finite-sample properties of the density-based and density-free estimators of Subsections~\ref{sec:est_db} and~\ref{sec:est_df} for the Gaussian AR(1) and TAR processes of Subsection~\ref{sec:examples}. To mimic panels typically encountered in empirical growth studies based on the Penn World Table (PWT), each simulated dataset consists of $C = 100$ independent country trajectories observed over $10$ consecutive transitions following a $500$-period burn-in, yielding $N = 1{,}000$ pooled transition pairs per panel from $100$ independent sampling units. We consider four data-generating processes:
\begin{enumerate}
    \item \emph{AR(1), $\rho = 0.8$} and \emph{AR(1), $\rho = 0.9$}, each with innovation variance $\sigma_\epsilon^2 = 0.075625$ (chosen as the square of the average innovation standard deviation of the two TAR regimes, $0.30$ and $0.25$, so that innovation scales are comparable across designs).
    \item \emph{TAR} (baseline): $(\rho_1, \rho_2, \mu_1, \mu_2, \theta, \sigma_1, \sigma_2) = (0.8, 0.9, -1.0, 1.0, 0, 0.30, 0.25)$, which generates a twin-peaked stationary density with rare threshold crossings ($\lambda_2 = 0.9851$, about $14$ expected regime switches per $1{,}000$ transitions).
    \item \emph{TAR, persistent}: identical to the baseline TAR except that the regime means are separated further to $\mu_1 = -1.35$ and $\mu_2 = 1.35$, lowering the crossing rate to about $3$ expected switches per $1{,}000$ transitions and raising the dominant mode to $\lambda_2 = 0.9959$.
\end{enumerate}

For each design we run $R = 100$ Monte Carlo replications. Each replication starts with a newly simulated panel and is called an \emph{outer} replication because bootstrap resampling is performed within that panel. Within each simulated panel, the standard and adaptive Gaussian kernel estimators are evaluated on a common $60 \times 60$ regular grid spanning $\pm 5$ pooled standard deviations around the pooled sample mean, using the Sheather--Jones bandwidth rule of Section~\ref{sec:est_db}. For the two TAR designs we also report the parametric TAR plug-in estimator as a correctly specified benchmark. Because the simulated data are drawn from the stationary distribution $\pi$, the density-free estimators \eqref{eq:b1_df}--\eqref{eq:srank_df} and the density-based $\hat{\pi}$-weighted estimators \eqref{eq:slev_db}--\eqref{eq:bp_db} target the same population mobility indices; the density-free estimators are therefore included alongside the grid estimators in Tables~\ref{tab:mc_slev}--\ref{tab:mc_b1}.%

Inference is evaluated via $1{,}000$ country-level block bootstrap replications per simulated panel: each bootstrap sample draws $100$ countries with replacement, retaining all $10$ transitions of each selected country. The estimation grid is held fixed across bootstrap draws (to avoid inflating bootstrap variance with moving interval boundaries), while the Sheather--Jones bandwidth is recomputed in each draw \citep{hall2001bootstrapping}. We report the true benchmark value, Monte Carlo mean, median, bias, root mean squared error (RMSE), and the empirical coverage and mean width of 95\% percentile bootstrap confidence intervals. True TAR benchmarks are computed from a separate $300$-cell discretization of the exact transition law (and confirmed against long simulated trajectories).

Because $R = 100$, small differences across estimators should be interpreted with caution: the Monte Carlo standard error of the estimated bias is approximately $\mathrm{RMSE}/\sqrt{R} = 0.10\,\mathrm{RMSE}$, that of the estimated RMSE is approximately $\mathrm{RMSE}/\sqrt{2R} \approx 0.07\,\mathrm{RMSE}$, and that of a 95\% coverage rate is $\sqrt{0.95 \times 0.05 / 100} \approx 0.022$. Observed coverages between $0.90$ and $0.99$ are thus consistent with nominal 95\% coverage, whereas values below $0.89$ indicate undercoverage.

\subsection{Finite-sample performance: the spectrum}\label{sec:mc_spectra}

Table~\ref{tab:mc_spectra} reports the Monte Carlo results for the leading non-unit eigenvalues $\lambda_2, \dots, \lambda_6$. Three main patterns emerge.

First, the dominant non-unit eigenvalue $\lambda_2$ is estimated accurately across all four designs and all estimators. Its absolute bias is below $0.01$, its RMSE ranges from $0.015$ to $0.029$ in the AR(1) designs and from $0.003$ to $0.007$ in the TAR designs, and the coverage of the nominal 95\% bootstrap intervals ranges from $0.90$ to $1.00$. In each model family, every estimator has a lower RMSE in the more persistent of the two designs.

Second, precision deteriorates for higher-order modes ($\lambda_3$ through $\lambda_6$), with larger biases, wider intervals, and lower coverage (e.g., coverage drops to $0.45$--$0.65$ for $\lambda_5$ and $\lambda_6$ under the standard kernel in the AR(1) designs, to $0.73$ for $\lambda_6$ under the adaptive kernel with $\rho = 0.9$, and to $0.75$--$0.83$ for $\lambda_4$ in the TAR designs). A plausible reading is that the kernel estimators trade variance for smoothing bias in the higher modes: their Monte Carlo RMSEs are well below the first-order standard errors of a Gaussian AR(1) benchmark (Appendix~\ref{app:asymptotics}, Table~\ref{tab:eff_se}), while their intervals drift away from the true values.

Third, comparing the nonparametric estimators, the adaptive Gaussian kernel generally achieves lower RMSE than the standard kernel for the spectrum, with the clearest gains in the higher AR(1) modes and in $\lambda_2$ for the AR(1) designs ($0.0203$ vs.\ $0.0285$ for $\rho = 0.8$; $0.0152$ vs.\ $0.0262$ for $\rho = 0.9$). In the TAR designs, the standard and adaptive kernels perform very similarly for $\lambda_2$ (RMSE $0.0063$ vs.\ $0.0068$ in the baseline TAR; $0.0049$ vs.\ $0.0055$ in the persistent TAR), while the correctly specified TAR plug-in reduces RMSE by roughly one-third ($0.0042$ and $0.0034$).

\subsection{Finite-sample performance: the mobility indices}\label{sec:mc_indices}

Tables~\ref{tab:mc_s2}--\ref{tab:mc_b1} report the Monte Carlo results for $S_2$, $S_{\mathrm{lev}}$, $S_{\mathrm{rank}}$, and $\widetilde{B}_1$. Across all four indices and all estimation methods, empirical coverage of the 95\% country-bootstrap intervals is close to nominal, ranging between $0.90$ and $1.00$; in the TAR designs, however, the kernel-based intervals for the displacement indices tend to over-cover ($0.96$--$1.00$) and are substantially wider than their density-free counterparts.

\paragraph{Dominant-mode mobility (\texorpdfstring{$S_2$}{S2}).}
Because $S_2 = 1 - \lambda_2$, Table~\ref{tab:mc_s2} mirrors the precision of $\hat{\lambda}_2$. Absolute bias and RMSE are small in every design (RMSE $0.015$--$0.029$ in AR(1) and $0.003$--$0.007$ in TAR), and the mean and median estimates are closely aligned, indicating nearly symmetric sampling distributions. Every estimator of $S_2$ correctly ranks both the AR(1) designs and the two TAR designs and recovers the drop in switching mobility from $0.0149$ (baseline TAR) to $0.0041$ (persistent TAR), although in the persistent TAR the mean estimates ($0.0062$--$0.0077$) overstate the true value.

\paragraph{Displacement indices ($S_{\mathrm{lev}}$, \texorpdfstring{$S_{\mathrm{rank}}$}{S-rank}, \texorpdfstring{$\widetilde{B}_1$}{B-tilde-1}): density-based versus density-free.}
Tables~\ref{tab:mc_slev}--\ref{tab:mc_b1} reveal a sharp contrast between the grid-based estimators and the density-free estimators.

For the \emph{density-based} (kernel and TAR plug-in) estimators, two weaknesses appear as persistence increases, especially in the TAR designs:
\begin{enumerate}
    \item \emph{Upward bias, skewness, and wide intervals.} In the TAR designs, means substantially exceed medians and RMSEs become large (up to $0.108$--$0.171$ for the adaptive kernel on $S_{\mathrm{rank}}$). In addition, in three simulated panels the fitted invariant distribution $\hat{\pi}$ collapses onto a single basin, making the normalizing denominator numerically zero (those three panels are excluded from the reported mean CI widths in Tables~\ref{tab:mc_slev}--\ref{tab:mc_b1}). The advantage of the adaptive kernel over the standard kernel also disappears in the persistent TAR design.
    \item \emph{Ranking reversals.} While all estimators rank the two AR(1) designs correctly, the mean estimates of $S_{\mathrm{lev}}$ and $\widetilde{B}_1$ under the adaptive kernel and TAR plug-in reverse the true mobility ordering of the two TAR designs (due to larger upward bias in the persistent TAR), even though the medians preserve the true ordering. Note that for $S_{\mathrm{rank}}$, the true value is genuinely \emph{higher} in the persistent TAR ($0.0634$ vs.\ $0.0471$) because separating the regime means shifts stationary probability mass into the lower, less persistent basin ($\rho_1 = 0.8 < \rho_2 = 0.9$), which increases within-club rank reshuffling more than rare switching falls;\footnote{Basin depth is $|z_i| = |\theta - \mu_i|/\sigma_{X_i}$. Separating $\mu_1$ and $\mu_2$ from $\pm 1.0$ to $\pm 1.35$ multiplies both depths by $1.35$ (from $2.00$ to $2.70$ in Basin~1 and from $1.74$ to $2.35$ in Basin~2), but because Basin~1 starts deeper and has a lower $\rho_1$, $p_{12}$ falls proportionally more than $p_{21}$ (by about $82\%$ against $73\%$ under the rare-switching approximation of Appendix~\ref{app:sc_tar}), so stationary mass $w_1 = p_{21}/(p_{12}+p_{21})$ shifts toward the less persistent lower basin (from about $0.55$ to $0.65$).} the grid estimators reproduce this ordering but markedly overstate the difference.
\end{enumerate}
Two features of density-based estimation plausibly explain these distortions: the estimators must smooth across the threshold discontinuity in $g(y \mid x)$ and then weight by the fitted invariant distribution $\hat{\pi}$, whose sensitivity to estimation error scales at least as $(1 - \lambda_2)^{-1}$ \citep{Schweitzer1968,ChoMeyer2001}. When $\lambda_2 = 0.9959$, tiny perturbations in $\widehat{P}$ induce large swings in $\hat{\pi}$ and hence in $\hat{\pi}$-weighted indices.

{\emergencystretch=2em
By contrast, the \emph{density-free} estimators \eqref{eq:b1_df}--\eqref{eq:srank_df} outperform every grid-based estimator---\allowbreak{}including the correctly specified parametric TAR plug-in---in every design:\par}

\begin{itemize}
    \item \emph{Bias and coverage:} Absolute bias never exceeds $0.004$ across all four designs and all three indices, and empirical 95\% coverage lies between $0.92$ and $0.98$.
    \item \emph{RMSE and interval width:} In the AR(1) designs, density-free RMSEs are consistently below those of the adaptive kernel ($0.018$ and $0.011$ vs.\ $0.021$ and $0.015$ for $S_{\mathrm{lev}}$; $0.020$ and $0.013$ vs.\ $0.024$ and $0.015$ for $S_{\mathrm{rank}}$; $0.021$ and $0.017$ vs.\ $0.022$ and $0.024$ for $\widetilde{B}_1$). In the TAR designs, the gains are dramatic: RMSE falls to $0.003$ and $0.002$ for $S_{\mathrm{lev}}$, $0.008$ and $0.012$ for $S_{\mathrm{rank}}$, and $0.008$ in both designs for $\widetilde{B}_1$, compared with $0.008$--$0.078$ for the TAR plug-in and up to $0.171$ for the kernel estimators. Confidence intervals are correspondingly the narrowest in every table.
    \item \emph{Exact rankings:} All three density-free estimators correctly rank both the AR(1) designs and the two TAR designs in both mean and median ($S_{\mathrm{lev}}$: $0.0319$ vs.\ $0.0220$; $\widetilde{B}_1$: $0.1752$ vs.\ $0.1493$; $S_{\mathrm{rank}}$: $0.0487$ vs.\ $0.0607$).
\end{itemize}
Because they bypass kernel smoothing, grid discretization, and inversion for $\hat{\pi}$, the density-free estimators are immune to threshold-smoothing bias and near-unit-root instability of $\hat{\pi}$.

\subsection{Summary: estimation roadmap}\label{sec:est_summary}

The simulations support a clear division of labour between the two estimation strategies. The adaptive kernel recovered $S_2$ with low RMSE and coverage close to the nominal level, including in the two TAR designs, where units rarely cross the threshold. For the displacement indices, the density-free estimators delivered the lowest RMSEs and the narrowest intervals, with the largest gains in the TAR designs. When $\hat{\lambda}_2$ approaches one, the fitted invariant distribution is poorly conditioned, so we use the $\hat{\pi}$-weighted displacement indices only as long-run diagnostics. Table~\ref{tab:estimation_map} summarizes the resulting mapping between the two weighting schemes and the two estimation methods, which we follow in the empirical application of Section~\ref{sec:application}.

\section{Application to cross-country GDP per worker}\label{sec:application}

In this section we apply our continuous-state mobility indices to study changes in the mobility of the cross-country distribution of GDP per worker over 1970--2019. Following the estimation roadmap in Table~\ref{tab:estimation_map} and the Monte Carlo evidence in Section~\ref{sec:estimation}, we use the adaptive Gaussian kernel estimator for the dominant-mode index $S_2$ and the density-free estimators for the observed-marginal displacement indices $S_{\mathrm{lev}}^{(m)}$, $S_{\mathrm{rank}}^{(m)}$, and $\widetilde{B}_1^{(m)}$. The adaptive-kernel estimates of the displacement indices are reported as a robustness check, and the $\hat{\pi}$-weighted point estimates as long-run diagnostics.

\subsection{Data, homogeneous periods, and implementation}\label{sec:app_data}

We use the same balanced panel of $C = 102$ countries from the Penn World Table 10.0 \citep{feenstra2015} analysed by \citet{FiaschiJohnsonHomogeneity} in their study of distributional stability. The state variable is GDP per worker ($\mathrm{RGDPE}/\mathrm{EMP}$) relative to the cross-country sample mean in each year.

\citet{FiaschiJohnsonHomogeneity} identify three subperiods within which the five-year transition mechanism can be treated as time-homogeneous: 1970--1995, 2000--2010, and 2009--2019. Within each homogeneous subperiod we pool overlapping five-year transitions: 1970--1975 through 1990--1995 ($21$ transitions per country) in the first subperiod, and six transitions per country in each of the latter two. All estimates in this section are therefore five-year mobility measures; corresponding ten-year transition estimates (together with a descriptive Chapman--Kolmogorov check) are reported in Appendix~\ref{app:tenyear}.

For density-based estimation we use the adaptive Gaussian kernel of Section~\ref{sec:est_db} with the Sheather--Jones bandwidth rule, discretized on a $400 \times 400$ regular grid (cell width $0.0125$).\footnote{Grid-refinement checks over $100$--$800$ cells confirm that all indices converge by $M = 400$ (changes from $400$ to $800$ are below $0.5\%$, except for a change of $1.1\%$ in the invariant-weighted $S_{\mathrm{rank}}$ in 1970--1995). The Gaussian kernel is evaluated on a grid extending below zero without boundary reflection, because reflection imposes a zero derivative at zero \citep[Section~2.10]{silverman86}.} Confidence intervals are 95\% bias-corrected and accelerated (BCa) intervals\footnote{A BCa interval is a bootstrap percentile interval whose two percentiles are adjusted for the bias and the skewness of the bootstrap distribution \citep{Efron1987}. Let $\hat\vartheta$ be the estimate of an index and $\Phi$ the standard normal distribution function. The end-points of the 95\% interval are the quantiles of the bootstrap replications at the probabilities $\Phi\big(z_0 + (z_0 + z)/[1 - a(z_0 + z)]\big)$, with $z = -1.96$ for the lower and $z = 1.96$ for the upper end-point. The bias correction is $z_0 = \Phi^{-1}(q)$, where $q$ is the share of replications below $\hat\vartheta$. The acceleration, which measures skewness, is $a = \sum_{c} (\bar\vartheta - \hat\vartheta_{(c)})^3 / \big\{6 \big[\sum_{c} (\bar\vartheta - \hat\vartheta_{(c)})^2\big]^{3/2}\big\}$, where $\hat\vartheta_{(c)}$ is the estimate recomputed without country $c$ and $\bar\vartheta$ is the mean of these estimates. With $z_0 = a = 0$ the interval is the simple percentile interval. See \citet[Ch.~14, eqs.~(14.9)--(14.15)]{EfronTibshirani1993}.} based on $1{,}000$ country-level block bootstrap replications, resampling countries with replacement so as to preserve arbitrary within-country serial dependence. In the Monte Carlo study we report simple percentile intervals, because there the data are drawn from known stationary designs and the aim is to check the coverage of the basic country bootstrap; with real data we use BCa intervals, which also correct for the median bias and skewness of the bootstrap distribution that arise for indices close to the boundary of their range, such as $S_2$ near zero. We also repeat the analysis separately for three country groups defined by 1970 relative GDP per worker terciles, as detailed in Section~\ref{sec:app_groups}.

\subsection{Aggregate mobility results}\label{sec:app_results}

\begin{figure}[H]
  \centering
  \includegraphics[width=\linewidth]{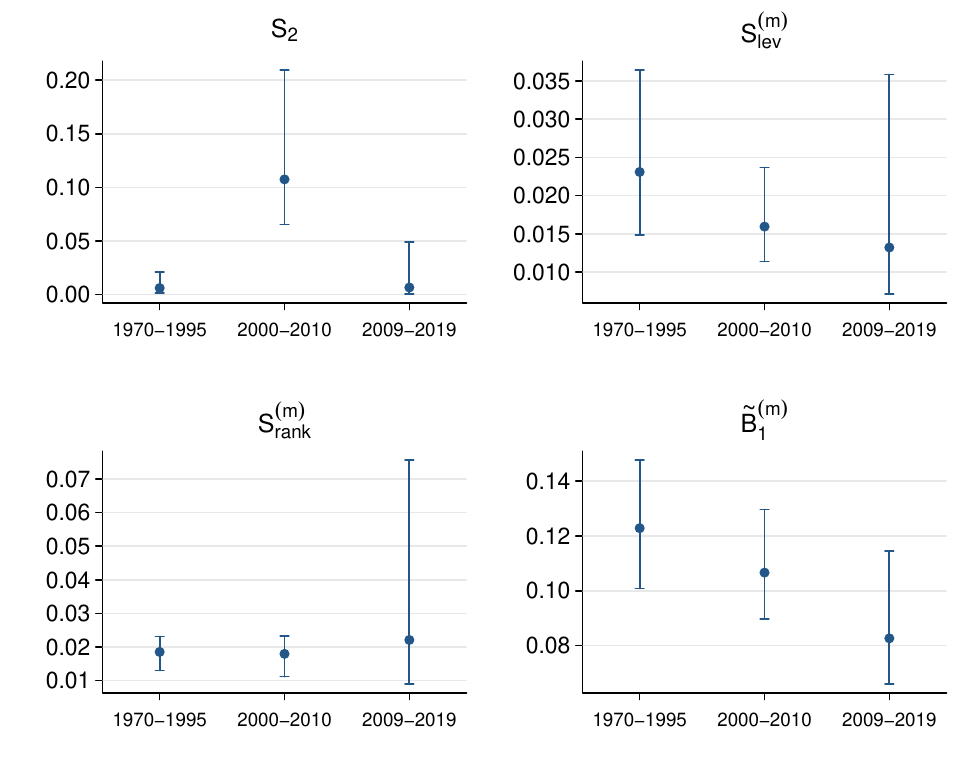}
  \caption{Five-year mobility estimates for the 102 countries. Points and bars reproduce the estimates and 95\% country-bootstrap BCa intervals in the upper panel of Table~\ref{tab:app_all}: adaptive Gaussian kernel for $S_2$, density-free estimators for the displacement indices. Panels have measure-specific scales.}\label{fig:app_all}
\end{figure}

Table~\ref{tab:app_all} reports the five-year mobility estimates for all $102$ countries in each homogeneous period. Figure~\ref{fig:app_all} plots $S_2$ and the density-free observed-marginal displacement indices, with their 95\% country-bootstrap BCa intervals. The bottom panel of the table reports the displacement indices evaluated under the fitted invariant distribution. The choice of distribution matters most in 2000--2010, when all three invariant-weighted estimates peak alongside $S_2$ and the observed-marginal estimates show no peak.

\paragraph{A pronounced peak in dominant-mode mobility (\texorpdfstring{$S_2$}{S2}) during 2000--2010.}
The dominant-mode index $S_2 = 1 - \lambda_2$ is extremely low in both 1970--1995 ($0.0060$, 95\% CI $[0.0013,\allowbreak 0.0210]$) and 2009--2019 ($0.0065$, $[0.0005,\allowbreak 0.0491]$), corresponding to $\hat{\lambda}_2 = 0.9940$ and $0.9935$, respectively. In 2000--2010, by contrast, $\hat{\lambda}_2$ drops sharply to $0.8926$, raising $S_2$ nearly eighteen-fold to $0.1074$ ($[0.0655,\allowbreak 0.2093]$), whose 95\% interval is completely separated from those of the other two periods. Non-overlapping marginal intervals, however, do not by themselves establish a significant difference, because the BCa intervals are asymmetric and the three periods share the same countries; we therefore test the differences directly below. Translated into asymptotic half-lives $t_{1/2} = 5 \ln(1/2)/\ln(\hat{\lambda}_2)$, a shock to the slowest mode takes over $500$ years to halve under the 1970--1995 ($\approx 576$ years) and 2009--2019 ($\approx 531$ years) transition laws, compared with roughly $31$ years under the 2000--2010 law.

This pattern is consistent with the invariant densities estimated by \citet{FiaschiJohnsonHomogeneity} from five-year transitions. Their estimates are bimodal in 1970--1995 and 2009--2019 and unimodal in 2000--2010. The bimodal estimates are suggestive of multiple basins of attraction with infrequent switching between convergence clubs.

The fitted invariant means under the Sheather--Jones adaptive kernel on the $400 \times 400$ grid are $0.454$, $1.272$, and $1.320$ across the three periods. Using the normal-reference bandwidth, \citet{FiaschiJohnsonHomogeneity} obtain $1.158$, $1.296$, and $1.127$. These differences illustrate the sensitivity of the fitted invariant distribution to the bandwidth rule, especially when $\hat{\lambda}_2$ is close to one (Subsection~\ref{sec:est_db}). We compute $S_2$ directly from $\hat{\lambda}_2$.

To test cross-period differences formally while accounting for the dependence induced by observing the same $102$ countries in all three periods, Table~\ref{tab:paired_all_five} reports paired country-bootstrap tests for $S_2$ and the three observed-marginal displacement indices, using the same country draw for both periods in each replication. For all countries, both the rise in $S_2$ from 1970--1995 to 2000--2010 ($D = -0.101$, $p = 0.091$) and its subsequent fall from 2000--2010 to 2009--2019 ($D = 0.101$, $p = 0.096$) are significant at the 10\% level, whereas 1970--1995 and 2009--2019 are statistically indistinguishable ($D = -0.0005$, $p = 0.94$).

\paragraph{No peak in observed-marginal displacement indices ($S_{\mathrm{lev}}^{(m)}, S_{\mathrm{rank}}^{(m)}, \widetilde{B}_1^{(m)}$).}
Turning to the displacement indices in Table~\ref{tab:app_all}, the density-free estimates in the upper panel and the adaptive-kernel estimates in the robustness panel agree closely across all three periods (e.g., density-free $S_{\mathrm{lev}}^{(m)}$ is $0.0231$, $0.0160$, and $0.0132$ against density-based $0.0231$, $0.0160$, and $0.0133$; density-free $\widetilde{B}_1^{(m)}$ is $0.1228$, $0.1066$, and $0.0826$ against density-based $0.1225$, $0.1065$, and $0.0828$).\footnote{The density-free and density-based rank estimators use different reference distributions outside stationarity (the pooled origin--destination distribution and the fitted origin marginal, respectively; Section~\ref{sec:estimation}), which explains the slightly larger discrepancies in $S_{\mathrm{rank}}^{(m)}$.}

Crucially, none of the three observed-marginal displacement indices exhibits a peak in 2000--2010. Rank mobility $S_{\mathrm{rank}}^{(m)}$ is essentially flat across all three periods ($0.0185$, $0.0180$, $0.0221$), while level mobility $S_{\mathrm{lev}}^{(m)}$ and Bartholomew mobility $\widetilde{B}_1^{(m)}$ decline steadily over time. The paired country-bootstrap tests in Table~\ref{tab:paired_all_five}, computed on the density-free estimates with the same country draws as the $S_2$ tests, confirm this contrast: between 1970--1995 and 2000--2010, no displacement index increases ($S_{\mathrm{lev}}^{(m)}$ actually edges down, $p = 0.085$, and $S_{\mathrm{rank}}^{(m)}$ is unchanged, $p = 0.889$), while $\widetilde{B}_1^{(m)}$ falls significantly from 2000--2010 to 2009--2019 ($p = 0.028$) and over the full span from 1970--1995 to 2009--2019 ($p < 0.001$).

\paragraph{Invariant-weighted displacement peaks in 2000--2010.}
The middle and bottom panels of Table~\ref{tab:app_all} use the same fitted transition law for each period. In 2000--2010, evaluating five-year displacement under the fitted invariant distribution raises the level, rank, and absolute displacement estimates from $0.0160$, $0.0185$, and $0.1065$ to $0.1605$, $0.1786$, and $0.3721$, respectively. For each measure, the gap between the two versions is smaller in both surrounding subperiods. All three invariant-weighted estimates peak in 2000--2010, the same period as $S_2$, which is a property of the transition operator and is independent of the choice of marginal distribution.

The invariant-weighted indices describe five-year movements when countries are distributed according to the stationary distribution implied by the fitted transition law. The observed-marginal indices describe five-year movements under the distributions observed during each period. Higher invariant-weighted displacement and higher $S_2$ in 2000--2010 thus point to greater mobility under the fitted dynamics, alongside the absence of a peak in observed displacement. The invariant-weighted results are point estimates with no reported confidence intervals for the reasons given in the table note. The paired-bootstrap evidence for the peak applies to $S_2$ (Table~\ref{tab:paired_all_five}). As in the TAR example (Subsection~\ref{sec:examples} and Appendix~\ref{app:sc_tar}), one possible interpretation of the rise in $S_2$ is a weakening of a barrier to switching between convergence clubs.

\paragraph{Where in the distribution did mobility decline?}
Appendix~\ref{app:threshold} uses the threshold representation \eqref{eq:b1_threshold_m} to locate the decline in $\widetilde{B}_1^{(m)}$. It originates almost entirely above the world mean: between 1970--1995 and 2009--2019 the contribution of cut-offs above the world mean falls from $0.080$ to $0.044$ ($p < 0.001$), whereas that of cut-offs below it is virtually unchanged ($0.043$ and $0.039$, $p = 0.741$).

\subsection{Conditional distribution dynamics by initial income tercile}\label{sec:app_groups}

To examine whether these mobility shifts vary across initial income levels, we partition the $102$ countries into three equally sized groups (34 countries each) according to their 1970 relative GDP per worker tercile: low-, middle-, and high-income. Group membership is held fixed throughout 1970--2019 so that cross-period changes reflect evolving dynamics rather than compositional turnover. This mirrors \citet{FiaschiJohnsonHomogeneity}, who find that time inhomogeneity in 1970--2019 is driven primarily by high-income (and, to a lesser extent, middle-income) countries, with little evidence of structural change among low-income countries.\footnote{This finding bears directly on the recent debate over short-term $\beta$-convergence in the 2000s \citep{patel2021new,kremer2022converging}: \citet{JohnsonEtAl2024} document ``catching down'' by the richest 20\% of countries toward the world mean after 2000, and \citet{Imam2026} highlights the ``falling back'' of high-income economies in narrowing cross-country income gaps since the 1990s.}

\begin{figure}[H]
  \centering
  \includegraphics[width=\linewidth]{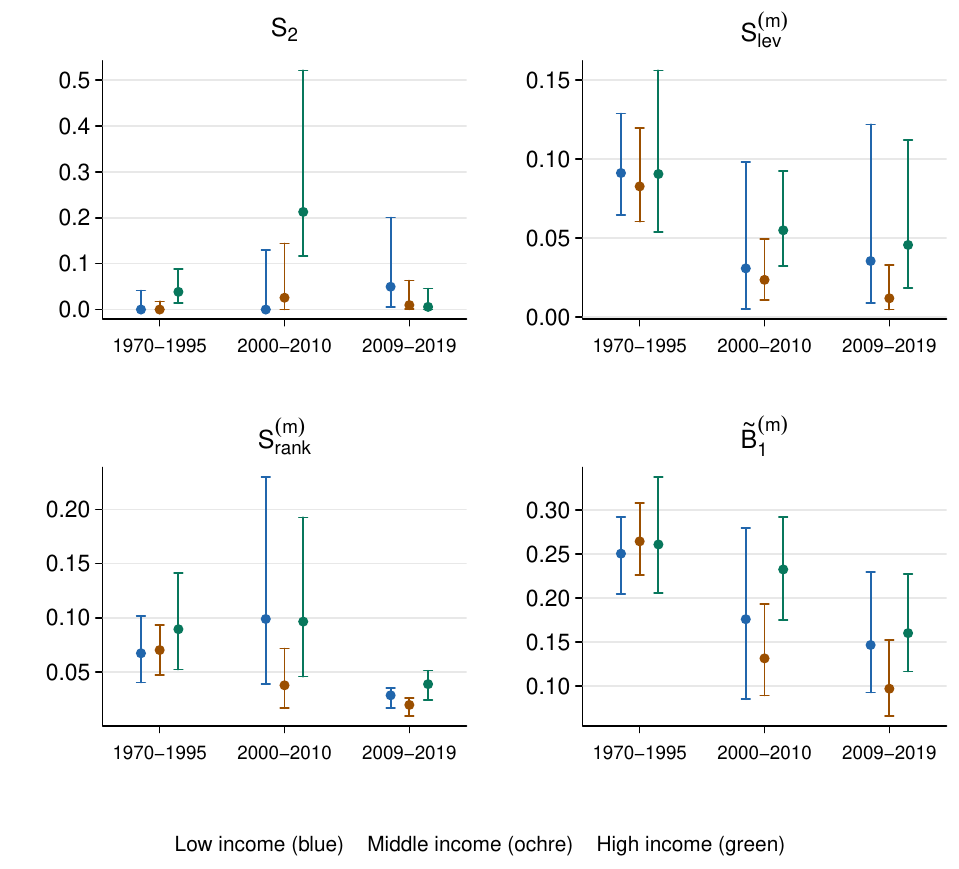}
  \caption{Five-year mobility by initial income tercile. Points are estimates and bars are 95\% country-bootstrap BCa intervals from the density-free rows of Table~\ref{tab:app_terciles}: adaptive Gaussian kernel for $S_2$, density-free estimators for the displacement indices. Panels have measure-specific scales.}\label{fig:app_groups}
\end{figure}

Table~\ref{tab:app_terciles} reports the five-year mobility estimates for the three terciles, and Figure~\ref{fig:app_groups} displays them graphically. Because a fixed initial-income cohort need not form an autonomous Markov system in units of the contemporaneous world mean, its fitted invariant distribution $\hat{\pi}$ is often degenerate (concentrated on a few grid cells or at the grid boundary); we therefore do not report $\hat{\pi}$-weighted indices for the terciles and focus on $S_2$ and the observed-marginal indices.

The tercile results show that the 2000--2010 peak in dominant-mode mobility is most clearly detected in the \emph{high-income tercile}:
\begin{itemize}
    \item \emph{High-income tercile (Table~\ref{tab:app_terciles}, bottom panel):} $S_2$ jumps from $0.0385$ ($[0.0140,\allowbreak 0.0881]$) in 1970--1995 to $0.2126$ ($[0.1168,\allowbreak 0.5211]$) in 2000--2010 before collapsing to $0.0058$ ($[0.0000,\allowbreak 0.0454]$) in 2009--2019. The 2000--2010 interval is cleanly separated from both other periods, and the paired country-bootstrap tests in Table~\ref{tab:paired_high_five} show that both the rise and the subsequent fall are significant at the 5\% level. By contrast, the observed-marginal displacement indices again show a decline rather than a peak: $\widetilde{B}_1^{(m)}$ falls from $0.2609$ (1970--1995) and $0.2325$ (2000--2010) to $0.1602$ in 2009--2019 ($p = 0.041$ vs.\ 2000--2010; $p = 0.003$ vs.\ 1970--1995; Table~\ref{tab:paired_high_five}), whereas the fall in $S_{\mathrm{rank}}^{(m)}$ from 2000--2010 to 2009--2019 is not significant at the 10\% level ($p = 0.109$).
    \item \emph{Low- and middle-income terciles (Table~\ref{tab:app_terciles}, top and middle panels):} For both groups, the 95\% confidence intervals for $S_2$ overlap across all three periods (in the low-income tercile, $S_2$ is $0.0000$ in 1970--1995 and 2000--2010 and $0.0497$ $[0.0061,\allowbreak 0.2004]$ in 2009--2019; in the middle-income tercile, $0.0000$, $0.0257$, and $0.0097$). Meanwhile, observed-marginal displacement ($\widetilde{B}_1^{(m)}$ and $S_{\mathrm{lev}}^{(m)}$) declines substantially after 1970--1995 in both groups, with density-free and density-based estimates again agreeing closely.
\end{itemize}
Because $S_2$ is a non-linear functional of the transition operator, the tercile estimates do not constitute an additive decomposition of the aggregate $S_2$, and the absence of statistically significant changes in the low- and middle-income groups does not by itself prove that their changes differ from that of the high-income group. Nevertheless, the evidence aligns closely with \citet{FiaschiJohnsonHomogeneity}, \citet{JohnsonEtAl2024}, and \citet{Imam2026}: the temporary loosening of long-run persistence in the 2000s is most clearly visible among countries that started at the top of the 1970 income distribution.

\section{Conclusions}\label{sec:conclusions}

Empirical studies of distributional dynamics, such as the evolution of cross-country GDP per worker, increasingly model transitions on a continuous state space to avoid the distortions introduced by arbitrary state-space discretization. Yet the standard mobility indices of \citet{Shorrocks1978}, \citet{SommersConlisk1979}, and \citet{Bartholomew1973} were formulated for finite-state Markov chains, leaving applied researchers without rigorous, discretization-free counterparts.

This paper fills that gap along four dimensions. First, we show that the literal continuous-state extension of the \citet{Shorrocks1978} trace index degenerates to unity for every compact transition operator, and illustrate numerically how finite-state discretization makes the same persistent process appear nearly immobile or nearly perfectly mobile depending solely on the number of classes chosen. Second, since the degeneracy comes from equal weighting of the modal mobilities $1-\lambda_k$, we organize continuous-state mobility around the choice of non-degenerate weights. Placing all weight on the slowest mode gives the \emph{dominant-mode index} $S_2 = 1 - \lambda_2$, which captures the asymptotic convergence rate in the spirit of \citet{SommersConlisk1979} and, under stationarity and reversibility with $\lambda_2 \ge 0$, is the smallest of all weighted modal mobilities. Weighting the modes by the variance shares of an economic observable gives a unified family of \emph{normalized displacement indices}---$S_{\mathrm{lev}}$ (level-weighted), $S_{\mathrm{rank}}$ (rank-weighted), and $\widetilde{B}_1$ (continuous-state Bartholomew)---which, respectively, reduce under stationarity to one minus Pearson's correlation, one minus Spearman's rank correlation, and a weighted average of two-class Shorrocks indices over all income cut-offs.

Third, we suggest a practical division between density-free and density-based estimation, based mainly on Monte Carlo experiments on Gaussian AR(1) and TAR processes. For the displacement indices, simple density-free estimators require no kernel, bandwidth, or grid, and outperform both kernel and parametric grid estimators in bias, RMSE, confidence-interval width, and cross-process ranking accuracy, especially in persistent TAR processes where threshold smoothing and near-unit-root instability of the fitted invariant distribution $\hat{\pi}$ severely degrade the grid-based estimators. Conversely, $S_2$ and the operator spectrum require density-based estimation. The adaptive Gaussian kernel estimates $\lambda_2$ and $S_2$ with high precision and reliable country-bootstrap coverage even under rare regime switching.

Fourth, applying this framework to a balanced panel of $102$ countries over 1970--2019 reveals a clear distinction between long-run convergence speed and short-run observed movement. Dominant-mode mobility $S_2$ peaks sharply in 2000--2010 ($0.1074$, asymptotic half-life $\approx 31$ years) relative to both 1970--1995 ($0.0060$, half-life $\approx 576$ years) and 2009--2019 ($0.0065$, half-life $\approx 531$ years), mirroring the shift from twin-peaked to unimodal implied invariant distributions documented in \citet{FiaschiJohnsonHomogeneity}. The 2000--2010 peak in $S_2$ is most clearly detected among countries in the high-income tercile of 1970. All three displacement indices evaluated under the fitted invariant distribution likewise attain their highest point estimates in 2000--2010. Using observed marginals, rank mobility changes little, with level and Bartholomew mobility declining across periods. The threshold decomposition of $\widetilde{B}_1^{(m)}$ (Appendix~\ref{app:threshold}) locates almost all of the latter decline at cut-offs above the world mean.

\bibliographystyle{plainnat}
\bibliography{references}

\clearpage
\section*{Tables}
\addcontentsline{toc}{section}{Tables}

{\singlespacing
\begin{table}[H]
\centering
\small
\caption{Shorrocks index of a Gaussian AR(1) process discretized into $n$ equiprobable classes}\label{tab:shorrocks_discretization}
\begin{tabular}{@{}lcccccc@{}}
\toprule
$\rho$ & $n=2$ & $n=5$ & $n=10$ & $n=20$ & $n=50$ & $n=100$ \\
\midrule
0.80 & 0.410 & 0.667 & 0.807 & 0.892 & 0.952 & 0.974 \\
0.90 & 0.287 & 0.534 & 0.713 & 0.834 & 0.923 & 0.958 \\
0.98 & 0.128 & 0.266 & 0.455 & 0.650 & 0.828 & 0.903 \\
\bottomrule
\end{tabular}
\par\smallskip
\begin{minipage}{0.9\linewidth}\footnotesize
Class boundaries are the quantiles of the stationary distribution, so every class has stationary probability $1/n$. Entries are $S(P)=(n-\mathrm{tr}(P))/(n-1)$ for the $n$-state matrix of class-to-class transition probabilities, computed exactly from the bivariate normal law of $(X_t,X_{t+1})$. The process is the same in every column; only the number of classes changes.
\end{minipage}
\end{table}
}

\begin{table}[H]
\centering
\caption{Continuous-state mobility indices: modal weights and definitions.}
\label{tab:indices_summary}
\footnotesize
\setlength{\tabcolsep}{4pt}
\renewcommand{\arraystretch}{1.2}
\begin{tabularx}{\linewidth}{@{}>{\raggedright\arraybackslash}p{.30\linewidth}>{\raggedright\arraybackslash}p{.30\linewidth}>{\raggedright\arraybackslash}X@{}}
\hline\hline
Index (modal weights $w_k$) & Stationary ($\pi$-weighted) & Observed-marginal ($m$-weighted) \\
\hline
\multicolumn{3}{l}{\textit{Dominant-mode weights}} \\
Dominant mode $S_2$ \newline ($w_2 = 1$, $w_k = 0$ for $k \ge 3$) & $1 - \lambda_2$ (or $1 - |\lambda_2|$) & Same (operator property) \\
\hline
\multicolumn{3}{@{}p{\linewidth}@{}}{\textit{Empirical weights: normalized displacement indices} $M_d = \mathbb{E}[d(X_t,X_{t+1})] / \mathbb{E}[d(X_t,X'_{t+1})]$} \\
Level $S_{\mathrm{lev}}$ \newline (variance shares of $X$) & $1 - \operatorname{Corr}_\pi(X_t, X_{t+1})$ & $1 - \rho_{\mathrm{CC}}(X_t, X_{t+1})$ \\
Rank $S_{\mathrm{rank}}$ \newline (variance shares of $F_\pi(X)$) & $1 - \rho_{S,\pi}(X_t, X_{t+1})$ & $M_d$ with $d = [F_m(y)-F_m(x)]^2$ \\
Bartholomew $\widetilde{B}_q$ \newline ($q=1$: cut-off-averaged shares of $\mathbf{1}\{X \le c\}$) & $\frac{\mathbb{E}_\pi|X_{t+1}-X_t|^q}{\mathbb{E}_{\pi\otimes\pi}|X'_{t+1}-X_t|^q}$ \newline ($0 < q \le 2$) & $\frac{\mathbb{E}|X_{t+1}-X_t|^q}{\mathbb{E}_{m_t \otimes m_{t+1}}|X'_{t+1}-X_t|^q}$ \\
\hline\hline
\end{tabularx}
\begin{minipage}{\textwidth}
\vspace{0.2cm}
\footnotesize\textit{Notes:} Modal weights refer to the representation $\sum_{k=2}^{\infty} w_k(1-\lambda_k)$ of \eqref{eq:weighted_modal}, valid for the stationary indices when $T$ is reversible and compact. $\widetilde{B}_2 = S_{\mathrm{lev}}$ under stationarity and $\widetilde{B}_2^{(m)} = S_{\mathrm{lev}}^{(m)}$ under observed-marginal weighting. Reversibility of $T$ is sufficient for a real spectrum and for the modal-weight representations, but is not required for the existence or estimation of any index in the table. $S_{\mathrm{lev}}$ and $\widetilde{B}_q$ are invariant to affine transformations of the state variable, $S_{\mathrm{rank}}$ to any strictly increasing transformation, and $S_2$ to any measurable bijection of the state space.
\end{minipage}
\end{table}

{\singlespacing
\begin{table}[H]
\centering
\scriptsize
\setlength{\tabcolsep}{2.2pt}
\caption{Ordered non-unit eigenvalues: point-estimator performance and 95\% country-bootstrap coverage. Std. Kern. and Adapt. Kern. denote standard and adaptive Gaussian kernels. Each interval uses 1,000 country-bootstrap samples. Mean CI width averages the widths across 100 Monte Carlo panels.}\label{tab:mc_spectra}
\begin{tabular}{@{}lllrrrrrrr@{}}
\toprule
Process & Estimator & Mode & True $\lambda_k$ & Mean & Median & Bias & RMSE & Coverage & Mean CI width\\
\midrule
AR(1), $\rho=0.8$ & Std. Kern. & $\lambda_2$ & 0.8000 & 0.8008 & 0.7993 & 0.0008 & 0.0285 & 0.95 & 0.0927\\
AR(1), $\rho=0.8$ & Std. Kern. & $\lambda_3$ & 0.6400 & 0.6368 & 0.6310 & -0.0032 & 0.0496 & 0.88 & 0.1553\\
AR(1), $\rho=0.8$ & Std. Kern. & $\lambda_4$ & 0.5120 & 0.4764 & 0.4773 & -0.0356 & 0.0756 & 0.72 & 0.1995\\
AR(1), $\rho=0.8$ & Std. Kern. & $\lambda_5$ & 0.4096 & 0.3260 & 0.3282 & -0.0836 & 0.1107 & 0.53 & 0.2201\\
AR(1), $\rho=0.8$ & Std. Kern. & $\lambda_6$ & 0.3277 & 0.2374 & 0.2244 & -0.0903 & 0.1191 & 0.65 & 0.2311\\
\addlinespace
AR(1), $\rho=0.8$ & Adapt. Kern. & $\lambda_2$ & 0.8000 & 0.7974 & 0.7969 & -0.0026 & 0.0203 & 0.95 & 0.0812\\
AR(1), $\rho=0.8$ & Adapt. Kern. & $\lambda_3$ & 0.6400 & 0.6574 & 0.6524 & 0.0174 & 0.0423 & 0.87 & 0.1300\\
AR(1), $\rho=0.8$ & Adapt. Kern. & $\lambda_4$ & 0.5120 & 0.5400 & 0.5379 & 0.0280 & 0.0521 & 0.94 & 0.1540\\
AR(1), $\rho=0.8$ & Adapt. Kern. & $\lambda_5$ & 0.4096 & 0.4213 & 0.4248 & 0.0117 & 0.0439 & 0.92 & 0.1637\\
AR(1), $\rho=0.8$ & Adapt. Kern. & $\lambda_6$ & 0.3277 & 0.3151 & 0.3113 & -0.0126 & 0.0417 & 0.81 & 0.1588\\
\addlinespace
\midrule
AR(1), $\rho=0.9$ & Std. Kern. & $\lambda_2$ & 0.9000 & 0.9094 & 0.9061 & 0.0094 & 0.0262 & 0.90 & 0.0734\\
AR(1), $\rho=0.9$ & Std. Kern. & $\lambda_3$ & 0.8100 & 0.8162 & 0.8120 & 0.0062 & 0.0424 & 0.87 & 0.1245\\
AR(1), $\rho=0.9$ & Std. Kern. & $\lambda_4$ & 0.7290 & 0.7150 & 0.7143 & -0.0140 & 0.0667 & 0.79 & 0.1811\\
AR(1), $\rho=0.9$ & Std. Kern. & $\lambda_5$ & 0.6561 & 0.5995 & 0.6001 & -0.0566 & 0.0981 & 0.53 & 0.2250\\
AR(1), $\rho=0.9$ & Std. Kern. & $\lambda_6$ & 0.5905 & 0.4878 & 0.4944 & -0.1027 & 0.1393 & 0.45 & 0.2620\\
\addlinespace
AR(1), $\rho=0.9$ & Adapt. Kern. & $\lambda_2$ & 0.9000 & 0.9041 & 0.9035 & 0.0041 & 0.0152 & 0.92 & 0.0643\\
AR(1), $\rho=0.9$ & Adapt. Kern. & $\lambda_3$ & 0.8100 & 0.8222 & 0.8233 & 0.0122 & 0.0351 & 0.89 & 0.1109\\
AR(1), $\rho=0.9$ & Adapt. Kern. & $\lambda_4$ & 0.7290 & 0.7454 & 0.7513 & 0.0164 & 0.0470 & 0.92 & 0.1446\\
AR(1), $\rho=0.9$ & Adapt. Kern. & $\lambda_5$ & 0.6561 & 0.6556 & 0.6574 & -0.0005 & 0.0461 & 0.88 & 0.1682\\
AR(1), $\rho=0.9$ & Adapt. Kern. & $\lambda_6$ & 0.5905 & 0.5615 & 0.5619 & -0.0290 & 0.0576 & 0.73 & 0.1809\\
\addlinespace
\midrule
TAR & Std. Kern. & $\lambda_2$ & 0.9851 & 0.9847 & 0.9842 & -0.0004 & 0.0063 & 0.99 & 0.0219\\
TAR & Std. Kern. & $\lambda_3$ & 0.8714 & 0.8944 & 0.8833 & 0.0230 & 0.0490 & 0.96 & 0.1221\\
TAR & Std. Kern. & $\lambda_4$ & 0.7800 & 0.8187 & 0.8025 & 0.0386 & 0.0746 & 0.91 & 0.1632\\
TAR & Std. Kern. & $\lambda_5$ & 0.7388 & 0.7527 & 0.7299 & 0.0140 & 0.0878 & 0.93 & 0.2312\\
TAR & Std. Kern. & $\lambda_6$ & 0.6453 & 0.6713 & 0.6447 & 0.0260 & 0.1216 & 0.95 & 0.3074\\
\addlinespace
TAR & Adapt. Kern. & $\lambda_2$ & 0.9851 & 0.9838 & 0.9825 & -0.0014 & 0.0068 & 1.00 & 0.0273\\
TAR & Adapt. Kern. & $\lambda_3$ & 0.8714 & 0.8974 & 0.8865 & 0.0260 & 0.0492 & 0.94 & 0.1466\\
TAR & Adapt. Kern. & $\lambda_4$ & 0.7800 & 0.8270 & 0.8186 & 0.0470 & 0.0645 & 0.83 & 0.1705\\
TAR & Adapt. Kern. & $\lambda_5$ & 0.7388 & 0.7695 & 0.7669 & 0.0307 & 0.0570 & 1.00 & 0.2021\\
TAR & Adapt. Kern. & $\lambda_6$ & 0.6453 & 0.7038 & 0.6916 & 0.0585 & 0.0886 & 0.98 & 0.2558\\
\addlinespace
TAR & TAR plug-in & $\lambda_2$ & 0.9851 & 0.9836 & 0.9838 & -0.0015 & 0.0042 & 0.97 & 0.0164\\
TAR & TAR plug-in & $\lambda_3$ & 0.8714 & 0.8702 & 0.8697 & -0.0012 & 0.0221 & 0.93 & 0.0920\\
TAR & TAR plug-in & $\lambda_4$ & 0.7800 & 0.7879 & 0.7837 & 0.0079 & 0.0258 & 0.95 & 0.1116\\
TAR & TAR plug-in & $\lambda_5$ & 0.7388 & 0.7317 & 0.7314 & -0.0071 & 0.0329 & 0.93 & 0.1345\\
TAR & TAR plug-in & $\lambda_6$ & 0.6453 & 0.6520 & 0.6462 & 0.0067 & 0.0441 & 0.95 & 0.1691\\
\addlinespace
\midrule
TAR, persistent & Std. Kern. & $\lambda_2$ & 0.9959 & 0.9938 & 0.9947 & -0.0021 & 0.0049 & 0.96 & 0.0157\\
TAR, persistent & Std. Kern. & $\lambda_3$ & 0.8870 & 0.9183 & 0.9098 & 0.0313 & 0.0549 & 0.91 & 0.1269\\
TAR, persistent & Std. Kern. & $\lambda_4$ & 0.7958 & 0.8582 & 0.8331 & 0.0624 & 0.0961 & 0.82 & 0.1820\\
TAR, persistent & Std. Kern. & $\lambda_5$ & 0.7731 & 0.8101 & 0.7741 & 0.0369 & 0.1051 & 0.98 & 0.2462\\
TAR, persistent & Std. Kern. & $\lambda_6$ & 0.6773 & 0.7389 & 0.6878 & 0.0616 & 0.1484 & 0.98 & 0.3298\\
\addlinespace
TAR, persistent & Adapt. Kern. & $\lambda_2$ & 0.9959 & 0.9923 & 0.9924 & -0.0036 & 0.0055 & 1.00 & 0.0174\\
TAR, persistent & Adapt. Kern. & $\lambda_3$ & 0.8870 & 0.9154 & 0.9103 & 0.0284 & 0.0510 & 0.91 & 0.1423\\
TAR, persistent & Adapt. Kern. & $\lambda_4$ & 0.7958 & 0.8467 & 0.8409 & 0.0508 & 0.0672 & 0.75 & 0.1917\\
TAR, persistent & Adapt. Kern. & $\lambda_5$ & 0.7731 & 0.7928 & 0.7848 & 0.0197 & 0.0546 & 0.97 & 0.2363\\
TAR, persistent & Adapt. Kern. & $\lambda_6$ & 0.6773 & 0.7367 & 0.7253 & 0.0593 & 0.0901 & 0.94 & 0.2990\\
\addlinespace
TAR, persistent & TAR plug-in & $\lambda_2$ & 0.9959 & 0.9935 & 0.9940 & -0.0025 & 0.0034 & 0.96 & 0.0128\\
TAR, persistent & TAR plug-in & $\lambda_3$ & 0.8870 & 0.8858 & 0.8858 & -0.0012 & 0.0242 & 0.97 & 0.0980\\
TAR, persistent & TAR plug-in & $\lambda_4$ & 0.7958 & 0.8094 & 0.8060 & 0.0136 & 0.0310 & 0.96 & 0.1135\\
TAR, persistent & TAR plug-in & $\lambda_5$ & 0.7731 & 0.7615 & 0.7604 & -0.0117 & 0.0329 & 0.92 & 0.1427\\
TAR, persistent & TAR plug-in & $\lambda_6$ & 0.6773 & 0.6847 & 0.6815 & 0.0073 & 0.0471 & 0.98 & 0.1744\\
\bottomrule
\end{tabular}
\end{table}
}

{\singlespacing
\begin{table}[H]
\centering
\footnotesize
\setlength{\tabcolsep}{2pt}
\caption{Dominant-mode mobility, $S_2$: point-estimator performance and 95\% country-bootstrap coverage. Rows are the Monte Carlo designs; within each design the standard (Std. Kern.) and adaptive (Adapt. Kern.) Gaussian kernel estimators are stacked for direct comparison, followed by the TAR plug-in where it applies. Each interval uses 1,000 country-bootstrap samples and coverage uses all 100 simulated panels. Tables~\ref{tab:mc_s2}--\ref{tab:mc_b1} have the same layout.}\label{tab:mc_s2}
\begin{tabular}{@{}llrrrrrrr@{}}
\toprule
Process & Estimator & True & Mean & Median & Bias & RMSE & Coverage & CI width\\
\midrule
AR(1), $\rho=0.8$ & Std. Kern. & 0.2000 & 0.1992 & 0.2007 & -0.0008 & 0.0285 & 0.95 & 0.0927 \\
 & Adapt. Kern. & 0.2000 & 0.2026 & 0.2031 & 0.0026 & 0.0203 & 0.95 & 0.0812 \\
\addlinespace
AR(1), $\rho=0.9$ & Std. Kern. & 0.1000 & 0.0906 & 0.0939 & -0.0094 & 0.0262 & 0.90 & 0.0734 \\
 & Adapt. Kern. & 0.1000 & 0.0959 & 0.0965 & -0.0041 & 0.0152 & 0.92 & 0.0643 \\
\addlinespace
TAR & Std. Kern. & 0.0149 & 0.0153 & 0.0158 & 0.0004 & 0.0063 & 0.99 & 0.0219 \\
 & Adapt. Kern. & 0.0149 & 0.0162 & 0.0175 & 0.0014 & 0.0068 & 1.00 & 0.0273 \\
 & TAR plug-in & 0.0149 & 0.0164 & 0.0162 & 0.0015 & 0.0042 & 0.97 & 0.0164 \\
\addlinespace
TAR, persistent & Std. Kern. & 0.0041 & 0.0062 & 0.0053 & 0.0021 & 0.0049 & 0.96 & 0.0157 \\
 & Adapt. Kern. & 0.0041 & 0.0077 & 0.0076 & 0.0036 & 0.0055 & 1.00 & 0.0174 \\
 & TAR plug-in & 0.0041 & 0.0065 & 0.0060 & 0.0025 & 0.0034 & 0.96 & 0.0128 \\
\bottomrule
\end{tabular}
\end{table}
}

{\singlespacing
\begin{table}[H]
\centering
\footnotesize
\setlength{\tabcolsep}{2pt}
\caption{Level-weighted index, $S_{\mathrm{lev}}$: point-estimator performance and 95\% country-bootstrap coverage. Layout as in Table~\ref{tab:mc_s2}. Under stationarity $S_{\mathrm{lev}}$ is also the normalized quadratic Bartholomew index. The mean CI width of the normalized displacement indices excludes three panels in which the estimated invariant distribution collapses and the normalizing denominator is numerically zero; inclusion would change no coverage rate but would make the reported mean width uninformative. Density-free: sample estimator of Section~\ref{sec:estimation}, computed from the simulated pairs with no kernel, bandwidth or grid, with 95\% country-bootstrap percentile intervals; it does not depend on the kernel set-up and is reported once per design.}\label{tab:mc_slev}
\begin{tabular}{@{}llrrrrrrr@{}}
\toprule
Process & Estimator & True & Mean & Median & Bias & RMSE & Coverage & CI width\\
\midrule
AR(1), $\rho=0.8$ & Std. Kern. & 0.2000 & 0.2090 & 0.2067 & 0.0090 & 0.0432 & 0.95 & 0.0885 \\
 & Adapt. Kern. & 0.2000 & 0.2063 & 0.2069 & 0.0063 & 0.0205 & 0.94 & 0.0759 \\
 & Density-free & 0.2000 & 0.2013 & 0.1998 & 0.0013 & 0.0182 & 0.94 & 0.0670 \\
\addlinespace
AR(1), $\rho=0.9$ & Std. Kern. & 0.1000 & 0.1109 & 0.0997 & 0.0109 & 0.0991 & 0.95 & 0.1089 \\
 & Adapt. Kern. & 0.1000 & 0.0986 & 0.1001 & -0.0014 & 0.0145 & 0.94 & 0.0577 \\
 & Density-free & 0.1000 & 0.1015 & 0.1011 & 0.0015 & 0.0107 & 0.97 & 0.0446 \\
\addlinespace
TAR & Std. Kern. & 0.0319 & 0.0500 & 0.0326 & 0.0181 & 0.1029 & 0.97 & 0.1749 \\
 & Adapt. Kern. & 0.0319 & 0.0364 & 0.0320 & 0.0045 & 0.0378 & 1.00 & 0.3716 \\
 & TAR plug-in & 0.0319 & 0.0360 & 0.0350 & 0.0042 & 0.0080 & 0.93 & 0.0439 \\
 & Density-free & 0.0319 & 0.0319 & 0.0318 & 0.0000 & 0.0028 & 0.95 & 0.0112 \\
\addlinespace
TAR, persistent & Std. Kern. & 0.0225 & 0.0388 & 0.0280 & 0.0163 & 0.0339 & 0.96 & 0.2684 \\
 & Adapt. Kern. & 0.0225 & 0.0477 & 0.0258 & 0.0252 & 0.1091 & 1.00 & 0.6883 \\
 & TAR plug-in & 0.0225 & 0.0394 & 0.0300 & 0.0169 & 0.0320 & 0.95 & 0.1174 \\
 & Density-free & 0.0225 & 0.0220 & 0.0219 & -0.0005 & 0.0020 & 0.98 & 0.0091 \\
\bottomrule
\end{tabular}
\end{table}
}

{\singlespacing
\begin{table}[H]
\centering
\footnotesize
\setlength{\tabcolsep}{2pt}
\caption{Rank-weighted index, $S_{\mathrm{rank}}$: point-estimator performance and 95\% country-bootstrap coverage. Layout as in Table~\ref{tab:mc_s2}. The mean CI width of the normalized displacement indices excludes three panels in which the estimated invariant distribution collapses and the normalizing denominator is numerically zero; inclusion would change no coverage rate but would make the reported mean width uninformative. Density-free: sample estimator of Section~\ref{sec:estimation}, computed from the simulated pairs with no kernel, bandwidth or grid, with 95\% country-bootstrap percentile intervals; it does not depend on the kernel set-up and is reported once per design.}\label{tab:mc_srank}
\begin{tabular}{@{}llrrrrrrr@{}}
\toprule
Process & Estimator & True & Mean & Median & Bias & RMSE & Coverage & CI width\\
\midrule
AR(1), $\rho=0.8$ & Std. Kern. & 0.2141 & 0.2249 & 0.2215 & 0.0108 & 0.0536 & 0.95 & 0.0986 \\
 & Adapt. Kern. & 0.2141 & 0.2235 & 0.2242 & 0.0094 & 0.0235 & 0.94 & 0.0867 \\
 & Density-free & 0.2141 & 0.2158 & 0.2175 & 0.0017 & 0.0198 & 0.92 & 0.0779 \\
\addlinespace
AR(1), $\rho=0.9$ & Std. Kern. & 0.1085 & 0.1199 & 0.1061 & 0.0113 & 0.1014 & 0.97 & 0.1233 \\
 & Adapt. Kern. & 0.1085 & 0.1082 & 0.1078 & -0.0003 & 0.0152 & 0.98 & 0.0721 \\
 & Density-free & 0.1085 & 0.1124 & 0.1109 & 0.0038 & 0.0130 & 0.96 & 0.0538 \\
\addlinespace
TAR & Std. Kern. & 0.0471 & 0.0727 & 0.0495 & 0.0256 & 0.1020 & 0.98 & 0.2313 \\
 & Adapt. Kern. & 0.0471 & 0.0777 & 0.0509 & 0.0306 & 0.1083 & 0.98 & 0.4928 \\
 & TAR plug-in & 0.0471 & 0.0613 & 0.0532 & 0.0142 & 0.0277 & 0.97 & 0.1163 \\
 & Density-free & 0.0471 & 0.0487 & 0.0468 & 0.0016 & 0.0079 & 0.92 & 0.0303 \\
\addlinespace
TAR, persistent & Std. Kern. & 0.0634 & 0.0910 & 0.0826 & 0.0276 & 0.0623 & 0.98 & 0.3269 \\
 & Adapt. Kern. & 0.0634 & 0.1109 & 0.0678 & 0.0475 & 0.1713 & 0.99 & 0.7802 \\
 & TAR plug-in & 0.0634 & 0.0979 & 0.0892 & 0.0344 & 0.0637 & 1.00 & 0.1837 \\
 & Density-free & 0.0634 & 0.0607 & 0.0590 & -0.0027 & 0.0120 & 0.95 & 0.0466 \\
\bottomrule
\end{tabular}
\end{table}
}

{\singlespacing
\begin{table}[H]
\centering
\footnotesize
\setlength{\tabcolsep}{2pt}
\caption{Normalized Bartholomew index with $q=1$: point-estimator performance and 95\% country-bootstrap coverage. Layout as in Table~\ref{tab:mc_s2}. The mean CI width of the normalized displacement indices excludes three panels in which the estimated invariant distribution collapses and the normalizing denominator is numerically zero; inclusion would change no coverage rate but would make the reported mean width uninformative. Density-free: estimator \eqref{eq:b1_df}, computed from the simulated pairs with no kernel, bandwidth or grid, with 95\% country-bootstrap percentile intervals; it does not depend on the kernel set-up and is reported once per design.}\label{tab:mc_b1}
\begin{tabular}{@{}llrrrrrrr@{}}
\toprule
Process & Estimator & True & Mean & Median & Bias & RMSE & Coverage & CI width\\
\midrule
AR(1), $\rho=0.8$ & Std. Kern. & 0.4472 & 0.4534 & 0.4528 & 0.0062 & 0.0364 & 0.94 & 0.0997 \\
 & Adapt. Kern. & 0.4472 & 0.4470 & 0.4492 & -0.0002 & 0.0221 & 0.95 & 0.0860 \\
 & Density-free & 0.4472 & 0.4485 & 0.4476 & 0.0013 & 0.0205 & 0.96 & 0.0768 \\
\addlinespace
AR(1), $\rho=0.9$ & Std. Kern. & 0.3162 & 0.3179 & 0.3121 & 0.0017 & 0.0769 & 0.96 & 0.1474 \\
 & Adapt. Kern. & 0.3162 & 0.3069 & 0.3086 & -0.0094 & 0.0242 & 0.94 & 0.0959 \\
 & Density-free & 0.3162 & 0.3190 & 0.3174 & 0.0028 & 0.0170 & 0.95 & 0.0709 \\
\addlinespace
TAR & Std. Kern. & 0.1749 & 0.1861 & 0.1730 & 0.0112 & 0.0988 & 0.99 & 0.2704 \\
 & Adapt. Kern. & 0.1749 & 0.1812 & 0.1712 & 0.0063 & 0.0721 & 0.99 & 0.4372 \\
 & TAR plug-in & 0.1749 & 0.1826 & 0.1791 & 0.0077 & 0.0220 & 0.98 & 0.1208 \\
 & Density-free & 0.1749 & 0.1752 & 0.1748 & 0.0003 & 0.0080 & 0.94 & 0.0321 \\
\addlinespace
TAR, persistent & Std. Kern. & 0.1515 & 0.1835 & 0.1631 & 0.0319 & 0.0868 & 0.98 & 0.4079 \\
 & Adapt. Kern. & 0.1515 & 0.1870 & 0.1533 & 0.0355 & 0.1375 & 1.00 & 0.7268 \\
 & TAR plug-in & 0.1515 & 0.1938 & 0.1714 & 0.0423 & 0.0778 & 1.00 & 0.2518 \\
 & Density-free & 0.1515 & 0.1493 & 0.1491 & -0.0022 & 0.0080 & 0.97 & 0.0355 \\
\bottomrule
\end{tabular}
\end{table}
}

\begin{table}[H]
\centering
\caption{Estimation roadmap: density-based versus density-free methods.}
\label{tab:estimation_map}
\footnotesize
\setlength{\tabcolsep}{4pt}
\renewcommand{\arraystretch}{1.2}
\begin{tabularx}{\linewidth}{@{}>{\raggedright\arraybackslash}p{.19\linewidth}>{\raggedright\arraybackslash}p{.22\linewidth}>{\raggedright\arraybackslash}p{.28\linewidth}>{\raggedright\arraybackslash}X@{}}
\hline\hline
Index / Target & Density-based (kernel + grid) & Density-free & Recommended method \\
\hline
$S_2 = 1 - \lambda_2$ and spectrum $\{\lambda_k\}$ & Required (eigenvalues of $\widehat{P}$); adaptive Gaussian kernel & Not available (requires operator $T$) & \textbf{Density-based} (adaptive Gaussian kernel) \\
\hline
$S_{\mathrm{lev}}, S_{\mathrm{rank}}, \widetilde{B}_1$ ($\pi$-weighted, long-run) & Required when $m_t \ne \pi$; sensitive to $\hat{\pi}$ when $\lambda_2 \approx 1$ & Coincides with the observed-marginal estimators only under stationarity ($m_t = \pi$) & \textbf{Density-free} if stationary; \textbf{Density-based} diagnostic if $m_t \ne \pi$ \\
\hline
$S_{\mathrm{lev}}^{(m)}, S_{\mathrm{rank}}^{(m)}, \widetilde{B}_1^{(m)}$ (observed-marginal) & Available via $\hat{m}_{t,i}\widehat{P}_{ij}$; $O(h^2)$ smoothing bias & Asymptotically normal, no bandwidth or grid; Eqs.~\eqref{eq:b1_df}--\eqref{eq:srank_df} & \textbf{Density-free} (headline); density-based as robustness \\
\hline\hline
\end{tabularx}
\end{table}

{\singlespacing
\begin{table}[H]
\centering
\small
\caption{Five-year mobility estimates for all countries}\label{tab:app_all}
\begin{tabular}{@{}lccc@{}}
\toprule
Index & 1970--1995 & 2000--2010 & 2009--2019 \\
\midrule
$S_2$ & 0.0060 [0.0013, 0.0210] & 0.1074 [0.0655, 0.2093] & 0.0065 [0.0005, 0.0491] \\
$S_{\mathrm{lev}}^{(m)}$ & 0.0231 [0.0148, 0.0364] & 0.0160 [0.0114, 0.0237] & 0.0132 [0.0072, 0.0358] \\
$S_{\mathrm{rank}}^{(m)}$ & 0.0185 [0.0130, 0.0231] & 0.0180 [0.0112, 0.0233] & 0.0221 [0.0090, 0.0756] \\
$\widetilde B_1^{(m)}$ & 0.1228 [0.1008, 0.1477] & 0.1066 [0.0896, 0.1296] & 0.0826 [0.0660, 0.1144] \\
\midrule
\multicolumn{4}{@{}l}{\emph{Robustness: density-based (adaptive Gaussian kernel) estimates}} \\
$S_{\mathrm{lev}}^{(m)}$ & 0.0231 [0.0148, 0.0363] & 0.0160 [0.0114, 0.0237] & 0.0133 [0.0073, 0.0357] \\
$S_{\mathrm{rank}}^{(m)}$ & 0.0183 [0.0131, 0.0232] & 0.0185 [0.0119, 0.0253] & 0.0194 [0.0081, 0.0806] \\
$\widetilde B_1^{(m)}$ & 0.1225 [0.1005, 0.1476] & 0.1065 [0.0898, 0.1295] & 0.0828 [0.0663, 0.1137] \\
\midrule
\multicolumn{4}{@{}l}{\emph{Displacement indices weighted by the fitted invariant distribution $\widehat\pi$}} \\
$S_{\mathrm{lev}}$ & 0.0118 & 0.1605 & 0.0107 \\
$S_{\mathrm{rank}}$ & 0.0994 & 0.1786 & 0.0158 \\
$\widetilde B_1$ & 0.0894 & 0.3721 & 0.0756 \\
\bottomrule
\end{tabular}
\par\smallskip
\begin{minipage}{0.96\linewidth}\footnotesize
Entries in the upper and middle panels are point estimates and 95\% country-bootstrap BCa intervals; the lower panel reports point estimates only.
$S_2$ and the middle and lower panels use the adaptive Gaussian kernel. The observed-marginal displacement indices in the upper panel (superscript $(m)$) are the density-free estimators of Section~\ref{sec:est_df}, computed directly from the observed transition pairs with no kernel, bandwidth or grid; the rank index uses the empirical distribution function of origins and destinations pooled. The middle panel reports, as a robustness check, the adaptive-kernel estimates of the same indices, which weight transitions by the estimated origin marginal and also use it as the rank reference. The lower panel weights transitions by the fitted invariant distribution $\widehat\pi$, as in the definitions of Section~\ref{sec:indices}.
No intervals are reported for the $\widehat\pi$-weighted indices: resampling countries with replacement duplicates some of them and concentrates $\widehat\pi$ on fewer cells, so the bootstrap distribution of these indices is not centred on the estimate (for five-year transitions of all countries in 2009--2019, the effective number of cells of $\widehat\pi$ is 208, above 99.6\% of the bootstrap replicates, and the point estimate of $S_{\mathrm{rank}}$ lies below 99.5\% of them).
\end{minipage}
\end{table}
}

{\singlespacing
\begin{table}[H]
\centering
\small
\caption{Paired country-bootstrap tests of five-year mobility differences across periods, all countries}\label{tab:paired_all_five}
\begin{tabular}{@{}llccc@{}}
\toprule
Index & Comparison & $D$ & 90\% bootstrap interval & $p$-value \\
\midrule
$S_2$ & 1970--1995 vs 2000--2010 & $-0.1014^{*}$ & [-0.2015, -0.0013] & 0.091 \\
 & 2000--2010 vs 2009--2019 & $0.1009^{*}$ & [0.0016, 0.2001] & 0.096 \\
 & 1970--1995 vs 2009--2019 & -0.0005 & [-0.0130, 0.0119] & 0.937 \\
$S_{\mathrm{lev}}^{(m)}$ & 1970--1995 vs 2000--2010 & $0.0071^{*}$ & [0.0004, 0.0139] & 0.085 \\
 & 2000--2010 vs 2009--2019 & 0.0027 & [-0.0055, 0.0110] & 0.585 \\
 & 1970--1995 vs 2009--2019 & 0.0099 & [-0.0009, 0.0206] & 0.129 \\
$S_{\mathrm{rank}}^{(m)}$ & 1970--1995 vs 2000--2010 & 0.0006 & [-0.0071, 0.0082] & 0.889 \\
 & 2000--2010 vs 2009--2019 & -0.0041 & [-0.0243, 0.0160] & 0.768 \\
 & 1970--1995 vs 2009--2019 & -0.0036 & [-0.0233, 0.0162] & 0.774 \\
$\widetilde B_1^{(m)}$ & 1970--1995 vs 2000--2010 & 0.0162 & [-0.0002, 0.0326] & 0.105 \\
 & 2000--2010 vs 2009--2019 & $0.0240^{**}$ & [0.0066, 0.0414] & 0.028 \\
 & 1970--1995 vs 2009--2019 & $0.0402^{***}$ & [0.0191, 0.0612] & $<0.001$ \\
\bottomrule
\end{tabular}
\par\smallskip
\begin{minipage}{0.96\linewidth}\footnotesize
$D$ is the index in the first period minus its value in the second. Estimates are those of Table~\ref{tab:app_all}: adaptive Gaussian kernel with Sheather--Jones bandwidth on the $400 \times 400$ grid for $S_2$, and density-free estimates for the observed-marginal displacement indices.
Each of the 1,000 bootstrap replications resamples countries with replacement once and uses the same draw for both periods and all indices. The $p$-value for $D=0$ is the share of replications with $|D^*_b - D| \ge |D|$. The interval is $D \pm c$, where $c$ is the 90\% quantile of $|D^*_b - D|$. $^{*}$, $^{**}$, $^{***}$: $p \le 0.10$, $0.05$, $0.01$.
\end{minipage}
\end{table}
}

{\singlespacing
\begin{table}[H]
\centering
\small
\caption{Five-year mobility estimates by initial-income tercile}\label{tab:app_terciles}
\begin{tabular}{@{}lccc@{}}
\toprule
Index & 1970--1995 & 2000--2010 & 2009--2019 \\
\midrule
\multicolumn{4}{@{}l}{\emph{Low-income tercile}} \\
$S_2$ & 0.0000 [0.0000, 0.0413] & 0.0000 [0.0000, 0.1295] & 0.0497 [0.0061, 0.2004] \\
$S_{\mathrm{lev}}^{(m)}$ & 0.0911 [0.0647, 0.1287] & 0.0308 [0.0050, 0.0981] & 0.0354 [0.0090, 0.1219] \\
$S_{\mathrm{rank}}^{(m)}$ & 0.0671 [0.0401, 0.1019] & 0.0988 [0.0387, 0.2302] & 0.0282 [0.0167, 0.0349] \\
$\widetilde B_1^{(m)}$ & 0.2505 [0.2045, 0.2919] & 0.1760 [0.0853, 0.2793] & 0.1467 [0.0929, 0.2296] \\
\multicolumn{4}{@{}l}{\quad\emph{Robustness: density-based estimates}} \\
$S_{\mathrm{lev}}^{(m)}$ & 0.0910 [0.0646, 0.1287] & 0.0308 [0.0059, 0.0981] & 0.0357 [0.0091, 0.1219] \\
$S_{\mathrm{rank}}^{(m)}$ & 0.0659 [0.0413, 0.1011] & 0.0943 [0.0345, 0.2369] & 0.0260 [0.0126, 0.0378] \\
$\widetilde B_1^{(m)}$ & 0.2489 [0.2023, 0.2917] & 0.1745 [0.0917, 0.2801] & 0.1463 [0.0911, 0.2298] \\
\midrule
\multicolumn{4}{@{}l}{\emph{Middle-income tercile}} \\
$S_2$ & 0.0000 [0.0000, 0.0178] & 0.0257 [0.0001, 0.1440] & 0.0097 [0.0015, 0.0630] \\
$S_{\mathrm{lev}}^{(m)}$ & 0.0827 [0.0604, 0.1196] & 0.0235 [0.0109, 0.0492] & 0.0119 [0.0047, 0.0331] \\
$S_{\mathrm{rank}}^{(m)}$ & 0.0701 [0.0469, 0.0931] & 0.0375 [0.0164, 0.0715] & 0.0193 [0.0089, 0.0259] \\
$\widetilde B_1^{(m)}$ & 0.2644 [0.2263, 0.3078] & 0.1315 [0.0895, 0.1933] & 0.0971 [0.0659, 0.1526] \\
\multicolumn{4}{@{}l}{\quad\emph{Robustness: density-based estimates}} \\
$S_{\mathrm{lev}}^{(m)}$ & 0.0826 [0.0603, 0.1194] & 0.0235 [0.0108, 0.0492] & 0.0118 [0.0047, 0.0331] \\
$S_{\mathrm{rank}}^{(m)}$ & 0.0693 [0.0449, 0.0941] & 0.0318 [0.0118, 0.0751] & 0.0156 [0.0060, 0.0294] \\
$\widetilde B_1^{(m)}$ & 0.2633 [0.2255, 0.3055] & 0.1312 [0.0892, 0.1932] & 0.0968 [0.0646, 0.1522] \\
\midrule
\multicolumn{4}{@{}l}{\emph{High-income tercile}} \\
$S_2$ & 0.0385 [0.0140, 0.0881] & 0.2126 [0.1168, 0.5211] & 0.0058 [0.0000, 0.0454] \\
$S_{\mathrm{lev}}^{(m)}$ & 0.0905 [0.0539, 0.1561] & 0.0549 [0.0322, 0.0924] & 0.0456 [0.0185, 0.1120] \\
$S_{\mathrm{rank}}^{(m)}$ & 0.0894 [0.0521, 0.1414] & 0.0964 [0.0456, 0.1929] & 0.0386 [0.0241, 0.0510] \\
$\widetilde B_1^{(m)}$ & 0.2609 [0.2058, 0.3374] & 0.2325 [0.1749, 0.2919] & 0.1602 [0.1166, 0.2274] \\
\multicolumn{4}{@{}l}{\quad\emph{Robustness: density-based estimates}} \\
$S_{\mathrm{lev}}^{(m)}$ & 0.0905 [0.0539, 0.1560] & 0.0547 [0.0322, 0.0921] & 0.0456 [0.0185, 0.1118] \\
$S_{\mathrm{rank}}^{(m)}$ & 0.0866 [0.0492, 0.1401] & 0.1024 [0.0456, 0.2167] & 0.0300 [0.0177, 0.0407] \\
$\widetilde B_1^{(m)}$ & 0.2599 [0.2050, 0.3369] & 0.2314 [0.1734, 0.2903] & 0.1608 [0.1164, 0.2294] \\
\bottomrule
\end{tabular}
\par\smallskip
\begin{minipage}{0.96\linewidth}\footnotesize
Point estimates and 95\% country-bootstrap BCa intervals; 34 countries per tercile of 1970 relative GDP per worker, membership fixed. $S_2$: adaptive Gaussian kernel as in Table~\ref{tab:app_all}. Displacement indices: density-free estimators (Section~\ref{sec:est_df}); the rows labelled ``density-based'' report the adaptive-kernel estimates as a robustness check. Indices weighted by the fitted invariant distribution $\widehat\pi$ are not reported for the terciles: a fixed initial-income cohort need not form an autonomous Markov system, and its $\widehat\pi$ often collapses onto a few grid cells.
\end{minipage}
\end{table}
}

{\singlespacing
\begin{table}[H]
\centering
\small
\caption{Paired country-bootstrap tests of five-year mobility differences across periods, high-income tercile}\label{tab:paired_high_five}
\begin{tabular}{@{}llccc@{}}
\toprule
Index & Comparison & $D$ & 90\% bootstrap interval & $p$-value \\
\midrule
$S_2$ & 1970--1995 vs 2000--2010 & $-0.1741^{**}$ & [-0.3170, -0.0313] & 0.025 \\
 & 2000--2010 vs 2009--2019 & $0.2068^{***}$ & [0.0611, 0.3526] & 0.002 \\
 & 1970--1995 vs 2009--2019 & $0.0327^{*}$ & [0.0048, 0.0606] & 0.060 \\
$S_{\mathrm{lev}}^{(m)}$ & 1970--1995 vs 2000--2010 & 0.0356 & [-0.0019, 0.0731] & 0.120 \\
 & 2000--2010 vs 2009--2019 & 0.0093 & [-0.0304, 0.0490] & 0.717 \\
 & 1970--1995 vs 2009--2019 & 0.0449 & [-0.0035, 0.0933] & 0.135 \\
$S_{\mathrm{rank}}^{(m)}$ & 1970--1995 vs 2000--2010 & -0.0071 & [-0.0816, 0.0675] & 0.852 \\
 & 2000--2010 vs 2009--2019 & 0.0579 & [-0.0022, 0.1180] & 0.109 \\
 & 1970--1995 vs 2009--2019 & 0.0508 & [-0.0002, 0.1018] & 0.101 \\
$\widetilde B_1^{(m)}$ & 1970--1995 vs 2000--2010 & 0.0284 & [-0.0258, 0.0825] & 0.412 \\
 & 2000--2010 vs 2009--2019 & $0.0723^{**}$ & [0.0144, 0.1303] & 0.041 \\
 & 1970--1995 vs 2009--2019 & $0.1007^{***}$ & [0.0462, 0.1551] & 0.003 \\
\bottomrule
\end{tabular}
\par\smallskip
\begin{minipage}{0.96\linewidth}\footnotesize
The high-income tercile comprises the 34 countries in the top tercile of relative GDP per worker in 1970. The estimators, paired country-bootstrap procedure, and significance notation are as in Table~\ref{tab:paired_all_five}. The corresponding estimates are reported in Table~\ref{tab:app_terciles}.
\end{minipage}
\end{table}
}

\clearpage
\section*{Figures}
\addcontentsline{toc}{section}{Figures}

\clearpage
\appendix
\counterwithin{equation}{section}
\counterwithin{table}{section}
\counterwithin{figure}{section}

\section{The Sommers--Conlisk decomposition in continuous state space}\label{app:sc}

For a regular, diagonalizable $n \times n$ transition matrix $P$, Equation~(2) of \citet{SommersConlisk1979} writes
\begin{equation}\label{eq:sc_finite}
    P^t = \mathbf{1}\pi' + \lambda_2^t G_2 + \cdots + \lambda_n^t G_n,
    \qquad G_k = u_k v_k', \quad 1 = \lambda_1 > |\lambda_2| \ge \cdots \ge |\lambda_n|,
\end{equation}
with biorthogonal right and left eigenvectors $v_k' u_l = \delta_{kl}$, where $v_k'$ denotes the row of the dual basis. We use two continuous-state counterparts. The first describes a single separated dominant mode, as a benchmark for interpreting $S_2$ in our fitted examples. The second gives the full expansion for the stationary Gaussian AR(1). Subsection~\ref{app:sc_tar} treats the two-regime TAR separately.

\subsection{A separated dominant mode and the Gaussian expansion}\label{app:sc_levels}

Let $T$ be the transition operator of a stationary process with invariant law $\pi$. On $L^2(\pi)$, let $\Pi f = \mathbb{E}_\pi[f]\,1$ and $T_0=T-\Pi$. Stationarity gives $T\Pi=\Pi T=\Pi$, so $T^t=\Pi+T_0^t$ for integers $t\ge1$.

\begin{proposition}[Spectral expansions used in the paper]\label{prop:sc_levels}
\begin{enumerate}
    \item[(A)] Assume $\lambda_2\in(0,1)$ is an algebraically simple eigenvalue of $T_0$. Its modulus strictly exceeds those of all other spectral values. Let $G_2$ be its spectral projector and $r_*$ the spectral radius on the complementary subspace. For any $r$ with $r_*<r<\lambda_2$, as $t\to\infty$,
    \begin{equation}\label{eq:sc_quasicompact}
        T^t=\Pi+\lambda_2^t G_2+O(r^t)
        \qquad\text{in operator norm}.
    \end{equation}
    \item[(B)] If $T$ is reversible and Hilbert--Schmidt and the constants span the eigenspace at $1$, the normalized $t$-step density of $T$ has the expansion
    \begin{equation}\label{eq:sc_compact}
        \frac{g^{(t)}(y\mid x)}{\pi(y)}
        =1+\sum_{k=2}^{\infty}\lambda_k^t\gamma_k(x)\gamma_k(y)
        \qquad\text{in }L^2(\pi\otimes\pi),\quad t\ge1,
    \end{equation}
    where the $\gamma_k$ form a real orthonormal eigenbasis and $\gamma_1=1$.
\end{enumerate}
\end{proposition}

\noindent\emph{Proof.} In (A), $G_2$ commutes with $T_0$ and $T_0 G_2=\lambda_2G_2$. The restriction of $T_0$ to the complementary invariant subspace has spectral radius $r_*$. The spectral-radius formula bounds its powers by $O(r^t)$ for every $r>r_*$. In (B), the spectral theorem gives the orthonormal expansion, and $\sum_{k=2}^{\infty}|\lambda_k|^{2t}<\infty$ gives convergence of the associated kernel in $L^2(\pi\otimes\pi)$. \hfill $\square$

In (A) the leading term decays at rate $\lambda_2^t$ for components with a nonzero projection on $G_2$. The stationary projection contributes only through $\Pi$. The same argument applies to a fitted transition matrix when its non-unit spectrum satisfies the stated separation.

\subsection{The Gaussian AR(1) and level mobility}\label{app:sc_linear}

For the stationary Gaussian AR(1), $X_{t+1}=a+\rho X_t+\sigma\varepsilon_{t+1}$ with $0<\rho<1$ and independent standard normal innovations, the normalized Hermite polynomials form the orthonormal eigenbasis. The eigenvalues are $\lambda_{k+1}=\rho^k$, so $\sum_{k=0}^{\infty}\rho^{2k}<\infty$ and Proposition~\ref{prop:sc_levels}(B) applies by Mehler's formula.

\begin{proposition}[Linear conditional mean]\label{prop:linear_mean}
In a stationary model with $\mathbb{E}[X_{t+1}\mid X_t]=a+\rho X_t$ and $0<\operatorname{Var}_\pi(X)<\infty$, the centered level $\tilde{x}=x-\mu_\pi$ is an eigenfunction of $T$ with eigenvalue $\rho$. For integer horizons $t\ge1$,
\begin{equation}\label{eq:linear_mobility}
    S_{\mathrm{lev}}(T^t)=1-\operatorname{Corr}_\pi(X_0,X_t)=1-\rho^t.
\end{equation}
In particular, $S_{\mathrm{lev}}=\widetilde{B}_2=1-\rho$ at one step.
\end{proposition}
\noindent\emph{Proof.} Stationarity gives $\mu_\pi=a+\rho\mu_\pi$, hence $T\tilde{x}=\rho\tilde{x}$ and $T^t\tilde{x}=\rho^t\tilde{x}$. Taking the inner product with $\tilde{x}$ and dividing by $\operatorname{Var}_\pi(X)$ gives the autocorrelation. The one-step identity with $\widetilde{B}_2$ follows from the quadratic-displacement definition in Subsection~\ref{sec:bartholomew}. \hfill $\square$

\subsection{The two-regime TAR under rare crossings}\label{app:sc_tar}

\paragraph{Stationary crossings and the two-state summary.}
In the two TAR designs of Subsection~\ref{sec:mc}, the regimes are $\mathcal{R}_1=\{x<\theta\}$ and $\mathcal{R}_2=\{x\ge\theta\}$, with attracting points $\mu_1<\theta<\mu_2$, autoregressive coefficients $\rho_1,\rho_2\in(0,1)$, and innovation variances $\sigma_1^2,\sigma_2^2$. Write $w_r=\pi(\mathcal{R}_r)$ for the stationary regime probabilities and define the one-step crossing probabilities
$p_{12}=\Pr_\pi(X_{t+1}\ge\theta\mid X_t<\theta)$ and
$p_{21}=\Pr_\pi(X_{t+1}<\theta\mid X_t\ge\theta)$. Stationary flow balance gives
\begin{equation}\label{eq:tar_weights}
    w_1p_{12}=w_2p_{21},\qquad
    w_1=\frac{p_{21}}{p_{12}+p_{21}},\qquad
    w_2=\frac{p_{12}}{p_{12}+p_{21}}.
\end{equation}

When crossings are rare, the local Gaussian AR(1) laws provide a reference for the stationary density,
\begin{equation}\label{eq:tar_mixture}
    \pi(x)\approx
    w_1\phi(x;\mu_1,\sigma_{X_1}^2)
      +w_2\phi(x;\mu_2,\sigma_{X_2}^2),
    \qquad \sigma_{X_r}^2=\frac{\sigma_r^2}{1-\rho_r^2}.
\end{equation}
Approximating the stationary lag pair in the origin regime by the local Gaussian AR(1) pair, with the origin conditioned to be in that regime, gives
\begin{equation}\label{eq:tar_crossings}
    \begin{aligned}
    p_{12} &\approx
    \frac{\Phi(z_1)-\Phi_2(z_1,z_1;\rho_1)}{\Phi(z_1)},\\
    p_{21} &\approx
    \frac{\Phi(-z_2)-\Phi_2(-z_2,-z_2;\rho_2)}{\Phi(-z_2)},
    \qquad z_r=\frac{\theta-\mu_r}{\sigma_{X_r}},
    \end{aligned}
\end{equation}
where $\Phi$ and $\Phi_2$ are the standard univariate and bivariate normal distribution functions.

The matrix of stationary one-step transitions between the two regimes has second eigenvalue
\begin{equation}\label{eq:tar_spectrum}
    \lambda_{\mathrm{reg}}=1-p_{12}-p_{21}.
\end{equation}
With exact crossing probabilities, this is also the lag-one autocorrelation of the stationary regime indicator. Crossing probabilities depend on the position within the origin regime, so this matrix summarizes one-step flows. Its second eigenvalue does not in general equal the dominant non-unit eigenvalue $\lambda_2$ of the full TAR operator. In our baseline and persistent designs, \eqref{eq:tar_crossings} gives crossing sums of $0.0292$ and $0.0067$. The corresponding spectral gaps of the numerical TAR benchmarks are $0.0149$ and $0.0041$.

\paragraph{A variance-weighted approximation.}
Let $\bar\mu_r=\mathbb{E}_\pi[X\mid X\in\mathcal{R}_r]$ and $\varsigma_r^2=\operatorname{Var}_\pi(X\mid X\in\mathcal{R}_r)$. The law of total variance gives the shares
\[
    \omega_B=\frac{w_1w_2(\bar\mu_1-\bar\mu_2)^2}{\operatorname{Var}_\pi(X)},
    \qquad
    \omega_r=\frac{w_r\varsigma_r^2}{\operatorname{Var}_\pi(X)},
    \qquad
    \omega_B+\omega_1+\omega_2=1.
\]
Write $\tilde{x}=x-\mu_\pi$. Its between-regime component and its two centered within-regime components are orthogonal at time zero. Autocovariances at positive lags can also contain cross-terms between these components.

\begin{remark}[Illustrative approximation for level mobility]\label{cor:tar_slev}
If the between-regime component is approximated by a two-state Markov chain, each within-regime component is approximated by its local AR(1), and cross-terms in the lagged covariance are neglected, the resulting approximation is
\begin{equation}\label{eq:tar_slev_split}
    S_{\mathrm{lev}}(T^t)\approx
    \omega_B(1-\lambda_{\mathrm{reg}}^t)
      +\omega_1(1-\rho_1^t)
      +\omega_2(1-\rho_2^t).
\end{equation}
\end{remark}
The formula illustrates how the within-regime and between-regime components can decay at different rates. Its accuracy depends on the horizon, the crossing rates, the variance shares, and the omitted covariances.

\paragraph{Numerical check for the two designs.}
For a grid approximation $P$ to the exact TAR transition law, let $x_c$ be the vector of grid values centered with respect to the invariant probability vector $\pi_P$, and let $D_{\pi_P}=\operatorname{diag}(\pi_P)$. Then
\begin{equation}\label{eq:tar_decomp}
    S_{\mathrm{lev}}(P^t)=1-
    \frac{x_c^\top D_{\pi_P} P^t x_c}{x_c^\top D_{\pi_P} x_c}.
\end{equation}
With $800$ equally spaced cells over $[-5,5]$ and the tails assigned to the endpoint cells, the baseline design gives $0.032$ at $t=1$ and $0.567$ at $t=50$. Using the crossing probabilities from \eqref{eq:tar_crossings} and the variance shares from the same grid, \eqref{eq:tar_slev_split} gives $0.052$ and $0.815$, respectively. For the persistent design at $t=100$, the corresponding values are $0.402$ and $0.560$. The stationary TAR exercise provides an interpretation of how a small $S_2$ can coexist with appreciable short-run displacement in the application, where the observed-marginal indices are computed directly from the data.

\FloatBarrier
\clearpage
\section{Asymptotic benchmarks for the estimators}\label{app:asymptotics}

We first give a conditional normal approximation for a real eigenvalue in the stationary panel setting of the Monte Carlo designs. We then discuss the direct displacement estimators for panels of short country histories.

\subsection{A simple real eigenvalue in stationary panels}\label{app:asymp_cont}

Consider $C$ independent and identically distributed unit histories from the same stationary AR(1) or TAR law. Write $X_{c,0},\dots,X_{c,L}$ for the observed states of unit $c$, where $c=1,\dots,C$. Each history supplies $L$ one-step pairs $(X_{c,t},X_{c,t+1})$, with origin $X_{c,t}$ and destination $X_{c,t+1}$, for $t=0,\dots,L-1$. There are $N=CL$ pairs in all. We let $C\to\infty$ with $L$ fixed. This is the stationary sampling benchmark for the simulations after burn-in.

Let $\lambda\in(0,1)$ be an algebraically simple, isolated eigenvalue of $T$ on $L^2(\pi)$. Write $\gamma$ and $\gamma^*$ for real right and left eigenfunctions, with
$T\gamma=\lambda\gamma$, $T^*\gamma^*=\lambda\gamma^*$, and
$\langle\gamma^*,\gamma\rangle_\pi=1$. Here $T^*$ is the adjoint in $L^2(\pi)$.

\begin{theorem}[Conditional normal approximation in stationary panels]\label{thm:asymp_eig}
Suppose $\widehat T$ is represented as an operator on the same $L^2(\pi)$ space as $T$ and satisfies the following conditions as $C\to\infty$ with $L$ fixed.
\begin{enumerate}
    \item[(i)] $\|\widehat T-T\|=o_p(N^{-1/4})$ in operator norm.
    \item[(ii)] The first-order operator term admits an expansion over the observed one-step pairs,
    \[
        \langle\gamma^*,(\widehat T-T)\gamma\rangle_\pi
        =\frac{1}{N}\sum_{c=1}^C\sum_{t=0}^{L-1}
            \psi_\lambda(X_{c,t},X_{c,t+1})+o_p(N^{-1/2}),
    \]
    where, for an origin state $x$ and its destination state $y$,
    \begin{equation}\label{eq:psi_lambda}
        \psi_\lambda(x,y)=\gamma^*(x)[\gamma(y)-\lambda\gamma(x)].
    \end{equation}
    \item[(iii)] $\mathbb{E}_\pi[\psi_\lambda(X_0,X_1)^2]<\infty$, where $(X_0,X_1)$ denotes a generic pair from the stationary one-step law.
\end{enumerate}
Then the eigenvalue $\hat\lambda$ near $\lambda$ satisfies
\begin{equation}\label{eq:v_lambda}
    \sqrt N(\hat\lambda-\lambda)\xrightarrow{d}\mathcal N(0,V_\lambda),
    \qquad
    V_\lambda=\mathbb E_\pi\!\left[
      \gamma^*(X_0)^2\operatorname{Var}(\gamma(X_1)\mid X_0)
    \right].
\end{equation}
\end{theorem}

\noindent\emph{Proof.}

\smallskip
\noindent\emph{Step 1. Reduce the eigenvalue error to an average over transitions.}
Put $E_N=\widehat T-T$. Since $\lambda$ is simple and isolated and $\|E_N\|$ tends to zero in probability, perturbation theory gives a nearby eigenvalue $\hat\lambda$ and a right eigenfunction $\hat\gamma$ that can be normalized by $\langle\gamma^*,\hat\gamma\rangle_\pi=1$. With this normalization, $\|\hat\gamma-\gamma\|_\pi=O_p(\|E_N\|)$, because the eigenvalue and its eigenprojection are holomorphic functions of the perturbation: the first-order term of the eigenprojection is given in \citet[Ch.~II, \S2.1, eq.~(2.14), p.~77]{Kato1995}, and the series for the eigenvalue and the eigenprojection converge for perturbations below a radius that depends only on $T$ and on the isolation of $\lambda$ \citep[Ch.~II, \S3.2, Theorem~3.2, p.~90]{Kato1995}. For a matrix, which is the case of our grid estimator, the first-order term of the eigenvalue series is given in \citet[Ch.~II, \S2.2, eq.~(2.33), p.~79, and Remark~2.2, eq.~(2.36), p.~81]{Kato1995}, and the bound on the remainder of the series in \citet[Ch.~II, \S3.1, eq.~(3.6), p.~89]{Kato1995}. For an isolated eigenvalue of finite multiplicity of an operator on $L^2(\pi)$, \citet[Ch.~VII, \S1.3, Theorems~1.7--1.8, pp.~368--370, and \S1.5, pp.~372--373]{Kato1995} reduces the problem to the finite-dimensional eigenspace, so the same expansions hold. Taking the inner product of $\widehat T\hat\gamma=\hat\lambda\hat\gamma$ with $\gamma^*$ and using $T^*\gamma^*=\lambda\gamma^*$ gives
\[
    \hat\lambda-\lambda
    =\langle\gamma^*,E_N\hat\gamma\rangle_\pi
    =\langle\gamma^*,E_N\gamma\rangle_\pi
       +\langle\gamma^*,E_N(\hat\gamma-\gamma)\rangle_\pi.
\]
The last term is $O_p(\|E_N\|^2)$ because it contains both the operator error and the eigenfunction error. By (i), it is $o_p(N^{-1/2})$. Substituting (ii) and multiplying by $\sqrt N$ therefore gives
\[
    \sqrt N(\hat\lambda-\lambda)
    =\frac{1}{\sqrt N}\sum_{c=1}^C\sum_{t=0}^{L-1}Z_{c,t}+o_p(1),
    \qquad Z_{c,t}=\psi_\lambda(X_{c,t},X_{c,t+1}).
\]

\smallskip
\noindent\emph{Step 2. Compute the variance within a history.}
Let $\mathcal F_{c,t}$ denote the information in unit $c$'s history through date $t$. By the Markov property and the eigenfunction equation,
\[
    \mathbb E[\gamma(X_{c,t+1})\mid\mathcal F_{c,t}]
    =(T\gamma)(X_{c,t})=\lambda\gamma(X_{c,t}).
\]
Thus the bracket in \eqref{eq:psi_lambda} has conditional mean zero, and multiplication by $\gamma^*(X_{c,t})$, which is known at date $t$, gives $\mathbb E[Z_{c,t}\mid\mathcal F_{c,t}]=0$. Its conditional second moment is
$\gamma^*(X_{c,t})^2\operatorname{Var}(\gamma(X_{c,t+1})\mid X_{c,t})$.
Averaging over the stationary law gives $V_\lambda$ in \eqref{eq:v_lambda}, which is finite by (iii). For $s<t$, the earlier term $Z_{c,s}$ is already known at date $t$, so
$\mathbb E[Z_{c,s}Z_{c,t}]=\mathbb E[Z_{c,s}\mathbb E(Z_{c,t}\mid\mathcal F_{c,t})]=0$.
Consequently the unit sum $U_c=\sum_{t=0}^{L-1}Z_{c,t}$ has mean zero and variance $L V_\lambda$.

\smallskip
\noindent\emph{Step 3. Apply the central limit theorem across units.}
The sums $U_1,\dots,U_C$ are independent and identically distributed because the histories are. With $L$ fixed, the classical central limit theorem gives
$C^{-1/2}\sum_{c=1}^C U_c\xrightarrow{d}\mathcal N(0,L V_\lambda)$.
Since $N=CL$, dividing this normalized sum by $\sqrt L$ gives the leading term in Step~1 with limit variance $V_\lambda$. Slutsky's theorem then gives \eqref{eq:v_lambda} after adding the $o_p(1)$ remainder. \hfill $\square$

The influence function parallels that in \citet[Theorem~3.2 and equation~(25)]{Christensen2017} for a sieve estimator of a principal eigenvalue. In our setting, the operator-norm rate and the bias condition implicit in (ii) are assumptions. Applying the theorem to the kernel-and-grid estimator would require a representation of the fitted matrix as an operator on $L^2(\pi)$ and control of smoothing, truncation, and discretization errors. The theorem concerns stationary consecutive one-step transitions. The application pools overlapping five-year or ten-year transitions with observed marginals, and its BCa intervals for $S_2$ are a separate empirical procedure.

\paragraph{Gaussian AR(1) variance benchmark.}
Table~\ref{tab:eff_se} evaluates \eqref{eq:v_lambda} for the first five nonconstant Hermite modes at $N=1000$. For example, at $\rho=0.9$ the value for the fifth mode is $0.847$, whereas the Monte Carlo RMSEs of the adaptive and standard kernel estimators for that mode are $0.058$ and $0.139$. The table evaluates a stationary first-order variance formula. The finite-sample RMSEs also depend on how the spectrum is estimated and on the bias of those estimators.

For the standard Gaussian kernel, in the idealized case in which its scale matrix equals the population covariance of a stationary Gaussian lag pair, convolution multiplies the covariance matrix by $1+h^2$. The population correlation is unchanged in that calculation. The bias observed on a grid also reflects finite-sample estimation, adaptive bandwidths where used, and truncation and discretization. In the TAR designs we use the simulations to assess precision. Formula~\eqref{eq:v_lambda} depends on both eigenfunctions and on the conditional variance, so the shape of the right switching eigenfunction alone does not determine it.

{\singlespacing
\begin{table}[H]
\centering
\small
\caption{Gaussian AR(1) benchmark standard errors $\sqrt{V_{k+1}/N}$ from \eqref{eq:v_lambda} for $\lambda_{k+1}=\rho^k$, with $N=1000$.}
\label{tab:eff_se}
\begin{tabular}{lccccc}
\toprule
& $k=1$ & $k=2$ & $k=3$ & $k=4$ & $k=5$\\
\midrule
$\rho=0.5$ & 0.027 & 0.049 & 0.088 & 0.159 & 0.291\\
$\rho=0.9$ & 0.014 & 0.040 & 0.111 & 0.306 & 0.847\\
$\rho=0.99$ & 0.004 & 0.014 & 0.042 & 0.127 & 0.379\\
\bottomrule
\end{tabular}
\end{table}
}

\subsection{Implications for the mobility indices}\label{app:asymp_indices}

\paragraph{Dominant-mode mobility.}
When the positive eigenvalue $\lambda_2$ is simple and strictly dominant in modulus among the non-unit eigenvalues, $\widehat S_2=1-\hat\lambda_2$ with probability tending to one under the assumptions of Theorem~\ref{thm:asymp_eig}. Its limit variance is therefore $V_{\lambda_2}$. The Monte Carlo coverage reported in the paper measures the performance of the intervals within the specified designs.

\paragraph{Direct displacement in short panels.}
For the density-free estimators the natural sampling unit is the whole history of a unit, not the single transition: transitions within a history may be dependent, and the origin and destination marginals may differ. Each estimator is a ratio of two averages, a mean displacement over the observed pairs and a mean displacement over independent combinations of origins and destinations (for the rank version, with ranks taken from the pooled empirical distribution). Both averages are smooth functions of the i.i.d.\ histories, so when the denominator is positive and the moments are finite their ratio is approximately normal as the number of histories grows, with a variance that reflects the sampling error of both averages, including that of the reference distribution. Resampling complete histories, as in the country block bootstrap of the application, reproduces this approximation.

\paragraph{Indices weighted by the fitted invariant distribution.}
For a finite irreducible transition matrix $P$ with stationary row vector $\pi_P$, let $\Pi_P=\mathbf{1}\pi_P$ and $Z=(I-P+\Pi_P)^{-1}$. For a small perturbation of $P$, the first-order change in the stationary distribution is $\pi_P(\widehat P-P)Z$ \citep{Schweitzer1968,ChoMeyer2001}. With a real positive $\lambda_2$ near one, the norm of $Z$ is at least $(1-\lambda_2)^{-1}$. This identifies a direction in which perturbations can be amplified. The sensitivity of each index also depends on the perturbation and on how that index weights the stationary distribution. In the application we treat the invariant-weighted displacement estimates as long-run diagnostics.

\FloatBarrier
\clearpage
\section{Mobility by cut-off: the curve \texorpdfstring{$M(c)$}{M(c)}}\label{app:threshold}

Subsection~\ref{sec:bartholomew} writes the absolute displacement index under stationarity as $\widetilde{B}_1=\int w(c)M(c)\,dc$, an average over all cut-offs $c$ of the two-class mobility $M(c)=1-\rho_c$. Here $\rho_c$ is the correlation between the indicators $\mathbf{1}\{X_t\le c\}$ and $\mathbf{1}\{X_{t+1}\le c\}$, and the weights $w(c)$ are proportional to $F_\pi(c)[1-F_\pi(c)]$. The observed-marginal index has the same form, $\widetilde{B}_1^{(m)}=\int w_t(c)M_t(c)\,dc$. The curve therefore shows which cut-offs of the distribution units cross often, and which they rarely cross. We first study its shape and its estimation in simulated panels (Subsection~\ref{app:threshold_mc}), and then use it to locate the decline in the mobility of GDP per worker, with five-year (Subsection~\ref{app:threshold_five}) and ten-year transitions (Subsection~\ref{app:threshold_ten}).

\subsection{Monte Carlo evidence}\label{app:threshold_mc}

\begin{figure}[H]
  \centering
  \includegraphics[width=0.85\linewidth]{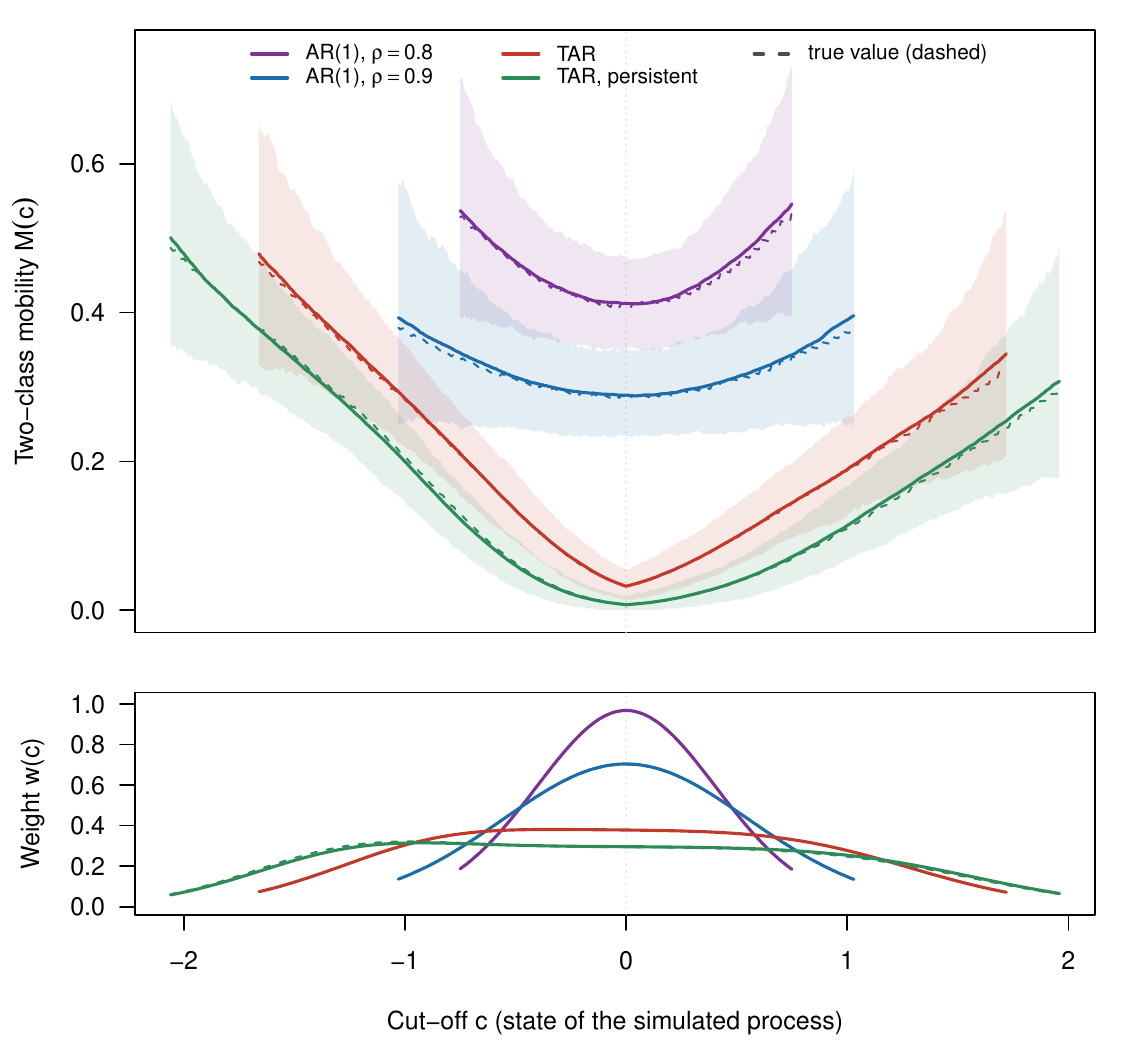}
  \caption{Threshold decomposition of $\widetilde{B}_1$ in simulated panels ($C = 100$ countries, $10$ transitions), estimated from crossing frequencies as described in Subsection~\ref{app:threshold_mc}. Upper panel: two-class mobility $M(c)$; Monte Carlo mean of $\widehat{M}(c)$ over 1,000 simulated panels (solid), band between the 2.5th and 97.5th percentiles of $\widehat{M}(c)$ across panels (shaded), and true $M(c) = 1 - \rho_c$ (dashed). Lower panel: Monte Carlo mean of $\hat w(c)$ (solid) and true weights $w(c)$ (dashed). Designs: AR(1) with $\rho = 0.8$ and $\rho = 0.9$, baseline TAR, and persistent TAR of Subsection~\ref{sec:mc}. Cut-offs between the 5th and 95th percentiles of the stationary distribution $\pi$; the dotted line marks the TAR threshold $\theta = 0$, which is also the mean of the AR(1).}\label{fig:mc_threshold}
\end{figure}

We use simulated panels to examine the shape and sampling variability of the two-class mobility curve $M(c)$ in \eqref{eq:b1_threshold}. For a cut-off $c$, the estimator divides the share of transition pairs that cross $c$ by the share expected under independence of origins and destinations, $\widehat{F}_X(c)[1-\widehat{F}_Y(c)] + \widehat{F}_Y(c)[1-\widehat{F}_X(c)]$; the weights $\hat w(c)$ are this independence share normalized to integrate to one, so that $\int \hat w(c) \widehat{M}(c)\,dc$ reproduces the density-free estimator \eqref{eq:b1_df}. We simulate 1,000 panels of $C = 100$ countries and $10$ transitions for the AR(1) with $\rho = 0.8$ and $\rho = 0.9$, the baseline TAR, and the persistent TAR, compute $\widehat{M}(c)$ and $\hat w(c)$ in each panel, and compare their Monte Carlo distribution with the true curves $M(c) = 1 - \rho_c$ and $w(c)$, obtained from a 2,000-cell discretization of the exact transition law. Figure~\ref{fig:mc_threshold} reports, for each design, the Monte Carlo mean of $\widehat{M}(c)$, the band between the 2.5th and 97.5th percentiles of the estimates across panels, and the true curve.

As shown in Subsection~\ref{sec:bartholomew}, under stationarity $M(c)$ is the two-class Shorrocks index. It measures mobility between the classes $\{X\le c\}$ and $\{X>c\}$ across the entire state space. Three patterns emerge.

First, in the Gaussian AR(1) $M(c)$ is smallest at the equilibrium, which is also the median, and rises symmetrically as the cut-off moves away from it: from $0.41$ at the median to about $0.53$ at the 5th and 95th percentiles of $\pi$ when $\rho = 0.8$, and from $0.29$ to $0.38$ when $\rho = 0.9$. Persistence shifts the whole curve, while its slope in terms of quantiles is similar for the two values of $\rho$. The rise in the tails is driven by the small tail class: at the 5th percentile, the probability of leaving the class below the cut-off in one period is $0.50$ ($\rho = 0.8$) and $0.36$ ($\rho = 0.9$), because mean reversion pulls its members back towards the equilibrium, whereas the large class above the cut-off is left with probability below $0.03$. A higher $M(c)$ in the tails is therefore a generic feature of mean-reverting processes, and not, by itself, evidence that the poorest or the richest units are unusually mobile. The U shape is mild but detectable in a single panel: the difference between the average of $\widehat{M}(c)$ at the 5th and 95th percentiles of $\pi$ and $\widehat{M}(c)$ at the median is on average $0.13$ ($\rho = 0.8$) and $0.11$ ($\rho = 0.9$) across panels, with a Monte Carlo standard deviation of $0.06$, and it is non-positive in only $2$\% and $4$\% of the panels.

Second, the minimum of $M(c)$ is not at an equilibrium in general, but at the cut-off whose partition is most persistent, that is, the one best aligned with the slowest mode $\gamma_2$ of Subsection~\ref{sec:examples}. In the AR(1) $\gamma_2$ is linear and the most persistent partition is at the mean. In the TAR $\gamma_2$ is close to a step at the threshold, and $M(c)$ has a deep trough at $\theta = 0$, between the two equilibria $\mu_1 = -1$ and $\mu_2 = 1$: the true $M(c)$ is $0.03$ at $\theta$ in the baseline TAR and $0.007$ in the persistent TAR, which stays below $0.05$ for cut-offs between about $-0.4$ and $0.6$. At each equilibrium the TAR behaves like its local AR(1): at $c \approx \mu_1$ the probability of leaving the class below $c$ is $0.21$, close to the $0.20$ of an AR(1) with $\rho = 0.8$ at its mean, and at $c \approx \mu_2$ the probability of leaving the class above $c$ is $0.14$, as in an AR(1) with $\rho = 0.9$. Compared with the flat U of the AR(1), the TAR curve is V-shaped, almost linear on each side of $\theta$, much steeper, and close to zero at the threshold: the same tails-minus-centre difference is on average $0.33$ (baseline) and $0.21$ (persistent), and is never non-positive across panels, with the minimum below $0.05$ instead of $0.29$--$0.41$. Since $M(c) = 1 - \rho_c$, the same contrast holds for the correlation $\rho_c$ of the class indicators, which is uniformly moderate in the AR(1) and close to one at the threshold in the TAR. The curve thus locates the barrier that separates the clubs, which is the information summarized by $S_2$, while $\widetilde{B}_1$ averages it with the more mobile within-basin cut-offs.

Third, the estimator is reliable at the sample size of the Penn World Table. The Monte Carlo mean of $\widehat{M}(c)$ is practically indistinguishable from the true curve in all four designs: the bias is at most $0.013$ at the nine deciles of $\pi$ and about $0.02$ only at the 5th and 95th percentiles of $\pi$, where few transition pairs cross the cut-off. The root mean squared error of $\widehat{M}(c)$ is $0.02$--$0.05$ in the body of the distribution and $0.05$--$0.07$ at the extreme deciles, so the sampling dispersion of a single panel, rather than bias, is the relevant source of error. Moreover, since neighbouring cut-offs share most crossings, the errors are strongly correlated across $c$: in a single panel the whole estimated curve tends to lie above or below the true one over a wide range of cut-offs, and level differences between two estimated curves are less informative than their shapes. The 95\% pointwise country-bootstrap bands for the unsmoothed estimates (1,000 draws) account for this dispersion: over $100$ independent panels per design, they cover the true $M(c)$ at the nine deciles of $\pi$ in $86$\%--$98$\% of the panels (average $94$\%). The integral of the estimated decomposition recovers $\widetilde{B}_1$ (Monte Carlo means $0.450$, $0.318$, $0.176$, and $0.151$ against true values $0.447$, $0.316$, $0.175$, and $0.152$).

\subsection{Application to GDP per worker: five-year transitions}\label{app:threshold_five}

The threshold representation \eqref{eq:b1_threshold_m} allows us to pinpoint where along the income distribution the decline in $\widetilde{B}_1^{(m)}$ occurred. For any cut-off $c$ of relative GDP per worker, define the two-class mobility ratio
\begin{equation}\label{eq:app_Mc}
    M_t(c) = \frac{\Pr(X_t \le c < X_{t+5}) + \Pr(X_{t+5} \le c < X_t)}{F_t(c)[1 - F_{t+5}(c)] + F_{t+5}(c)[1 - F_t(c)]},
\end{equation}
which equals the observed five-year crossing frequency across $c$ divided by the crossing frequency under independence. Under stationarity this ratio equals $M(c)$ in \eqref{eq:b1_threshold}, the Shorrocks index of the associated two-class matrix. Then $\widetilde{B}_1^{(m)} = \int w_t(c) M_t(c)\,dc$, with weights $w_t(c)$ proportional to the denominator of \eqref{eq:app_Mc}.

\begin{figure}[H]
  \centering
  \includegraphics[width=0.85\linewidth]{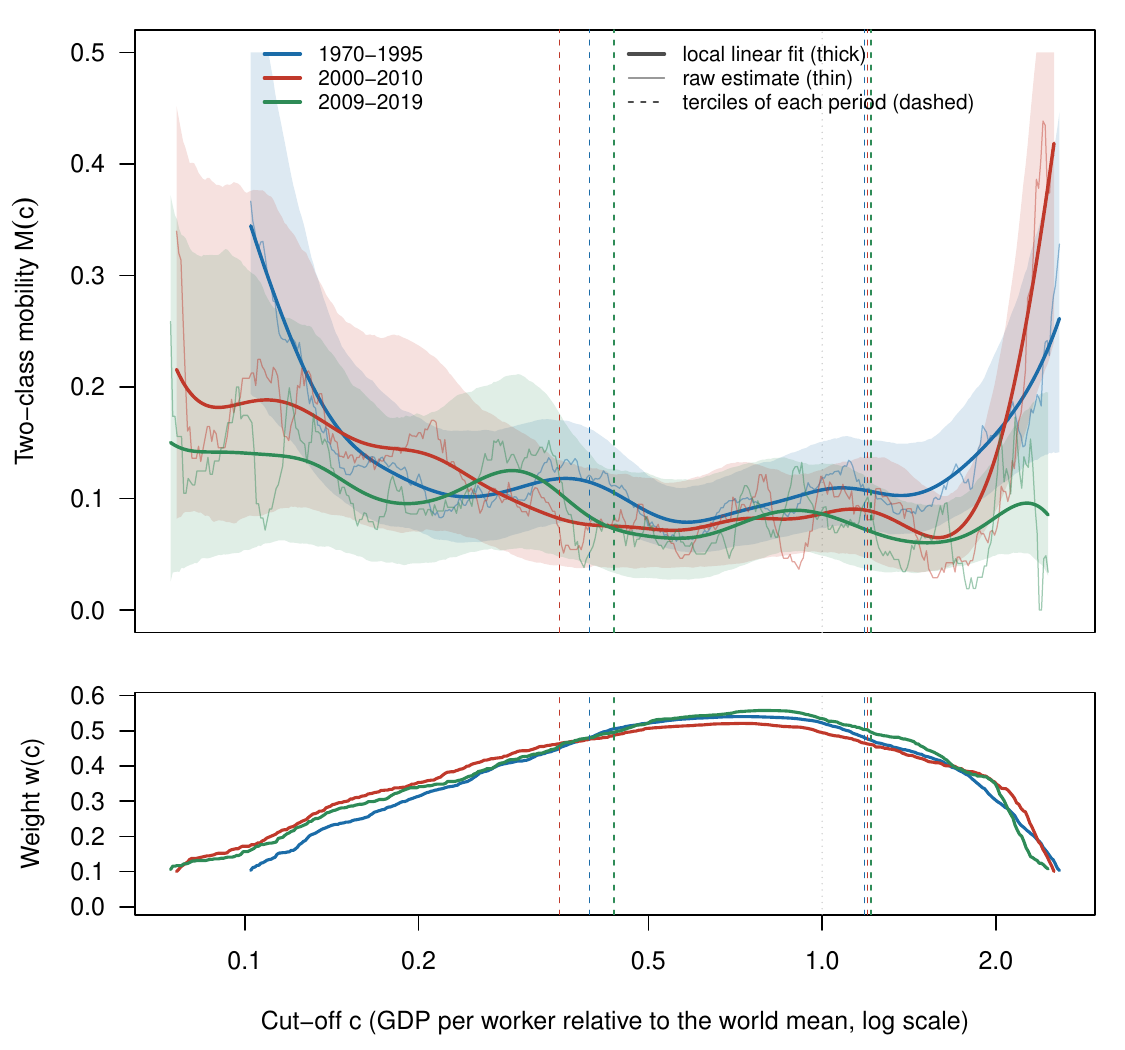}
  \caption{Threshold decomposition of $\widetilde{B}_1^{(m)}$, all countries, five-year transitions. Upper panel: two-class mobility $M_t(c)$, the observed frequency of crossings of the cut-off $c$ divided by the frequency under independence; raw estimate (thin), local linear fit in $\log c$ (thick; Gaussian kernel, bandwidth $0.15$), and 95\% pointwise country-bootstrap bands for the fit (1,000 draws). Lower panel: weights $w_t(c)$, so that $\widetilde{B}_1^{(m)}=\int w_t(c)M_t(c)\,dc$. Cut-offs between the 5th and 95th percentiles of relative GDP per worker in each period; log scale; the dotted line marks the world mean and the dashed lines the terciles of each period.}\label{fig:threshold_decomp}
\end{figure}

Figure~\ref{fig:threshold_decomp} plots $M_t(c)$ and $w_t(c)$ estimated from crossing frequencies as in Subsection~\ref{app:threshold_mc}, across cut-offs between the 5th and 95th percentiles of each period. The raw estimate $\widehat{M}_t(c)$ is a ratio of empirical distribution functions and therefore jumps whenever the cut-off passes an observation; since overlapping transitions of the same country cross a given cut-off together, the jumps come in clusters and the raw curve looks noisy even between nearby cut-offs. We therefore overlay a local linear fit of $\widehat{M}_t(c)$ in $\log c$ (Gaussian kernel, bandwidth $0.15$ in log units, common to all periods and horizons) and report 95\% pointwise country-bootstrap bands for the fitted curve, applying the same fit to each of the 1,000 bootstrap draws. Halving or doubling the bandwidth changes the fitted five-year curves by at most $0.04$ in 1970--1995 and 2009--2019, and by at most $0.07$ below twice the world mean in 2000--2010; the largest change ($0.11$) is in the height of the 2000--2010 rise above twice the world mean, which a wider bandwidth flattens. Two features stand out. First, $M_t(c)$ is low (mostly below $0.15$) throughout the main body of the distribution ($0.2 \le c \le 1.5$), where the weights $w_t(c)$ are concentrated, and rises only in the sparsely populated tails. As the simulations of Subsection~\ref{app:threshold_mc} show, this rise in the tails is a generic feature of mean-reverting processes, including the Gaussian AR(1), whereas a trough of $M(c)$ marks a barrier between clubs. Second, the decline in $\widetilde{B}_1^{(m)}$ from $0.123$ in 1970--1995 to $0.083$ in 2009--2019 originates almost entirely \emph{above the world mean} ($c > 1$): splitting the integral at $c = 1$, the contribution of cut-offs above the world mean drops nearly in half, from $0.080$ to $0.044$ (with the weighted average of $M_t(c)$ above $c = 1$ falling from $0.140$ to $0.078$), whereas the contribution below the world mean is virtually unchanged ($0.043$ vs.\ $0.039$). By 2009--2019, five-year crossings of thresholds between $1.2$ and $2.0$ times the world mean---separating rich from very rich economies---had become rare. The same pattern holds for ten-year transitions (Subsection~\ref{app:threshold_ten}, Figure~\ref{fig:threshold_decomp_10}): the contribution above the world mean halves from $0.121$ to $0.062$, while that below the world mean falls only from $0.069$ to $0.057$.

Splitting the cut-offs at the terciles of each period (dashed lines in Figure~\ref{fig:threshold_decomp}) shows where poor and middle-income countries stand. Cut-offs in the bottom tercile (below about $0.4$ times the world mean) contribute $0.013$, $0.013$, and $0.015$ to $\widetilde{B}_1^{(m)}$ in the three periods, with a weighted average of $M_t(c)$ of $0.13$, $0.13$, and $0.11$: mobility across the thresholds that separate the poorest economies from the rest has not changed. Cut-offs in the middle tercile (between about $0.4$ and $1.2$ times the world mean) contribute $0.040$, $0.035$, and $0.033$ (average $M_t(c)$ of $0.098$, $0.081$, and $0.080$), a moderate decline between 1970--1995 and 2000--2010. Cut-offs in the top tercile account for most of the fall, from $0.069$ to $0.060$ and $0.035$ (average $M_t(c)$ from $0.143$ to $0.124$ and $0.077$).

Table~\ref{tab:paired_thresholds} tests these changes with the paired country bootstrap of Tables~\ref{tab:paired_all_five} and~\ref{tab:paired_tenyear}, using the same country draws for each horizon. The fall in the contribution of cut-offs above the world mean is significant at the 1\% level both between 2000--2010 and 2009--2019 and over the whole span from 1970--1995 to 2009--2019, at both horizons, and the same holds for the top tercile of cut-offs. No change in the contribution of cut-offs below the world mean, or in the bottom and middle terciles, is significant at the 10\% level: the moderate decline in the middle tercile between 1970--1995 and 2000--2010 ($p = 0.215$) is within sampling error. The decline of $\widetilde{B}_1^{(m)}$ is therefore a decline in mobility among the richer economies, concentrated after 2000--2010.

{\singlespacing
\begin{table}[H]
\centering
\small
\caption{Paired country-bootstrap tests of changes in the threshold contributions to $\widetilde{B}_1^{(m)}$}\label{tab:paired_thresholds}
\begin{tabular}{@{}lccc@{}}
\toprule
Cut-offs & \shortstack{1970--1995\\vs. 2000--2010} & \shortstack{2000--2010\\vs. 2009--2019} & \shortstack{1970--1995\\vs. 2009--2019} \\
\midrule
\multicolumn{4}{@{}l}{\emph{All countries, five-year transitions}} \\
Cut-offs below the world mean & $0.0051$ (0.361) & $-0.0017$ (0.818) & $0.0035$ (0.741) \\
Cut-offs above the world mean & $0.0111$ (0.184) & $0.0256^{***}$ (0.001) & $0.0367^{***}$ ($<0.001$) \\
Bottom tercile of cut-offs & $0.0009$ (0.672) & $-0.0022$ (0.533) & $-0.0014$ (0.731) \\
Middle tercile of cut-offs & $0.0060$ (0.215) & $0.0011$ (0.889) & $0.0071$ (0.394) \\
Top tercile of cut-offs & $0.0094$ (0.270) & $0.0251^{***}$ ($<0.001$) & $0.0345^{***}$ ($<0.001$) \\
\midrule
\multicolumn{4}{@{}l}{\emph{All countries, ten-year transitions}} \\
Cut-offs below the world mean & $0.0075$ (0.438) & $0.0045$ (0.711) & $0.0120$ (0.402) \\
Cut-offs above the world mean & $0.0145$ (0.385) & $0.0448^{***}$ (0.003) & $0.0594^{***}$ (0.001) \\
Bottom tercile of cut-offs & $-0.0006$ (0.859) & $0.0019$ (0.747) & $0.0012$ (0.826) \\
Middle tercile of cut-offs & $0.0095$ (0.347) & $0.0046$ (0.680) & $0.0141$ (0.267) \\
Top tercile of cut-offs & $0.0131$ (0.395) & $0.0429^{***}$ (0.002) & $0.0560^{***}$ (0.001) \\
\bottomrule
\end{tabular}
\par\smallskip
\begin{minipage}{0.96\linewidth}\footnotesize
Entries are $D$, the contribution to $\widetilde{B}_1^{(m)} = \int w_t(c) M_t(c)\,dc$ of the cut-offs in the stated range in the first period minus that in the second, with the paired bootstrap $p$-value in parentheses ($^{*}$, $^{**}$, $^{***}$: $p \le 0.10$, $0.05$, $0.01$). Contributions are computed exactly from the transition pairs (density-free), so that the contributions below and above the world mean, and those of the three terciles, add up to $\widetilde{B}_1^{(m)}$. Terciles are those of the pooled observations of each period and are recomputed in each bootstrap replication. The 1,000 replications use the full-sample country draws of Tables~\ref{tab:paired_all_five} and~\ref{tab:paired_tenyear} at the corresponding horizons. The $p$-values use the procedure in Table~\ref{tab:paired_all_five}.
\end{minipage}
\end{table}
}

\subsection{Application to GDP per worker: ten-year transitions}\label{app:threshold_ten}

\begin{figure}[H]
  \centering
  \includegraphics[width=0.85\linewidth]{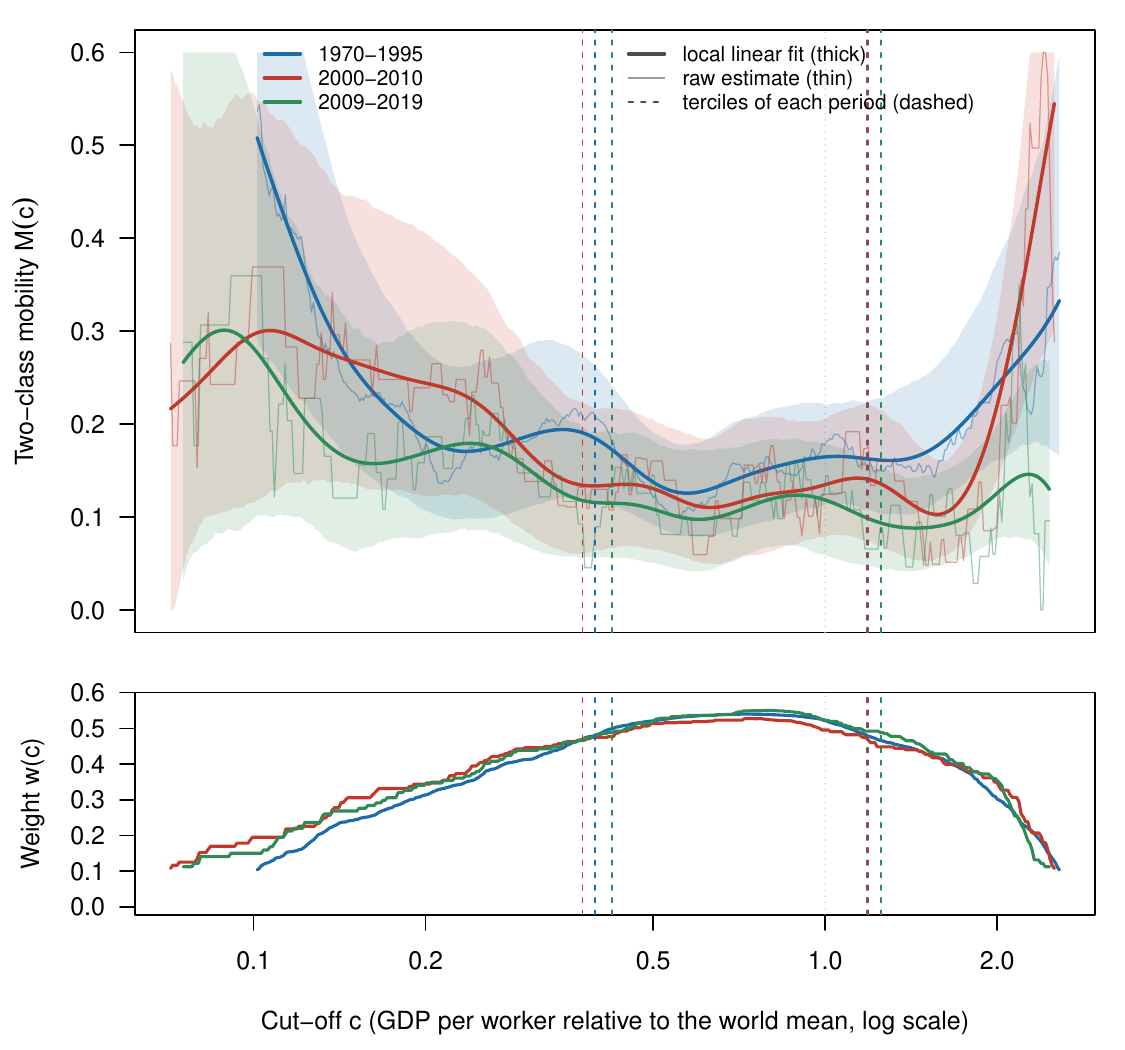}
  \caption{Threshold decomposition of $\widetilde{B}_1^{(m)}$, all countries, ten-year transitions. Upper panel: two-class mobility $M_t(c)$; raw estimate (thin), local linear fit in $\log c$ (thick; Gaussian kernel, bandwidth $0.15$), and 95\% pointwise country-bootstrap bands for the fit (1,000 draws). Lower panel: weights $w_t(c)$. Cut-offs between the 5th and 95th percentiles of relative GDP per worker in each period; log scale; the dotted line marks the world mean and the dashed lines the terciles of each period.}\label{fig:threshold_decomp_10}
\end{figure}

Figure~\ref{fig:threshold_decomp_10} repeats the threshold decomposition of Figure~\ref{fig:threshold_decomp} for ten-year transitions, with the same estimator, local linear fit, and bootstrap. Two-class mobility is higher at the longer horizon throughout, but its shape and its evolution across periods mirror the five-year results: $M_t(c)$ is lowest in the body of the distribution and the decline of $\widetilde{B}_1^{(m)}$ (from $0.190$ to $0.119$) comes mostly from cut-offs above the world mean, whose contribution falls from $0.121$ to $0.062$ (the weighted average of $M_t(c)$ above $c = 1$ from $0.211$ to $0.110$), against $0.069$ to $0.057$ below it; by terciles of cut-offs, the contribution of the top tercile falls from $0.105$ to $0.049$, that of the middle tercile from $0.063$ to $0.049$, and that of the bottom tercile stays at about $0.02$. With a single ten-year transition per country in 2000--2010 and 2009--2019, the raw curves rest on $102$ pairs and the bands are correspondingly wider.

\FloatBarrier
\clearpage
\section{Ten-year transition results}\label{app:tenyear}

\begin{figure}[H]
  \centering
  \includegraphics[width=\linewidth]{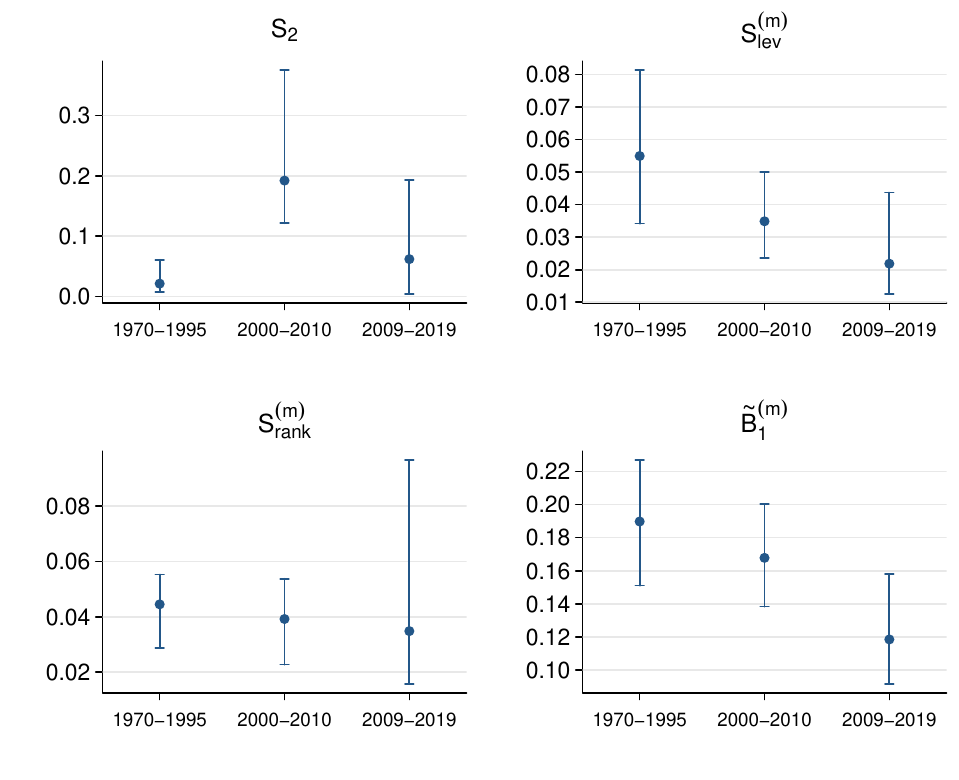}
  \caption{Ten-year mobility estimates for the 102 countries. Points and bars reproduce the estimates and 95\% country-bootstrap BCa intervals in the upper panel of Table~\ref{tab:app_tenyear}: adaptive Gaussian kernel for $S_2$, density-free estimators for the displacement indices. Panels have measure-specific scales.}\label{fig:app_tenyear}
\end{figure}

We repeat the full-sample analysis of Section~\ref{sec:app_results} using ten-year transitions. Within the three homogeneous subperiods, there are $16$ overlapping ten-year transitions per country in 1970--1995 and a single ten-year transition per country in each of 2000--2010 and 2009--2019. Table~\ref{tab:app_tenyear} and Figure~\ref{fig:app_tenyear} report the estimates using the same density-based (adaptive Gaussian kernel, $400 \times 400$ grid) and density-free estimators and 95\% country-bootstrap BCa intervals as in Section~\ref{sec:app_results}.

{\emergencystretch=2em
The qualitative pattern mirrors the five-year results. The point estimate of $S_2$ again peaks sharply in 2000--2010 ($0.1922$, $[0.1217,\allowbreak 0.3752]$) relative to 1970--1995\allowbreak{} ($0.0215$, $[0.0080,\allowbreak 0.0609]$) and 2009--2019 ($0.0620$, $[0.0044,\allowbreak 0.1936]$). Although the individual 95\% intervals for 2000--2010 and 2009--2019 overlap at the ten-year horizon, Table~\ref{tab:paired_tenyear} shows that the rise from 1970--1995 to 2000--2010 is significant at the 5\% level ($p = 0.049$) and the subsequent fall to 2009--2019 is significant at the 10\% level ($p = 0.090$), while in the high-income tercile both changes are significant at the 5\% level ($p = 0.023$ and $p = 0.036$). By contrast, the observed-marginal displacement indices again show no peak in 2000--2010: $S_{\mathrm{rank}}^{(m)}$ is flat across periods, while $S_{\mathrm{lev}}^{(m)}$ and $\widetilde{B}_1^{(m)}$ decline steadily (with density-free and density-based estimates agreeing closely in Table~\ref{tab:app_tenyear}).\par}

These ten-year estimates should be interpreted with two caveats in mind:
\begin{enumerate}
    \item \emph{Small effective sample size in the later subperiods.} In 2000--2010 and 2009--2019 each country contributes only a single ten-year transition, so the bivariate transition density is estimated from just $102$ pairs (compared with $2{,}142$ pairs in 1970--1995 at the five-year horizon). This accounts for the noticeably wider confidence intervals in the last two columns of Table~\ref{tab:app_tenyear}.
    \item \emph{Informal Chapman--Kolmogorov check.} Under a time-homogeneous Markov law within each subperiod, the ten-year operator equals the square of the five-year operator ($T_{10} = T_5^2$), so its dominant non-unit eigenvalue satisfies $\lambda_2^{(10)} = (\lambda_2^{(5)})^2$, implying $S_2^{(10)} = 1 - (1 - S_2^{(5)})^2$. Plugging the five-year point estimates from Table~\ref{tab:app_all} into this identity yields predicted ten-year values of $0.0120$, $0.2033$, and $0.0130$ across the three periods, compared with the direct ten-year estimates of $0.0215$, $0.1922$, and $0.0620$ in Table~\ref{tab:app_tenyear}. Every prediction falls inside its corresponding 95\% confidence interval, with the largest gap occurring in 2009--2019 where sampling uncertainty is highest. Because this comparison treats the five-year prediction as fixed rather than jointly bootstrapping $S_2^{(10)} - [1 - (1 - S_2^{(5)})^2]$, it is a descriptive check rather than a formal test; read descriptively, it gives no indication against the Markov assumption, in line with \citet{FiaschiJohnsonHomogeneity}, though power is limited with $102$ pairs in the last two subperiods.
\end{enumerate}

{\singlespacing
\begin{table}[H]
\centering
\small
\caption{Ten-year mobility estimates for all countries}\label{tab:app_tenyear}
\begin{tabular}{@{}lccc@{}}
\toprule
Index & 1970--1995 & 2000--2010 & 2009--2019 \\
\midrule
$S_2$ & 0.0215 [0.0080, 0.0609] & 0.1922 [0.1217, 0.3752] & 0.0620 [0.0044, 0.1936] \\
$S_{\mathrm{lev}}^{(m)}$ & 0.0550 [0.0342, 0.0814] & 0.0349 [0.0236, 0.0500] & 0.0219 [0.0126, 0.0437] \\
$S_{\mathrm{rank}}^{(m)}$ & 0.0445 [0.0287, 0.0553] & 0.0392 [0.0227, 0.0537] & 0.0348 [0.0158, 0.0966] \\
$\widetilde B_1^{(m)}$ & 0.1898 [0.1510, 0.2269] & 0.1678 [0.1383, 0.2004] & 0.1185 [0.0915, 0.1582] \\
\midrule
\multicolumn{4}{@{}l}{\emph{Robustness: density-based (adaptive Gaussian kernel) estimates}} \\
$S_{\mathrm{lev}}^{(m)}$ & 0.0550 [0.0342, 0.0814] & 0.0349 [0.0239, 0.0502] & 0.0219 [0.0126, 0.0437] \\
$S_{\mathrm{rank}}^{(m)}$ & 0.0438 [0.0285, 0.0557] & 0.0416 [0.0262, 0.0584] & 0.0299 [0.0148, 0.0896] \\
$\widetilde B_1^{(m)}$ & 0.1899 [0.1511, 0.2267] & 0.1675 [0.1381, 0.2009] & 0.1187 [0.0911, 0.1594] \\
\bottomrule
\end{tabular}
\par\smallskip
\begin{minipage}{0.96\linewidth}\footnotesize
Entries are point estimates and 95\% country-bootstrap BCa intervals.
$S_2$ and the middle panel use the adaptive Gaussian kernel. The observed-marginal displacement indices in the upper panel (superscript $(m)$) are the density-free estimators of Section~\ref{sec:est_df}, computed directly from the observed transition pairs with no kernel, bandwidth or grid; the rank index uses the empirical distribution function of origins and destinations pooled. The middle panel reports, as a robustness check, the adaptive-kernel estimates of the same indices, which weight transitions by the estimated origin marginal and also use it as the rank reference.
\end{minipage}
\end{table}
}

{\singlespacing
\begin{table}[H]
\centering
\footnotesize
\caption{Paired country-bootstrap tests of ten-year mobility differences across periods}\label{tab:paired_tenyear}
\begin{tabular}{@{}llccc@{}}
\toprule
Index & Comparison & $D$ & 90\% bootstrap interval & $p$-value \\
\midrule
\multicolumn{5}{@{}l}{\emph{All countries, ten-year transitions}} \\
$S_2$ & 1970--1995 vs 2000--2010 & $-0.1707^{**}$ & [-0.3006, -0.0409] & 0.049 \\
 & 2000--2010 vs 2009--2019 & $0.1302^{*}$ & [0.0044, 0.2559] & 0.090 \\
 & 1970--1995 vs 2009--2019 & -0.0406 & [-0.1035, 0.0223] & 0.448 \\
$S_{\mathrm{lev}}^{(m)}$ & 1970--1995 vs 2000--2010 & $0.0201^{*}$ & [0.0017, 0.0385] & 0.068 \\
 & 2000--2010 vs 2009--2019 & 0.0130 & [-0.0001, 0.0262] & 0.104 \\
 & 1970--1995 vs 2009--2019 & $0.0331^{***}$ & [0.0120, 0.0542] & 0.007 \\
$S_{\mathrm{rank}}^{(m)}$ & 1970--1995 vs 2000--2010 & 0.0053 & [-0.0083, 0.0189] & 0.524 \\
 & 2000--2010 vs 2009--2019 & 0.0044 & [-0.0257, 0.0344] & 0.797 \\
 & 1970--1995 vs 2009--2019 & 0.0097 & [-0.0208, 0.0401] & 0.609 \\
$\widetilde B_1^{(m)}$ & 1970--1995 vs 2000--2010 & 0.0220 & [-0.0095, 0.0535] & 0.266 \\
 & 2000--2010 vs 2009--2019 & $0.0494^{***}$ & [0.0211, 0.0776] & 0.002 \\
 & 1970--1995 vs 2009--2019 & $0.0714^{***}$ & [0.0360, 0.1067] & 0.001 \\
\midrule
\multicolumn{5}{@{}l}{\emph{High-income tercile, ten-year transitions}} \\
$S_2$ & 1970--1995 vs 2000--2010 & $-0.3092^{**}$ & [-0.5008, -0.1177] & 0.023 \\
 & 2000--2010 vs 2009--2019 & $0.2955^{**}$ & [0.0647, 0.5263] & 0.036 \\
 & 1970--1995 vs 2009--2019 & -0.0137 & [-0.1437, 0.1163] & 0.903 \\
$S_{\mathrm{lev}}^{(m)}$ & 1970--1995 vs 2000--2010 & 0.0754 & [-0.0232, 0.1741] & 0.201 \\
 & 2000--2010 vs 2009--2019 & 0.0587 & [-0.0029, 0.1202] & 0.120 \\
 & 1970--1995 vs 2009--2019 & $0.1341^{**}$ & [0.0278, 0.2404] & 0.047 \\
$S_{\mathrm{rank}}^{(m)}$ & 1970--1995 vs 2000--2010 & 0.0343 & [-0.1018, 0.1704] & 0.666 \\
 & 2000--2010 vs 2009--2019 & $0.1097^{*}$ & [0.0131, 0.2062] & 0.064 \\
 & 1970--1995 vs 2009--2019 & $0.1439^{**}$ & [0.0292, 0.2587] & 0.045 \\
$\widetilde B_1^{(m)}$ & 1970--1995 vs 2000--2010 & 0.0168 & [-0.0703, 0.1039] & 0.723 \\
 & 2000--2010 vs 2009--2019 & $0.1345^{**}$ & [0.0480, 0.2210] & 0.013 \\
 & 1970--1995 vs 2009--2019 & $0.1513^{**}$ & [0.0595, 0.2432] & 0.011 \\
\bottomrule
\end{tabular}
\par\smallskip
\begin{minipage}{0.96\linewidth}\footnotesize
The high-income tercile comprises the 34 countries in the top tercile of relative GDP per worker in 1970. The estimators, paired country-bootstrap procedure, and significance notation are as in Table~\ref{tab:paired_all_five}. Ten-year estimates for all countries are reported in Table~\ref{tab:app_tenyear}.
\end{minipage}
\end{table}
}

\FloatBarrier

\clearpage
\section{Mobility axioms and monotonicity}\label{app:axioms}

This appendix extends to continuous-state Markov transition operators the axioms that \citet{Shorrocks1978} and \citet{GewekeMarshallZarkin1986} proposed for finite-state transition matrices. Subsection~\ref{app:axioms_plain} reformulates the axioms, monotonicity in particular; Subsection~\ref{app:axioms_results} establishes which of them each index satisfies; and Subsection~\ref{app:axioms_paths} studies the weaker requirement that an index respond correctly when a given process is moved towards independence or towards immobility. Everything concerns the stationary, $\pi$-weighted indices.

Several arguments use kernels on $[0,1]$ with uniform $\pi$, built from the three functions
\[
\begin{aligned}
    \varphi(u) &= 1 \text{ for } u\ge \tfrac12, \quad \varphi(u)=-1 \text{ for } u<\tfrac12,\\
    \chi(u) &= 1 \text{ for } |u-\tfrac12|\ge\tfrac14, \quad \chi(u)=-1 \text{ for } |u-\tfrac12|<\tfrac14,\\
    e(u) &= \sqrt2 \text{ for } \tfrac14\le u<\tfrac12, \quad e(u)=-\sqrt2 \text{ for } \tfrac12\le u\le\tfrac34, \quad e(u)=0 \text{ otherwise}.
\end{aligned}
\]
Each has mean zero and unit norm in $L^2([0,1])$, and $\varphi$ and $\chi$ are orthogonal. For two such functions, $f_1\otimes f_2$ denotes the operator with density $f_1(x)f_2(y)$, so that $\Pi+c\,f_1\otimes f_2$ has transition density $1+c\,f_1(x)f_2(y)$. It is a Markov kernel with uniform invariant distribution whenever this density is non-negative.

\subsection{The axioms in continuous state space}\label{app:axioms_plain}

For an $n \times n$ transition matrix $P$, \citet{Shorrocks1978} proposed the following properties for a mobility index $M(P)$:
\begin{itemize}
    \item \textbf{(N) Normalization:} $0 \le M(P) \le 1$.
    \item \textbf{(I) Immobility:} $M(I) = 0$, where $I$ is the identity matrix.
    \item \textbf{(PM) Perfect mobility:} $M(P) = 1$ whenever every row of $P$ equals the same probability vector (independence between $X_t$ and $X_{t+1}$).
    \item \textbf{(SI), (SPM) Strong versions:} $M(P) = 0$ \emph{only} at $P = I$, and $M(P) = 1$ \emph{only} under independence.
    \item \textbf{(M) Monotonicity:} if $p_{ij} \ge p'_{ij}$ for all $i \ne j$ with at least one strict inequality, then $M(P) > M(P')$.
    \item \textbf{(PC) Period consistency:} $M(P) \ge M(P') \implies M(P^k) \ge M(P'^k)$ for all $k \ge 1$.
    \item \textbf{(PI) Period invariance:} the index (or an implied rate) is invariant to the length of the observation period.
    \item \textbf{(Inv) Invariance:} stability under transformations of the state variable.
\end{itemize}
As \citet{Shorrocks1978} showed, (N), (PM), and strict (M) are mutually incompatible on the full space of stochastic matrices (with two states, the matrix that exchanges the two classes has larger off-diagonal entries than the independence matrix with entries $1/2$, so its index would have to exceed one); the conflict disappears on matrices with a quasi-maximal diagonal. \citet{GewekeMarshallZarkin1986} separated \emph{persistence} criteria (I, SI, M), which concern movement, from \emph{convergence} criteria (PM, SPM), which concern predictability, and from \emph{temporal aggregation} criteria (PC, PI).

\paragraph{Why literal monotonicity breaks down.}
Shorrocks' (M) compares probabilities of staying on the diagonal. When transitions admit a density $g(y \mid x)$, the diagonal has measure zero: $\Pr(X_{t+1} = X_t) = 0$ for every kernel, however persistent. The literal continuous-state counterpart of (M) is the Peskun--Tierney order \citep[$P(x, A \setminus \{x\}) \ge P'(x, A \setminus \{x\})$ for all $x$ and measurable $A$;][]{Peskun1973,Tierney1998}, which collapses to equality $P = P'$ whenever neither kernel has an atom at $x$. A meaningful continuous-state version of (M) must therefore replace diagonal mass by a persistence order on transition operators. We consider two.

\paragraph{First order (Loewner): every observable is more autocorrelated.}
We say that $T$ is \emph{more persistent than $T'$ in the covariance (Loewner) order}, written $T \succeq_L T'$, if
\begin{equation}\label{eq:loewner_order}
    \operatorname{Cov}_T\big(f(X_t), f(X_{t+1})\big) \ge \operatorname{Cov}_{T'}\big(f(X_t), f(X_{t+1})\big)
    \qquad \text{for all } f \in L^2(\pi),
\end{equation}
equivalently $\langle f, Tf \rangle_\pi \ge \langle f, T'f \rangle_\pi$ for all $f \in L^2(\pi)$. Three features deserve note:
\begin{enumerate}
    \item The order depends only on the symmetric part $T_s = (T + T^*)/2$, so it applies to non-reversible kernels (including the TAR of Subsection~\ref{sec:examples}), among which it is a preorder: two kernels with the same symmetric part are equivalent.
    \item As stated in \eqref{eq:loewner_order}, it compares kernels sharing the same invariant distribution $\pi$; a marginal-free version compares the rank-transformed operators $T^U = U_\pi T U_\pi^{-1}$ on $L^2([0,1])$, where $(U_\pi f)(u) = f(F_\pi^{-1}(u))$, which preserves the spectrum and singular values because $U_\pi$ is unitary.
    \item Its top element is $I$ (since $\langle f, Tf \rangle_\pi \le \|f\|_\pi^2$), while $\Pi$ is the bottom element only on the positive-autocorrelation class
    \[
        \mathcal{K}_+ = \{T : \langle f, Tf \rangle_\pi \ge 0 \text{ for all } f \in L^2(\pi) \text{ with } \langle f, 1 \rangle_\pi = 0\}.
    \]
\end{enumerate}

\paragraph{Second order (concordance): the poor are more likely to stay poor and the rich to stay rich.}
Let $C_T(u, v) = \Pr_T(U_t \le u, U_{t+1} \le v)$ be the stationary copula of invariant ranks $U_t = F_\pi(X_t)$. We say that $T$ is \emph{more persistent than $T'$ in the concordance order}, written $T \succeq_C T'$, if
\begin{equation}\label{eq:concordance_order}
    C_T(u, v) \ge C_{T'}(u, v) \qquad \text{for all } (u, v) \in [0, 1]^2.
\end{equation}
This order underlies the welfare comparisons of mobility in \citet{Atkinson1983} and \citet{Dardanoni1993}, and is equivalent to $\mathbb{E}_T[k(U_t, U_{t+1})] \ge \mathbb{E}_{T'}[k(U_t, U_{t+1})]$ for all supermodular functions $k$ for which the expectations exist \citep{Tchen1980}. It is inherently marginal-free; when $\pi$ is fixed, \eqref{eq:concordance_order} reduces to $H_T \ge H_{T'}$ for the joint CDFs. Its top is the comonotone copula $\min(u, v)$ ($T = I$), and its bottom on the class $\mathcal{K}_{\mathrm{PQD}}$ of positive quadrant dependent kernels \citep[$C_T(u,v) \ge uv$;][]{Lehmann1966} is the independence copula $uv$ ($T = \Pi$). Neither order implies the other: Loewner compares every observable (monotone or not) with itself, whereas concordance compares all pairs of non-decreasing observables. For instance, $\Pi+\tfrac12\chi\otimes\chi\succeq_L\Pi$, but its copula lies below $uv$ at $(u,v)=(\tfrac18,\tfrac78)$; conversely, $\Pi+0.3\,\varphi\otimes\varphi\succeq_C\Pi+0.4\,e\otimes e$ (see the proof of Theorem~\ref{thm:axioms}), but the observable $e$ is less autocorrelated under the first kernel ($0.15$) than under the second ($0.4$).

\begin{proposition}[Shorrocks' impossibility in continuous state space]\label{prop:impossibility}
No index defined on all stationary kernels satisfies (N), (PM), and the strict version of (M) under either $\succeq_L$ or $\succeq_C$ ($T \succeq T'$ and $T \ne T' \implies M(T) < M(T')$). Under weak monotonicity ($T \succeq T' \implies M(T) \le M(T')$), any index satisfying (N) and (PM) must equal $1$ on every anti-persistent kernel lying below $\Pi$.
\end{proposition}
\noindent\emph{Proof.} Let $T'$ be the kernel under which the invariant ranks $U_t=F_\pi(X_t)$ have transition density $1-0.9\,\varphi(u)\varphi(v)$, so that units tend to switch between the two halves of the distribution. Then $T'\ne\Pi$ and $\Pi\succeq T'$ under both orders: $\langle f,(\Pi-T')f\rangle_\pi=0.9\,\langle f,\varphi\circ F_\pi\rangle_\pi^2\ge 0$ for every $f$, and $uv-C_{T'}(u,v)=0.9\min(u,1-u)\min(v,1-v)\ge 0$. Strict (M) and (PM) then force $M(T')>M(\Pi)=1$, contradicting (N). Under weak (M), any kernel $T'$ with $\Pi\succeq T'$ satisfies $1=M(\Pi)\le M(T')\le 1$, forcing $M(T')=1$. \hfill $\square$

\paragraph{Rank mobility.}
\citet{DAgostinoDardanoni2009} study rank mobility on permutation matrices, which describe deterministic changes of position. For comparisons of whole societies, the partial order that they characterize coincides with the concordance order, and their index is equivalent to Spearman's rank correlation (see also \citealp{DAgostinoDardanoni2009b}). Since $S_{\mathrm{rank}} = 1 - \rho_{S,\pi}(X_t, X_{t+1})$, our rank-weighted index is the counterpart of theirs for stochastic kernels on a continuous state space.

\subsection{Which indices satisfy the axioms}\label{app:axioms_results}

Write $\mathcal{K}(\pi)$ for the set of stationary kernels with invariant distribution $\pi$, and evaluate each index on its domain of definition (Subsections~\ref{sec:s2} and~\ref{sec:displacement_family}). As in Subsection~\ref{sec:s2}, we write the dominant-mode index in terms of the spectral radius of the centred operator $T_0 = T - \Pi$,
\begin{equation}\label{eq:s2_spectral_radius}
    S_2 = 1 - r, \qquad r = \sup\{|\lambda| : \lambda \in \operatorname{spec}(T_0)\},
\end{equation}
which is defined for non-reversible kernels and also when the unit eigenvalue of $T$ is not simple. For $\widetilde{B}_1$ we use the threshold representation \eqref{eq:b1_threshold}.

\begin{theorem}[Axioms satisfied by the continuous-state indices]\label{thm:axioms}
The properties summarized in Table~\ref{tab:axioms} hold. In particular:
\begin{enumerate}
    \item \emph{Movement indices.} $S_{\mathrm{lev}}$, $S_{\mathrm{rank}}$, and $\widetilde{B}_1$ satisfy (I), (SI), (PM), and weak (M) under both orders: the Loewner order on $\mathcal{K}(\pi)$, and the concordance order (marginal-free for $S_{\mathrm{rank}}$, and on $\mathcal{K}(\pi)$ for $S_{\mathrm{lev}}$ and $\widetilde{B}_1$). They satisfy (N) on $\mathcal{K}_+$ and on $\mathcal{K}_{\mathrm{PQD}}$, taking values in $[0, 2]$ in general. They violate (SPM) and (PC).
    \item \emph{Dominant-mode index.} $S_2 = 1 - r$ satisfies (N), (I), (PM), (PC), (PI) in rate form, and (Inv) under arbitrary measurable bijections. It satisfies (SPM) on reversible kernels and weak Loewner (M) on reversible kernels in $\mathcal{K}_+$. It violates (SI), concordance (M), Loewner (M) for reversible kernels outside $\mathcal{K}_+$, and Loewner (M) for non-reversible kernels even within $\mathcal{K}_+$.
\end{enumerate}
\end{theorem}

{\singlespacing
\begin{table}[H]
\centering
\footnotesize
\setlength{\tabcolsep}{4pt}
\caption{Axioms satisfied by the continuous-state indices. \checkmark: satisfied; $\times$: violated (a counterexample is given in the proof). Superscripts give the domain on which a property holds.}
\label{tab:axioms}
\begin{tabular}{lccccccccc}
\toprule
Index & (N) & (I) & (SI) & (PM) & (SPM) & (M) Loewner & (M) concordance & (PC) & (Inv) \\
\midrule
$S_{\mathrm{lev}}$ & \checkmark$^{a}$ & \checkmark & \checkmark & \checkmark & $\times$ & \checkmark$^{b}$ & \checkmark$^{b}$ & $\times$ & affine \\
$S_{\mathrm{rank}}$ & \checkmark$^{a}$ & \checkmark & \checkmark & \checkmark & $\times$ & \checkmark$^{c}$ & \checkmark$^{c}$ & $\times$ & monotone \\
$\widetilde B_1$ & \checkmark$^{a}$ & \checkmark & \checkmark & \checkmark & $\times$ & \checkmark$^{b}$ & \checkmark$^{b}$ & $\times$ & affine \\
$S_2=1-r$ & \checkmark & \checkmark & $\times$ & \checkmark & \checkmark$^{d}$ & \checkmark$^{d,e}$ & $\times$ & \checkmark & bijections \\
\bottomrule
\end{tabular}

\smallskip
\begin{minipage}{0.95\linewidth}
\footnotesize
$^{a}$ On $\mathcal K_+$ and on $\mathcal K_{\mathrm{PQD}}$; values in $[0,2]$ in general.
$^{b}$ Weak monotonicity, comparing kernels with the same invariant distribution.
$^{c}$ Weak monotonicity, marginal-free (rank-transformed operators and copulas).
$^{d}$ Reversible kernels.
$^{e}$ Within $\mathcal K_+$, where $r=\lambda_+$.
\end{minipage}
\end{table}
}

\noindent\emph{Proof.} Write $\tilde{x} = x - \mu_\pi$, $\tilde{u} = F_\pi(x) - 1/2$, and $\tilde{\imath}_c = \mathbf{1}\{x \le c\} - F_\pi(c)$. Then $S_{\mathrm{lev}} = 1 - \langle \tilde{x}, T\tilde{x}\rangle_\pi / \|\tilde{x}\|_\pi^2$, $S_{\mathrm{rank}} = 1 - 12\langle \tilde{u}, T\tilde{u}\rangle_\pi$, and by \eqref{eq:b1_threshold}, $\widetilde{B}_1 = \int w(c)[1 - \langle \tilde{\imath}_c, T\tilde{\imath}_c\rangle_\pi / \|\tilde{\imath}_c\|_\pi^2]\, dc$. Each movement index is thus one minus a weighted average of normalized quadratic forms of centred functions depending only on $\pi$. The counterexamples use uniform $\pi$ and the functions $\varphi$, $\chi$, and $e$ defined at the beginning of this appendix.

\emph{(N).} Since $T$ is a contraction, $|\langle f, Tf\rangle_\pi| \le \|f\|_\pi^2$, so the movement indices lie in $[0, 2]$ in general, and in $[0, 1]$ on $\mathcal{K}_+$ and $\mathcal{K}_{\mathrm{PQD}}$ (via Hoeffding's identity). For $S_2$, $r \le \|T_0\| \le 1$.

\emph{(I) and (SI).} At $T = I$, all normalized quadratic forms equal $1$, so all movement indices vanish; conversely, $S_{\mathrm{lev}} = 0$ (or $S_{\mathrm{rank}} = 0$, or $\widetilde{B}_1 = 0$) implies $X_{t+1} = X_t$ a.s.\ (for $S_{\mathrm{rank}}$, because $F_\pi$ is strictly increasing $\pi$-almost everywhere). At $T = I$, $T_0 = I - \Pi$ has spectrum $\{1\}$ on the functions orthogonal to $1$, so $S_2 = 0$; here and below $S_2 = 1 - r$ is evaluated through \eqref{eq:s2_spectral_radius}, which is defined even when, as for $I$, the unit eigenvalue is not simple. (SI) fails: $T = \Pi + \varphi \otimes \varphi$ (uniform redraw within each half of $[0,1]$) is reversible in $\mathcal{K}_+$ with $r = 1$ and $S_2 = 0$, yet $T \ne I$.

\emph{(PM) and (SPM).} At $T = \Pi$, all movement indices and $S_2$ equal $1$. For (SPM), $T = \Pi + \frac{1}{2}\chi \otimes \chi \ne \Pi$ satisfies $\langle \tilde{x}, \chi\rangle_\pi = \langle \tilde{u}, \chi\rangle_\pi = 0$, so $S_{\mathrm{lev}} = S_{\mathrm{rank}} = 1$. For $\widetilde{B}_1$, \eqref{eq:b1_threshold} gives $\widetilde{B}_1 = 1$ whenever $C_T(u,u) = u^2$ for all $u$, which holds for $C(u,v) = uv + \theta a(u)b(v)$ with non-negative Lipschitz functions $a$ supported on $[0, 1/2]$, $b$ supported on $[1/2, 1]$, both vanishing at the endpoints of their supports, and small $\theta \ne 0$. Conversely, for reversible $T$, $r = \|T_0\| = 0 \iff T = \Pi$.

\emph{(M), Loewner order.} If $T \succeq_L T'$ on $\mathcal{K}(\pi)$, every quadratic form entering $S_{\mathrm{lev}}, S_{\mathrm{rank}}, \widetilde{B}_1$ is larger under $T$, giving weak monotonicity (and marginal-free for $S_{\mathrm{rank}}$ via $T^U$). On reversible kernels in $\mathcal{K}_+$, $r = \lambda_+ = \sup_{f \perp 1} \langle f, Tf\rangle_\pi / \|f\|_\pi^2$ is monotone in $\succeq_L$, so $S_2$ is weakly monotone. Outside $\mathcal{K}_+$, $\Pi \succeq_L T' = \Pi - 0.9\,\varphi \otimes \varphi$, yet $S_2(\Pi) = 1 > S_2(T') = 0.1$. Without reversibility, even inside $\mathcal{K}_+$, let $e_1 = \varphi$, $e_2 = \chi$, $T' = \Pi + \sum_{i,j=1}^2 A_{ij} e_i \otimes e_j$ with $A = \begin{pmatrix} 0.1 & 0.3 \\ -0.3 & 0.1 \end{pmatrix}$, and $T = \Pi + 0.2(e_1 \otimes e_1 + e_2 \otimes e_2)$. Both are valid Markov kernels in $\mathcal{K}_+$ with $T \succeq_L T'$ (the symmetric part of $T - T'$ is $0.1(e_1 \otimes e_1 + e_2 \otimes e_2) \succeq 0$), yet $r(T) = 0.2 < r(T') = |0.1 \pm 0.3i| \approx 0.316$, so $S_2(T) = 0.8 > S_2(T') = 0.684$.

\emph{(M), concordance order.} By Hoeffding's identity,
\[
\begin{aligned}
\operatorname{Cov}_T(X_t, X_{t+1}) &= \iint [C_T(F_\pi(a), F_\pi(c)) - F_\pi(a)F_\pi(c)]\, da\, dc,\\
\rho_{S,\pi} &= 12 \iint [C_T(u,v) - uv]\, du\, dv,
\end{aligned}
\]
while \eqref{eq:b1_threshold} depends only on $C_T(u,u)$. Hence $S_{\mathrm{lev}}, S_{\mathrm{rank}}, \widetilde{B}_1$ are weakly monotone in $\succeq_C$ (marginal-free for $S_{\mathrm{rank}}$). By contrast, $S_2$ fails concordance (M). Compare the reversible kernels $T=\Pi+0.3\,\varphi\otimes\varphi$ and $T'=\Pi+0.4\,e\otimes e$ in $\mathcal{K}_+$. Writing $\Phi(u)=\left|\int_0^u\varphi\right|=\min(u,1-u)$ and $E(u)=\int_0^u e$, one has $0\le E(u)\le \Phi(u)/\sqrt{2}$, so that
\[
    C_{T'}(u,v)-uv = 0.4\,E(u)E(v) \le 0.2\,\Phi(u)\Phi(v) \le 0.3\,\Phi(u)\Phi(v) = C_T(u,v)-uv .
\]
Hence $T\succeq_C T'$, yet $S_2(T)=0.7>S_2(T')=0.6$.

\emph{(PC) and (PI).} Because $T^k = \Pi + T_0^k$, the spectral mapping theorem yields $r(T^k) = r(T)^k$, so $S_2$ satisfies (PC) and the rate $-\log r$ per period (or half-life $t_{1/2} = -\log 2 / \log r$) satisfies (PI). The movement indices violate (PC). Let $\psi = \sqrt{0.6}\,\varphi + \sqrt{0.4}\,\chi$, $T_1 = \Pi + 0.3\,\varphi \otimes \varphi$, and $T_2 = \Pi + 0.4\,\psi \otimes \psi$, so that $T_1^2 = \Pi + 0.09\,\varphi\otimes\varphi$ and $T_2^2 = \Pi + 0.16\,\psi\otimes\psi$. Both have positive densities, and $S_{\mathrm{rank}}=S_{\mathrm{lev}}$ because $\pi$ is uniform. Direct integration gives
\[
\begin{aligned}
    S_{\mathrm{lev}}(T_1) &= 0.775 < S_{\mathrm{lev}}(T_2) = 0.82, & S_{\mathrm{lev}}(T_1^2) &= 0.9325 > S_{\mathrm{lev}}(T_2^2) = 0.928,\\
    \widetilde{B}_1(T_1) &= 0.85 < \widetilde{B}_1(T_2) = 0.86, & \widetilde{B}_1(T_1^2) &= 0.955 > \widetilde{B}_1(T_2^2) = 0.944.
\end{aligned}
\]

\emph{(Inv).} $S_{\mathrm{lev}}$ and $\widetilde{B}_1$ are affine-invariant; $S_{\mathrm{rank}}$ is invariant to strictly increasing transformations; and any measurable bijection induces a unitary equivalence $U T U^{-1}$, preserving the spectrum, hence $S_2$. \hfill $\square$

\begin{corollary}[Counterpart of \citet{GewekeMarshallZarkin1986}, Theorem 1]\label{cor:geweke}
On reversible kernels in $\mathcal{K}_+$, all four indices satisfy (N), (I), (PM), and weak Loewner (M); $S_{\mathrm{lev}}$, $S_{\mathrm{rank}}$, and $\widetilde{B}_1$ also satisfy (SI), and $S_2$ also satisfies (SPM) and (PC). On this class the persistence and convergence criteria, with monotonicity in its weak form, are therefore mutually consistent: the average $\tfrac12(S_{\mathrm{rank}}+S_2)$ satisfies (N), (I), (SI), (PM), (SPM), and weak Loewner (M).
\end{corollary}
\noindent\emph{Proof.} The first sentence restates Theorem~\ref{thm:axioms}. The average inherits (N), (I), (PM), and weak (M) from its two terms. Since both terms lie in $[0,1]$, the average is zero only if $S_{\mathrm{rank}}=0$, that is, at $T=I$, and it is one only if $S_2=1$, that is, at $T=\Pi$. \hfill $\square$

\citet{GewekeMarshallZarkin1986} prove the finite-state result for transition matrices with real non-negative eigenvalues, using the trace index. That index is not available here because it degenerates (Subsection~\ref{sec:shorrocks_degeneracy}).

\begin{remark}[Movement versus predictability]\label{rem:move_pred}
\emergencystretch=2em
Theorem~\ref{thm:axioms} reproduces in continuous state space the division of \citet{GewekeMarshallZarkin1986}. Indices built from a fixed economic observable ($S_{\mathrm{lev}}$, $S_{\mathrm{rank}}$, $\widetilde{B}_1$) are \emph{movement} indices: they satisfy (I), (SI), and (M), but fail (SPM) because zero correlation of a single observable does not imply independence. The operator-level index $S_2$ is a \emph{predictability/convergence} index: it satisfies (SPM) and bijection invariance, but fails (SI) and concordance (M) because it registers the persistence of arbitrary observables.
\end{remark}

\subsection{Monotonicity along mixtures and smoothing paths}\label{app:axioms_paths}

The two orders of Subsection~\ref{app:axioms_plain} compare \emph{any} two kernels with the same invariant distribution, and Theorem~\ref{thm:axioms} shows that $S_2$ respects them only on part of this class. A weaker requirement asks that an index respond correctly when a given kernel $T$ is moved, at fixed $\pi$, towards independence or towards immobility. We consider three such moves.
\begin{enumerate}
    \item[(i)] \emph{Mixing with independence:} $T^{\Pi}_\delta=\delta T+(1-\delta)\Pi$, $\delta\in[0,1]$. With probability $1-\delta$ the next state is drawn from $\pi$, otherwise it follows $T$.
    \item[(ii)] \emph{Mixing with immobility:} $T^{I}_\delta=\delta I+(1-\delta)T$, $\delta\in[0,1]$. With probability $\delta$ the unit does not move, otherwise it follows $T$.
    \item[(iii)] \emph{Smoothing by a diffusion:} $TQ_\tau$, $\tau\ge0$, where $(Q_\tau)_{\tau\ge0}$ is a Markov semigroup that is reversible with respect to $\pi$ and has a spectral gap $\kappa>0$, that is, $\|Q_\tau f\|_\pi\le e^{-\kappa\tau}\|f\|_\pi$ for every $f$ with $\mathbb{E}_\pi f=0$. After the move prescribed by $T$, each unit is reshuffled locally for a time $\tau$ in a way that leaves $\pi$ unchanged. An example is the Langevin diffusion $dY_\tau=\tfrac12(\log\pi)'(Y_\tau)\,d\tau+dW_\tau$, provided that $\pi$ satisfies a Poincar\'e inequality, which is the spectral-gap condition.
\end{enumerate}
All three moves preserve $\pi$. The first two are Loewner comparisons: $T\succeq_L T^\Pi_\delta$ when $T\in\mathcal{K}_+$, and $T^I_\delta\succeq_L T$ for every $T$. The third in general is not, because the symmetric part of $T-TQ_\tau$ need not be positive. Holding $\pi$ fixed matters. In the Gaussian AR(1), a larger innovation variance at a given $\rho$ widens $\pi$ and leaves $\lambda_2=\rho$ unchanged, whereas smoothing by the Ornstein--Uhlenbeck semigroup with invariant distribution $\pi$ and gap $\kappa$ gives the AR(1) with the same $\pi$ and autocorrelation $\rho e^{-\kappa\tau}$.

Let $\|T_0\|$ denote the operator norm of $T_0=T-\Pi$ on $L^2(\pi)$, which is the maximal correlation between $X_t$ and $X_{t+1}$ of \citet{Renyi1959}, and recall that $\|T_0\|\ge r(T)$, with equality when $T$ is reversible. Let $M_d$ be a stationary displacement index \eqref{eq:master_displacement}, with a distance $d$ that depends only on $\pi$ and finite expectations. This covers $S_{\mathrm{lev}}$, $S_{\mathrm{rank}}$, and $\widetilde{B}_q$ for every $0<q\le2$.

\begin{proposition}[Monotonicity along the three moves]\label{prop:paths}
Let $T$ be a Markov operator with invariant distribution $\pi$ and let $r(T)$ be the spectral radius in \eqref{eq:s2_spectral_radius}.
\begin{enumerate}
    \item[(a)] \emph{Mixing with independence.} For every $T$, reversible or not, $S_2(T^\Pi_\delta)=1-\delta\, r(T)$ and $\|(T^\Pi_\delta)_0\|=\delta\|T_0\|$, so $S_2$ is non-increasing in $\delta$. Moreover $M_d(T^\Pi_\delta)=\delta M_d(T)+1-\delta$, which is non-increasing in $\delta$ if and only if $M_d(T)\le1$.
    \item[(b)] \emph{Mixing with immobility.} For every $T$, $M_d(T^I_\delta)=(1-\delta)M_d(T)$. If $r(T)$ itself belongs to the spectrum of $T_0$ on $L^2_0(\pi)=\{f\in L^2(\pi):\mathbb{E}_\pi f=0\}$, in particular if $T$ is reversible and in $\mathcal{K}_+$, then $S_2(T^I_\delta)=(1-\delta)S_2(T)$. Without this condition $S_2$ can increase with $\delta$, even within $\mathcal{K}_+$.
    \item[(c)] \emph{Smoothing by a diffusion.} For every $T$ and $0\le\tau\le\tau'$,
    \[
        \|(TQ_{\tau'})_0\|\le e^{-\kappa(\tau'-\tau)}\|(TQ_\tau)_0\|.
    \]
    If $T$ is reversible, also $r(TQ_{\tau'})\le e^{-\kappa(\tau'-\tau)}r(TQ_\tau)$, so $S_2(TQ_\tau)$ is non-decreasing in $\tau$ and $1-S_2(TQ_\tau)\le e^{-\kappa\tau}\{1-S_2(T)\}$.
\end{enumerate}
\end{proposition}
\noindent\emph{Proof.} The subspace $L^2_0(\pi)$ is invariant under $T$ because $\pi$ is invariant. On it $T_0$ coincides with $T$, and $T_0$ vanishes on the constants. The same holds for $Q_\tau$.

(a) $(T^\Pi_\delta)_0=\delta T+(1-\delta)\Pi-\Pi=\delta T_0$, which scales the spectrum and the norm by $\delta$. For fixed $\pi$, $\mathbb{E}[d(X_t,X_{t+1})]$ is linear in the kernel, and its value under $\Pi$ is the denominator of $M_d$. This gives the identity for $M_d$, whose derivative in $\delta$ is $M_d(T)-1$.

(b) Since $d(x,x)=0$, staying put with probability $\delta$ multiplies $\mathbb{E}[d(X_t,X_{t+1})]$ by $1-\delta$ and leaves the denominator, which depends only on $\pi$, unchanged. On $L^2_0(\pi)$ the operator $T^I_\delta$ equals $\delta I+(1-\delta)T_0$, whose spectrum is $\{\delta+(1-\delta)\lambda\}$ with $\lambda$ in the spectrum of $T_0$ on $L^2_0(\pi)$. For $|\lambda|\le r(T)$, $|\delta+(1-\delta)\lambda|\le\delta+(1-\delta)r(T)$, with equality at $\lambda=r(T)$. If $r(T)$ is in the spectrum, then $r(T^I_\delta)=\delta+(1-\delta)r(T)$ and $S_2(T^I_\delta)=(1-\delta)\{1-r(T)\}$. For a reversible kernel in $\mathcal{K}_+$, $T_0$ is self-adjoint and non-negative on $L^2_0(\pi)$, so its norm $r(T)$ belongs to the spectrum.

For the failure within $\mathcal{K}_+$, let $T=\Pi+0.1(\varphi\otimes\varphi+\chi\otimes\chi)-0.4\,\varphi\otimes\chi+0.4\,\chi\otimes\varphi$. Its density is bounded below by $0.2$, and $T\in\mathcal{K}_+$ because its symmetric part is $\Pi+0.1(\varphi\otimes\varphi+\chi\otimes\chi)$. On $L^2_0(\pi)$ its spectrum is $\{0,\,0.1\pm0.4i\}$, so $r(T)=0.412$ and $S_2(T)=0.588$. For $\delta=0.05$ the spectrum becomes $\{0.05,\,0.145\pm0.38i\}$, so $r(T^I_\delta)=0.407$ and $S_2(T^I_\delta)=0.593$. In general, the derivative of $|\delta+(1-\delta)\lambda|^2$ at $\delta=0$ is $2\{\operatorname{Re}\lambda\,(1-\operatorname{Re}\lambda)-(\operatorname{Im}\lambda)^2\}$, which is negative when the imaginary part of the leading eigenvalue is large enough. Outside $\mathcal{K}_+$ the failure also occurs for reversible kernels. For $T=\Pi-0.9\,\varphi\otimes\varphi$, $S_2(T)=0.1$. With $\delta=\tfrac12$ the spectrum on $L^2_0(\pi)$ becomes $\{0.05,\,0.5\}$, so $S_2(T^I_{1/2})=0.5$.

(c) Because $Q_\tau$ preserves constants and $L^2_0(\pi)$, $(TQ_\tau)_0=T_0Q_\tau$. Hence $\|(TQ_{\tau'})_0\|=\|T_0Q_\tau Q_{\tau'-\tau}\|\le e^{-\kappa(\tau'-\tau)}\|T_0Q_\tau\|$. For the spectral radius, $TQ_\tau=(TQ_{\tau/2})Q_{\tau/2}$ and $R_\tau=Q_{\tau/2}TQ_{\tau/2}$ have the same non-zero spectrum on $L^2_0(\pi)$, so $r(TQ_\tau)=r(R_\tau)$. If $T$ is self-adjoint, so is $R_\tau$, and its spectral radius on $L^2_0(\pi)$ equals its norm there. With $h=(\tau'-\tau)/2$, $R_{\tau'}=Q_hR_\tau Q_h$, and therefore $r(TQ_{\tau'})\le e^{-2\kappa h}r(R_\tau)=e^{-\kappa(\tau'-\tau)}r(TQ_\tau)$. The last claim is the case $\tau=0$. \hfill $\square$

\begin{remark}[What the three moves add]\label{rem:paths}
Mixing with independence raises $S_2$ for \emph{every} kernel, including the non-reversible ones for which Loewner (M) fails. Smoothing by a diffusion raises $S_2$ for every reversible kernel, also outside $\mathcal{K}_+$, and lowers the maximal correlation for every kernel. In these cases $S_2$ responds correctly when a given kernel is moved towards independence. Mixing with immobility is the delicate case: when the leading eigenvalue is not real and non-negative, making units more likely to stay can lower its modulus and hence raise $S_2$. This is the eigenvalue restriction under which \citet{GewekeMarshallZarkin1986} obtain their Theorem~1. The displacement indices, by contrast, always fall in proportion when immobility is added, and they rise under mixing with independence whenever they are at most one, as $S_{\mathrm{lev}}$, $S_{\mathrm{rank}}$, and $\widetilde{B}_1$ are on $\mathcal{K}_+$. We do not establish whether the displacement indices are monotone under smoothing by a diffusion.
\end{remark}

\end{document}